\documentclass{amsart}

\title{Continuum limit for strained and relaxed twisted bilayer graphene}

\author{Tianyu Kong}
\address{Committee on Computational and Applied Mathematics, University of Chicago, Chicago, IL 60637, USA}
\email{tianyuk@uchicago.edu}

\author{Mitchell Luskin}
\address{School of Mathematics, University of Minnesota Twin Cities, Minneapolis, MN 55455, USA}
\email{luskin@umn.edu}

\author{Alexander B. Watson}
\address{School of Mathematics, University of Minnesota Twin Cities, Minneapolis, MN 55455, USA}
\email{abwatson@umn.edu}

\date{\today}
\thanks{TK was partially supported by the University of Minnesota Doctoral Dissertation Fellowship. TK thanks the Lawrence Berkeley National Laboratory for supporting a summer internship to work on this project. TK and ML's research was also partially supported by Simons Targeted Grant Award No. 896630. AW acknowledges support from National Science Foundation Grant DMS-2406981.
We acknowledge stimulating conversations with Kevin Stubbs.
}
\usepackage{geometry}
\usepackage{enumerate}
\usepackage{adjustbox}

\usepackage[utf8]{inputenc}

\usepackage{hyperref}

\usepackage{verbatim}
\usepackage{amsmath}	
\usepackage{amssymb}	
\usepackage{amsfonts}
\usepackage{amsthm}			

\usepackage[capitalise]{cleveref}
\crefformat{equation}{(#2#1#3)} 
\crefrangeformat{equation}{(#3#1#4) to~(#5#2#6)}
\crefmultiformat{equation}{(#2#1#3)}%
{ and~(#2#1#3)}{, (#2#1#3)}{ and~(#2#1#3)}

\usepackage{mathrsfs}  
\usepackage{esint}

\usepackage{appendix}				
\usepackage{xcolor}	

\usepackage{soul}				
\sethlcolor{yellow}				

\usepackage{graphicx}			
\usepackage[labelformat=simple]{subcaption}	
\graphicspath{{images/}}

\usepackage[backend=bibtex,style=numeric-comp,citestyle=numeric,maxbibnames=99,giveninits,doi=false,isbn=false,url=false,eprint=false,sortcites]{biblatex}
\renewbibmacro{in:}{\ifentrytype{article}{}{\printtext{\bibstring{in}\intitlepunct}}}
\AtEveryBibitem{
  \clearlist{language}
}

\allowdisplaybreaks

\renewcommand{\vec}[1]{\boldsymbol{#1}}
\let\oldhat\hat
\renewcommand{\hat}[1]{\oldhat{\boldsymbol{#1}}}

\newcommand{\dee}{\ensuremath{\,\mathrm{d}}}

\DeclareMathOperator{\diag}{diag}

\newtheorem{assumption}{Assumption}
\newtheorem{remark}{Remark}
\newtheorem{theorem}{Theorem}

\newtheorem{lemma}{Lemma}
\newtheorem{proposition}{Proposition}

\newtheorem{example}{Example}
\numberwithin{lemma}{section}
\numberwithin{example}{section}
\numberwithin{proposition}{section}
\numberwithin{equation}{section}
\numberwithin{theorem}{section}
\numberwithin{corollary}{section}
\numberwithin{remark}{section}
\numberwithin{definition}{section}
\numberwithin{assumption}{section}
\numberwithin{figure}{section}
\newtheorem*{definition*}{Definition}		
\newtheorem*{assumption*}{Assumption}
\newtheorem*{remark*}{Remark}
\newtheorem*{theorem*}{Theorem}
\newtheorem*{lemma*}{Lemma}
\newtheorem*{proposition*}{Proposition}
\newtheorem*{corollary*}{Corollary}
\newtheorem*{example*}{Example}
\newtheorem*{conjecture*}{Conjecture}

\let\Im\relax
\DeclareMathOperator{\Im}{Im}

\usepackage{booktabs}
\usepackage{multirow}

\newcommand{\Hbm}{H_{\mathrm{BM}}}
\newcommand{\eps}{\varepsilon}
\newcommand{\rot}[1]{\mathfrak R\left( #1 \right)}

\renewcommand{\hat}{\oldhat}

\newcommand{\strain}{\mathcal F}
\newcommand{\m}{\mathrm{m}}
\newcommand{\A}{\mathrm{A}}
\newcommand{\B}{\mathrm{B}}

\newcommand{\U}{\vec{\mathfrak u}}

\newcommand{\Eps}{\mathcal E}

\renewcommand{\t}[1]{\tilde{#1}}

\DeclareMathOperator{\Tr}{Tr}

\begin{document}

\maketitle

\begin{abstract}
    We prove the convergence of solutions of a time-dependent atomistic (tight-binding) model for the single-particle electronic dynamics of twisted bilayer graphene (TBG) in the presence of strain and mechanical relaxation to a multiscale continuum PDE approximation. The atomistic model depends on three dimensionless parameters: the ratio of the monolayer lattice constant to the moir\'e scale, and the ratios of interlayer stacking and tunneling energies to their intralayer counterparts. We identify the continuum limit relevant to TBG near the ``magic angle'' $\theta \approx 1^\circ$, which emerges for initial conditions spectrally concentrated near the monolayer Dirac points when these parameters are taken simultaneously to zero while holding particular ratios fixed. In this limit, strain and relaxation effects appear at leading-order, and we discuss physical implications of this. 
\end{abstract}


\section{Introduction}

\subsection{Overview and background}

Twisted bilayer graphene (TBG) is created by stacking two graphene sheets with a slight twist, creating interference patterns known as moir\'e patterns \cite{YooRelaxation2019} 
that are much larger than the monolayer atomic structure. At general twist angles, TBG is not exactly periodic at the atomic scale, but has an emergent periodicity over the moir\'e scale in the continuum limit \cite{cazeaux2018energy}. Bistritzer and MacDonald \cite{Bistritzer_MacDonald_2011} proposed a moir\'e periodic continuum PDE model in 2011, which predicted a series of ``magic angles" where the electronic group velocity vanishes, resulting in reduced kinetic energy and relatively strong electron-electron interactions. 
Similar models were also proposed in \cite{netoElectronicPropertiesGraphene2009,tramblydelaissardiereLocalizationDiracElectrons2010}.
These predictions were confirmed experimentally as superconducting and correlated insulating phases were observed in 2018 \cite{Cao_Fatemi_Fang_Watanabe_Taniguchi_Kaxiras_Jarillo-Herrero_2018,Cao_Fatemi_Demir_Fang_Tomarken_Luo_Sanchez-Yamagishi_Watanabe_2018} at the first ``magic angle'' ($\theta \approx 1.05^\circ$). Since these discoveries, TBG and other ``moir\'e materials'' made by stacking slightly mismatched 2D materials have become a leading platform for the study of strongly correlated physics \cite{Kennes2021Moire, Andrei2020Graphene}.

The Bistritzer-MacDonald (BM) model was mathematically rigorously justified in \cite{Watson_Kong_MacDonald_Luskin_2023,Kong_Liu_Luskin_Watson_2024}, with higher-order corrections in \cite{Quinn_Kong_Luskin_Watson_2025}. These works show that under the assumption of small twist angles and weakly interacting layers, spectrally-concentrated wave packet solutions of the BM model can accurately approximate the corresponding discrete tight-binding dynamics of TBG, and that an improved second-order PDE model has a higher order of convergence, and shows qualitative differences in numerical simulations. 
All of the preceding derivations assumed rigid layers, while realistic experimental samples are subject to structural deformations such as strain and structural relaxation. These strain and relaxation effects profoundly reshape the low-energy band structure of TBG systems. 
 Uniaxial heterostrain has been observed in graphene sheets, where experiments have measured strain magnitudes in the range of 0.1 $\sim $ 0.7\% \cite{choiElectronicCorrelationsTwisted2019,xieSpectroscopicSignaturesManybody2019,kerelskyMaximizedElectronInteractions2019}.  Simplified strained models for monolayer graphene have been proposed in \cite{pereiraStrainEngineeringGraphenes2009}, and the effects of heterostrain in the setting of TBG were also studied in \cite{biDesigningFlatBands2019,Nakatsuji_Koshino_2022}. The graphene sheets also undergo mechanical relaxation, where the atoms move from their monolayer equilibrium positions to increase areas of favorable stacking configurations within the bilayer minimize total bilayer energy \cite{Nam_Koshino_2017,YooRelaxation2019}. 
  
  The goal of this work is to establish a rigorous continuum theory for TBG that systematically incorporates both uniform strain and structural relaxation.
   Following \cite{relaxphysics18, cazeaux2018energy, cazeauxRelaxationDomainWall2023}, we first compute the strained and relaxed atomistic displacements by minimizing a bilayer energy functional that couples linear elasticity to a stacking fault energy parametrized using DFT.
We then construct an atomistic tight-binding model with updated atomic positions, and derive low-energy effective continuum models via multiscale expansion. Related continuum formulations incorporating relaxation have been discussed in \cite{fangAngleDependentItInitio2019,carrExactContinuumModel2019,relaxedblg23,Kang_Vafek_2023,Vafek_Kang_2023}. Here, we present a simple formal derivation of continuum models in the Lagrangian frame and establish a rigorous error estimate and range of validity for these approximations.

\subsection{Main results}

In this work, we provide a rigorous mathematical derivation and prove the convergence of solutions of the time-dependent tight-binding model for TBG to those of a continuum approximation that explicitly incorporates both uniform strain and disregistry-dependent mechanical relaxation. 

Monolayer graphene is an infinite honeycomb lattice described by $\mathcal R = A \mathbb Z^2$, where $A = (\vec a_1, \vec a_2)$ is generated by graphene lattice vectors, and $a = \| \vec a_1 \|$ is the graphene lattice constant. Two layers go through a small symmetric uniform strain parameterized by $\Eps$, so that lattices become $\mathcal R_1 = A_1 \mathbb Z^2 = (I + \Eps / 2) A  \mathbb Z^2 $ and  $\mathcal R_2 = A_2 \mathbb Z^2 = (I - \Eps / 2) A  \mathbb Z^2$. We assume the mismatch between the lattices is small, and introduce a dimensionless small parameter $\eps := \|\Eps \| =  \|A_1 - A_2\| / a$.  An equivalent definition of $\eps$ is the ratio between the lattice length and the length of the moir\'e pattern generated by the mismatch: $\eps = a/a_\m$.

After the uniform deformation, atoms in two mismatched layers of slightly strained graphene re-arrange themselves in order to minimize their total mechanical energy, which is modeled by continuous displacement functions $\U_1, \U_2$ that minimize the energy functional 
\begin{equation}\label{eq:relax_optim_intro}
	\mathcal E [\U_1, \U_2] := \sum_{j=1}^2 \mathcal E_\mathrm{intra}(\U_j) +  \mathcal E_\mathrm{inter}(\U_1 -  \U_2).
\end{equation}
The intralayer elastic energy can be approximated by the linearized elasticity
\begin{equation}\label{eq:relax_intra}
    \mathcal E_\mathrm{intra}(\U) := \fint_{\Gamma_\m} \frac{\lambda}{2} (\operatorname{div} \U )^2 + \mu \vec\eps(\U) : \vec\eps(\U) \dee \vec x, \quad \vec\eps(\U) := \frac{1}{2}\left(\mathbf D \U + \mathbf D \U ^\top \right),
\end{equation}
where $\lambda, \mu>0$ are the Lam\'e parameters of graphene. The interlayer misfit energy is
\begin{equation}\label{eq:relax_inter}
    \mathcal E_\mathrm{inter}(\mathfrak v) := \frac{1}{2} \fint_{\Gamma_\m} \Phi_1(\gamma_2 \vec x - \mathfrak v(\vec x)) + \Phi_2(\gamma_1 \vec x - \mathfrak v (\vec x)) \dee \vec x,
\end{equation}
where the disregistry $\gamma_j$ measures the position of an atom in layer $j$ relative to the unit cell of the opposite layer, and $\Phi_j$ are the generalized stacking fault energies (GSFE). We assume that the ratio between interlayer stacking fault energy $C_\Phi$ and the elastic parameters $\lambda, \mu$ of graphene, given by  $\delta_{\mathrm{mech}}:=  C_\Phi / (\lambda + \mu)$, is small.

The optimal $\U_j$ then enters the electronic problem, modeled by initial value problem of the discrete Schr\"odinger equation 
\begin{equation}\label{eq:intro_schrodinger}
	i\partial_t \psi = H_{\mathrm{TB}} \psi, \quad \psi(0) = \psi_0,
\end{equation}
where $H_{\mathrm{TB}}$ is a discrete tight-binding Hamiltonian for TBG defined by
\begin{equation}\label{eq:intro_TB}
\begin{split}
 (H_{\mathrm{TB}} \psi)_{\vec R_1} &= \sum_{\vec R_1'\in\mathcal R_1}  \mathfrak h_{\mathrm{intra}}(\vec R_1 + \U_1(\vec R_1 ) - \vec R_1' - \U_1(\vec R_1')) \psi_{\vec R_1'} \\
& \qquad + \sum_{\vec R_2\in\mathcal R_2}  \mathfrak h_{\mathrm{inter}}(\vec R_1 +  \U_1(\vec R_1 ) - \vec R_2  - \U_2(\vec R_2 )) \psi_{\vec R_2}.
\end{split}
\end{equation}
We further assume the coupling between layers is weak, so that the ratio between interlayer and intralayer electronic hopping energy $\delta_{\mathrm{elec}}:=  \mathfrak h_{\mathrm{inter}} / \mathfrak h_{\mathrm{intra}}$ is small.

\begin{figure}[h!]
\centering
\includegraphics{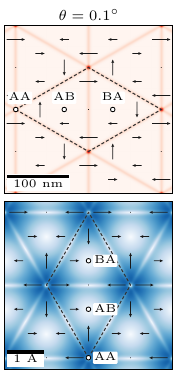}\hfill
\includegraphics{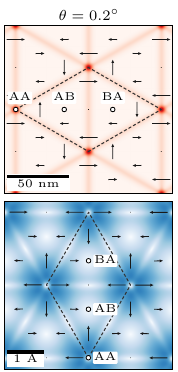}\hfill
\includegraphics{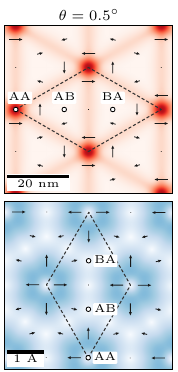}\hfill
\includegraphics{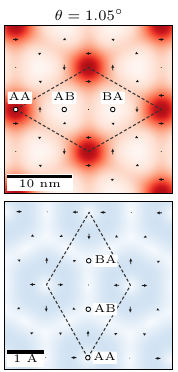}\hfill
\includegraphics{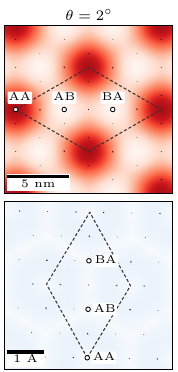}\hfill
\includegraphics{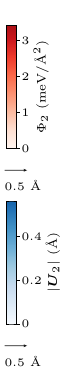}
\caption{Relaxed TBG configuration computed by minimizing \cref{eq:relax_optim_disregistry} with the physical elastic and interlayer stacking parameters of graphene \cite{relaxphysics18}. 
Top: the local stacking energy, $\Phi_2$ (see \cref{eq:gfse}), of the relaxed bilayer around the moir\'e unit cell, higher energy corresponds to the AA/BB configuration, and lower energy the AB/BA configuration. The arrows show the real space displacement $\U_2$ of layer 2. Bottom: the displacement $\vec U_2$ in disregistry space around the unit cell $\Gamma_1$ (dashed), with its magnitude in blue. 
For small twist angles, the relaxed displacements realize AB/BA stacking almost everywhere, while for large twist angles relaxation effects are negligible. The focus of this work is the intermediate magic angle regime where $\theta \approx 1.05^\circ$. In this regime, relaxation is non-negligible but well-described by continuum displacements varying smoothly at the moir\'e scale. At smaller angles, the domain walls are sharp and a different model is needed to model the electronic properties 
\cite{relaxedblg23}.}
 \label{fig:relax}
\end{figure}

The continuum limit of our model depends crucially on how the relaxed displacements scale with the moir\'e length scale (See \cref{fig:relax}). 
In this paper, we always assume that the three dimensionless parameters are small by considering the simultaneous limit: 
\begin{equation} \label{eq:param_reg_0}
    \eps \downarrow 0, \quad \delta_{\mathrm{elec}} \downarrow 0, \quad \delta_{\mathrm{mech}} \downarrow 0.
\end{equation}
Depending on the order of limits, we may obtain different asymptotic models. In particular, nondimensionalization shows that solutions of the limiting continuum models depend on the ratios
\begin{equation}\label{eq:eta_def}
    \eta_{\mathrm{elec}} := \eps/\delta_{\mathrm{elec}}, \quad \eta_{\mathrm{mech}} := \eps^2/\delta_{\mathrm{mech}},
\end{equation}
For TBG at the magic angle $\theta_{\mathrm{MA}} \approx 1 ^\circ$, it is correct to take this limit with
\begin{equation}\label{eq:param_regime}
    \eta_{\mathrm{elec}} \sim 1, \quad \eta_{\mathrm{mech}} \sim 1.
\end{equation}
This is justified since substituting the estimated physical values of MATBG, we find that using electronic parameters from \cite{Bistritzer_MacDonald_2011} and mechanical parameters from \cite{relaxphysics18},
\begin{equation}
\begin{gathered}
\eps = a/a_\m \approx \theta_{\mathrm{MA}} \approx 0.017, \quad \delta_{\rm elec} =\frac{\mathfrak h_{\mathrm{inter}}}{\mathfrak h_{\mathrm{intra}}} \approx 0.042,
    \quad  \delta_{\rm mech} = \frac{C_\Phi}{\lambda + \mu}  \approx 2.3 \times 10^{-4}, \\
    \implies \quad \eta_{\mathrm{elec}} \approx 0.4, \quad \eta_{\mathrm{mech}} \approx 1.3,
    \end{gathered}
\end{equation}
so that the limit \cref{eq:param_regime} is justified. This is the limit we consider in the present paper. We discuss what approximations may be valid in other regimes and related mathematical work below.

Using matched asymptotic expansions, our main result is that, in the limit \eqref{eq:param_reg_0}-\eqref{eq:param_regime}, the wave functions of the discrete model \cref{eq:intro_TB} can be approximated by a continuous envelope function $f$ governed by a modified BM Hamiltonian of the slow variable (see definition in \cref{eq:H_jj,eq:S_local,eq:T_local}) that is independent of $\eps$ to leading order:
\begin{equation}
	 \mathsf H(\vec X) = \begin{pmatrix}
	\mathsf H^{(1)}_{11} + \mathsf S_{11}(\vec X) & \mathsf T(\vec X) \\
	\mathsf T(\vec X)^\dagger & \mathsf H^{(1)}_{22} + \mathsf S_{22}(\vec X)
\end{pmatrix}. \quad \end{equation}
In particular, $\mathsf H^{(1)}_{jj}$ is the dimensionless Dirac operator acting on monolayer graphene of layer $j$ (after rescaling the lattice constant to $1$), $\mathsf S_{jj}(\vec X)$ are effective electric and magnetic potentials from strain and relaxation effects, and $\mathsf T(\vec X)$ is the interlayer hopping potential. 

Our approximation scheme can be described as follows. For a sufficiently smooth initial condition $f_0$, we may construct the discrete wave function $\psi_0$ by the following wave packet ansatz
\begin{equation}\label{eq:intro_wavepacket}
	(\psi_0)_{\vec R_j} = \eps f_{0,j}\left(\eps \vec R_{j}\right) e^{i \vec K_j \cdot \vec R_{j}  }.
\end{equation}
Let $\psi$ be the solution to the discrete Schr\"odinger equation \cref{eq:intro_schrodinger} with initial condition $\psi_0$. We can construct the leading order approximate solutions of $\psi(t)$ by \begin{equation}
	\phi_{\vec R_j}(t) = \eps f_{j}\left(\eps \vec R_{j}, \eps t \right) e^{i (\vec K_j \cdot \vec R_{j} - \mu_\mathrm{F} t) },
\end{equation}
where the envelope $f$ solves the following IVP 
\begin{equation} \label{eq:intro_continuum}
	i\partial_T f(\vec X, T) = \mathsf H(\vec X) f(\vec X, T), \quad f(\vec X,0) = f_0(\vec X).
\end{equation}
In \cref{thm:leading_order_main}, we established the order of convergence for the discrete to continuum approximation. For any fixed $T$, the leading order approximation has error
\begin{equation}\label{eq:intro_result_1}
		\| \psi(t) - \phi(t) \|_{\ell^2} \leq C_{T} \eps^2 t,  \quad 0 \leq t \leq T / \eps.
\end{equation}

We have thus identified a parameter regime controlled by the small parameter $0 < \eps \ll 1$. 
The effective models \cref{eq:intro_continuum} are independent of $\eps$ to leading order. In the parameter regime, the continuum approximation is valid up to timescale $\mathcal O(\eps^{-1})$ in the sense that the approximation approaches 0 in the asymptotic limit $\eps \downarrow 0$. Moreover for a fixed time $t$, we show that the first order continuum approximation has error $\mathcal O(\eps^2)$.

\subsection{Other parameter regimes}

Apart from \cref{eq:param_regime}, other asymptotic limits provide useful continuum approximations. By fixing $\eta_{\mathrm{elec}} \sim 1$ and taking $\eta_{\mathrm{mech}} \uparrow \infty$, we assume the mechanical effects are weak, resulting in effectively no relaxation in MATBG systems.
We recover the original BM Hamiltonian model studied by Bistritzer and MacDonald \cite{Bistritzer_MacDonald_2011}, who considered rigid bilayer without relaxation. The authors extensively studied the limiting continuum model in \cite{Watson_Kong_MacDonald_Luskin_2023,Quinn_Kong_Luskin_Watson_2025}. If instead we take $\eta_{\mathrm{mech}} \downarrow 0$, the strong relaxation or Allen-Cahn limit (See \cref{fig:relax}), we are able to formally derive a simplified ``chiral" approximation \cite{Tarnopolsky_Kruchkov_Vishwanath_2019} to the interlayer moir\'e potential where the interlayer AA and BB hopping magnitudes vanish. This derivation is given in the Supplementary Material, where we also discuss why the continuum approximation has yet to be justified in this parameter regime.

Some other parameter regimes also have physical relevance. The strong coupling or semiclassical limit, where $\eta_{\mathrm{elec}} \downarrow 0$ and $\eta_{\mathrm{mech}} \downarrow 0$ can be used to model the limit where the twist angle in TBG approaches zero. Aspects of this regime have been considered in the literature: the domain wall structure of minimizers of \eqref{eq:relax_optim_intro} in the regime where $\eta_{\text{mech}} \downarrow 0$ was considered in \cite{cazeauxRelaxationDomainWall2023}, while the density of states of \eqref{eq:intro_TB} was computed in the regime where $\eta_{\text{mech}} \downarrow 0$ and $\eta_{\text{elec}} \downarrow 0$  in \cite{relaxedblg23}, by considering a decreasing sequence of twist angles at fixed values for intra- and interlayer energies.
We may also consider the weak coupling or ``averaging'' limit, where $\eta_{\mathrm{elec}} \uparrow \infty$ and $\eta_{\mathrm{mech}} \uparrow \infty.$ In this case, the layers electronically and mechanically decouple, and the effective continuum model therefore consists of two decoupled Dirac operators on each layer, as observed numerically in \cite{Kong_Liu_Luskin_Watson_2024}. The limit corresponds to large twist angles, which is experimentally observed for $\theta \gtrsim 5^\circ$\cite{YooRelaxation2019}. Taking these limits would result in a different asymptotic model than that outlined in this paper. Obtaining these models rigorously and their convergence rates is left for future work.

\begin{table}[h!]
\centering
\caption{Summary of asymptotic parameter regimes and their corresponding physical limits}
\label{tab:parameter_regimes}
\begin{tabular}{lccl}
\toprule
\textbf{Regime} & $\eta_{\mathrm{elec}}$ & $\eta_{\mathrm{mech}}$ & \textbf{Resulting Model} \\ \midrule
Relaxed TBG & $\sim 1$ & $\sim 1$ & Standard MATBG with relaxation (Main focus) \\ [1ex]
Original BM & $\sim 1$ & $\uparrow \infty$ & Bistritzer-MacDonald, no relaxation \\ [1ex]
Allen-Cahn & $\sim 1$ & $\downarrow 0$ & Chiral model,  AA/BB hoppings vanish  \\ [1ex]
Semiclassical & $\downarrow 0$ & $\downarrow 0$ & Strong coupling, twist angle $\to 0$ \\ [1ex]
Weak Coupling & $\uparrow \infty$ & $\uparrow \infty$ & Decoupled Dirac, large twist angle 
\\ \bottomrule
\end{tabular}
\end{table}

\subsection{Related literature}\label{sec:related_lit}

This paper continues a line of work by the authors and collaborators \cite{Watson_Kong_MacDonald_Luskin_2023, Kong_Liu_Luskin_Watson_2024, Quinn_Kong_Luskin_Watson_2025} justifying moir\'e-scale continuum models of TBG starting from a discrete tight-binding model. All of these works assume the graphene bilayers are rigid, while the present work removes this assumption and extends the analysis into more physically realistic scenarios. Compared to these works where we expand the Bloch transformed tight-binding Hamiltonian in momentum space, we now utilize the two-scale structure of the Hamiltonian in real space (see \cref{eq:H_nondim_ms}). 
The slow variable enters this structure only through the local disregistry between the layers, which parametrizes the local atomic configuration following the configuration space approach to incommensurate bilayers of Canc\`es, Cazeaux, and Luskin \cite{genkubo17} and Massatt, Luskin, and Ortner \cite{dos17}.

 Our real space approach carries only integer powers of $\eps$ in the derivation of strain and relaxation, so the error estimate \cref{eq:intro_result_1} also involves only integer powers of $\eps$.
 In Quinn \textit{et al.} \cite{Quinn_Kong_Luskin_Watson_2025}, the convergence rate was controlled by the decay of the Fourier transform of the interlayer hopping function, which produces non-integer powers of the small parameter (as the distances to reciprocal lattice sites are not integer multiples of each other in a hexagonal lattice).
Lastly, strain and relaxation generate an intralayer moir\'e potential $\mathsf S_{jj}$ not present in previous works, which is a pseudo-electric scalar potential and a pseudo-magnetic vector potential from breaking the monolayer honeycomb structure.  

Effective continuum Hamiltonians for TBG have also been derived in different settings. Canc\`es, Garrigue, and Gontier \cite{Cances_Garrigue_Gontier_2023} formally derived a second-order PDE model of TBG starting from Density Functional Theory (DFT) instead of a tight-binding assumption. For graphene bilayers with smooth lattice deformation, continuum models have been derived by Balents \cite{balentsGeneralContinuumModel2019} and Vafek and Kang \cite{Vafek_Kang_2023} from microscopic tight-binding models. Our model differs from these works as we formulate the derivation in the Lagrangian frame, which we find gives a simpler route to similar PDE models. We also perform an asymptotic analysis in a small parameter regime rather than working at fixed physical parameter values, and obtain error estimates for the resulting approximation.

Electronic observables of incommensurate bilayers, such as the density of states (DoS), have also been studied. Starting from a tight-binding model of TBG, these observables can be approximated for rigid layers, as shown in real space by Massatt, Luskin, and Ortner \cite{dos17} and in momentum space by Massatt \textit{et al.}\ \cite{massattIncommensurateHeterostructuresMomentum2018}. Massatt, Carr, and Luskin \cite{relaxedblg23} further computed momentum-space electronic observables for relaxed tight-binding TBG. 
Similar to our setting, Quan, Watson, and Massatt \cite{quanConstructionAccuracyElectronic2025} constructed continuum models of incommensurate bilayers with arbitrary accuracy to a tight-binding model when comparing their DoS. Canc\`es and Meng \cite{cancesSemiclassicalAnalysisTwoscale2023} gave a detailed analysis of DoS in BM-type two-scale Hamiltonians using pseudodifferential calculus, and by Canc\`es \textit{et al.} \cite{cancesNumericalComputationDensity2026} studied numerical computations for approximating DoS in incommensurate structures.

Numerical methods for the direct computation of incommensurate systems have also been developed. Plane wave discretizations were proposed for eigenvalue problems by Zhou, Chen, and Zhou \cite{zhouPlaneWaveMethods2019}, and combined with layer-splitting time-stepping schemes for the time-dependent Schr\"odinger equation by Wang \textit{et al.} \cite{wangLayersplittingMethodsTimedependent2021}.
Plane wave approximations of the density of states were also analyzed by Wang \textit{et al.} \cite{wangConvergencePlanewaveApproximations2025}. Tu, Chen, and Massatt \cite{tuRelaxationIncommensurateStructures2026} have developed a variational framework for structural relaxation in incommensurate systems, with displacement fields defined on the configuration space, where the atomic displacements and electronic degrees of freedom are fully coupled. This is in contrast to how relaxation is computed in the present work, which relies on a fixed GSFE function.

Wave packets spectrally localized near degenerate points of the dispersion relation have also been studied for monolayer honeycomb structures and more general tight-binding models.
Fefferman and Weinstein \cite{feffermanWavePacketsHoneycomb2014} rigorously derived an effective equation for a continuum honeycomb Schr\"odinger operator. Li and Weinstein \cite{liPseudomagnetismStrainedDiscrete2026} derived an effective magnetic Dirac Hamiltonian for wave packets in a non-uniformly strained discrete honeycomb lattice. This is the monolayer counterpart of the intralayer pseudo-magnetic operator $\mathsf S_{jj}$ obtained here. Bal \textit{et al.} \cite{balMacroscopicApproximationTightbinding2026,bal2026EffectiveHamiltoniansAsymptotic} studied approximations of tight-binding models near degenerate points of the dispersion relation accounting for variations such as strain and twist using pseudo-differential operators, although without considering the effects of relaxation or identifying the regime \eqref{eq:param_reg_0}-\eqref{eq:param_regime}. The time validity of their first- and second-order approximations are similar to \cite{Quinn_Kong_Luskin_Watson_2025}. Bal \textit{et al.} \cite{balMathematicalModelsTopologically2023}  also analyzed topologically protected transport along the domain walls of relaxed TBG, which corresponds to the AB/BA structures in the strong-relaxation limit.

\subsection{Structure of this paper}

The structure of the remainder of our paper is as follows. We first introduce the lattice structure of twisted and strained bilayer graphene in \cref{sec:tbg_geometry}. We then introduce the notion of mechanical relaxation in \cref{sec:relax}. In \cref{sec:tb_nondim}, we introduce the tight-binding Hamiltonian, and present the fundamental multiscale model in \cref{eq:H_nondim_ms}. 

In \cref{sec:multiscale_derivation}, we first formally derive a continuum approximation via multi-scale expansion of the tight-binding model. In \cref{sec:convergence}, we present our main result (\cref{thm:leading_order}) on the convergence rate of the leading order model. In \cref{sec:physical}, we change the dimensionless model back to physical units, compare our result to the original Bistritzer-MacDonald model in \cref{sec:BM}, and discuss the pseudo-fields generated from strain and relaxation in \cref{sec:psuedo_fields}. To explore the effect of strain and relaxation on TBG, we compute the band structures for strained and relaxed TBG with various physical parameters in \cref{sec:bands}. Concluding remarks are given in \cref{sec:conclusion}. Proofs of the results and technical details are deferred to \cref{sec:appendix_nondim,sec:appendix_proof,sec:appendix_phys_deri}. The parameter regime where we can formally derive the chiral interlayer potential is discussed in the Supplementary Material.

\subsection{List of notations}

\begin{itemize}
	\item $\vec x = (x_1, x_2, \dots, x_n)^\top \in \mathbb R^n$ denotes a column vector.
	
	\item $A_j$ represents the fundamental matrix that generates a real space lattice $\mathcal R_j = A_j \mathbb Z^2$, and $B_j$ represents that of a reciprocal lattice $\mathcal R_j^*$. $A_\m$ and $B_\m$ represents moir\'e real and reciprocal matrices. We use $\vec R_j \in \mathcal R_j$ for real space lattice vectors, $\vec G_j \in \mathcal R_j^*$ for reciprocal lattice vectors, and $\vec R_\m, \vec G_\m$ for moir\'e real/reciprocal lattice vectors. 
	
	\item The tight-binding operators are denoted by regular $H$, the dimensionless continuum operators are denoted in san serif font $\mathsf H$, and physical continuum operators are in Fraktur font $\mathfrak H$.	 
	
	\item  Relaxation displacement fields: $\U_j$ denotes displacement in physical units, $\vec U_j$ denotes displacements in disregistry space, and $\vec u_j$ is the dimensionless counterpart to $\vec U_j$. 
	
	\item The gradient of $f : \mathbb R^n \to \mathbb R$ is $\nabla f(\vec x) = (\partial_1 f(\vec x), \dots \partial_n f(\vec n))$, and the Hessian matrix is $[\nabla^2 f(\vec x)]_{ij} = \partial_i\partial_j f(\vec x).$ This will be mostly used for expanding hopping functions from the tight-binding model.
	
	\item The Jacobian matrix of a vector valued function $\vec f = (f_1, \dots f_n)^\top : \mathbb R^m \to \mathbb R^n,$ is $[\mathbf D \vec f(\vec x)]_{ij} = \partial_j f_i(\vec x)$. The second derivative is a bilinear map $[\mathbf D^2 \vec f(\vec x)[ \vec p, \vec q]]_i = \vec p^\top \nabla^2  f_i(\vec x) \vec q.$
	
	\item For a multi-index $\vec \alpha = (\alpha_1, \alpha_2, \dots \alpha_n) \in \mathbb N_0^n$, we recall $\partial^{\vec \alpha} = \partial_1^{\alpha_1} \dots \partial_n^{\alpha_n}$, $|\vec \alpha| = \alpha_1 + \dots + \alpha_n$, $\vec\alpha! = \alpha_1!\dots\alpha_n!$, and for $\vec x \in \mathbb R^n$, $\vec x^{\vec \alpha} = x_1^{\alpha_1}\dots x_n^{\alpha_n}$.
\end{itemize}
We emphasize that $\vec R$ is a variable in physical unit, and in \cref{sec:tb_nondim} we introduce the dimensionless lattice vectors $\tilde{\vec R} = \vec R / a$. The tilde is dropped afterwards, so that $\vec R$ is dimensionless from then on. Lastly, $\vec X$ is the continuous moir\'e scale slow variable, it is evaluated at the dimensionless lattice sites $\vec X = \eps {\vec R}$. 
 
 Apart from $\vec X$ and $T$ which denote the slow spatial and temporal variable, capital letters such as $\vec R$ and $\vec G$ denote discrete lattice vectors or fixed points such as $\vec K$. Continuous variables such as $\vec x, \vec y, \vec r, \vec k$ and $t$ are lowercase, except for the occasional use of $\vec n$ as an element of $\mathbb Z^2$.

\section{The tight-binding model}

\subsection{Graphene, deformation, and moir\'e patterns for twisted and/or strained bilayers}\label{sec:tbg_geometry}

A graphene unit cell contains two atoms, and its primitive vectors form a Bravais lattice. The lattice can be described by matrix $A$, whose columns are the primitive lattice vectors. 
\begin{equation}
    A := (\vec a_1, \vec a_2), \quad \vec a_1 := \frac{a}{2}(1,\sqrt{3})^\top, \quad \vec a_2 := \frac{a}{2}(-1,\sqrt{3})^\top, 
\end{equation}
where $a\approx 2.5 \mathrm{ \AA}$ is the lattice constant. The graphene Bravais lattice $\mathcal{R}$ and a unit cell $\Gamma$ can be defined as 
\begin{equation}
    \mathcal{R} := \{ \vec R = A\vec n: \vec n\in \mathbb{Z}^2 \}, \quad 
    \Gamma=\{ A \vec \alpha : \vec \alpha \in [0,1)^{2} \}.
\end{equation}
Within a unit cell indexed by $\vec R$, there are two atoms at physical location $\vec R + \vec \tau^\A$ and $\vec R + \vec\tau^\B$, which we define as
\begin{equation} \label{eq:relative_shift}
\vec\tau^\A := \left(0, -\frac{a}{2\sqrt 3}\right)^\top, \quad \vec\tau^\B : = \left(0, \frac{a}{2\sqrt 3}\right)^\top.
\end{equation}
These atoms are in sub-lattices A and B respectively, and the relative shift between two sub-lattices $\delta$ is the minimum distance between two atoms in the same layer.

The reciprocal lattice vectors are defined through the dual relation $A^T B = 2\pi I$. Explicitly they are
\begin{equation}
    B := ( \vec{b}_1, \vec{b}_2 ), \quad \vec{b}_1 := \frac{4 \pi}{\sqrt 3 a} \left( \frac{\sqrt{3}}{2},\frac{1}{2} \right)^\top, 
    \quad \vec{b}_2 := \frac{4 \pi}{\sqrt 3 a} \left( - \frac{ \sqrt{3} }{2},\frac{1}{2} \right)^\top.
\end{equation}
Similarly we define the reciprocal lattice $\mathcal R^*$ and a fundamental cell $\Gamma^*$ (Brillouin zone) by
\begin{equation}
    \mathcal R^* := \left\{ \vec{G} = B \vec{n} : \vec{n} \in \mathbb{Z}^2 \right\}, \quad \Gamma^* := \left\{ B \vec \beta : \vec \beta \in \left[0,1\right)^2 \right\}.
\end{equation}
The Dirac points are high-symmetry points of the Brillouin zone that are invariant under $2\pi/3$ rotations up to reciprocal lattice vectors. They are 
\begin{equation}
    \vec{K} := \frac{ 4 \pi }{ 3 a } ( 1, 0 )^\top, \quad \vec{K}' := - \vec{K}.
\end{equation}
\begin{figure}[h!]
\includegraphics[width=.3\linewidth]{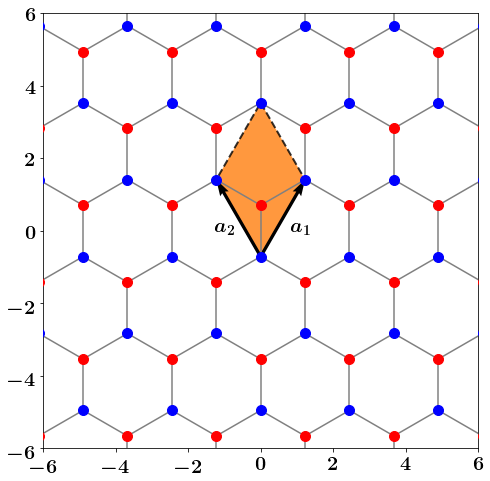}
\includegraphics[width=.3\linewidth]{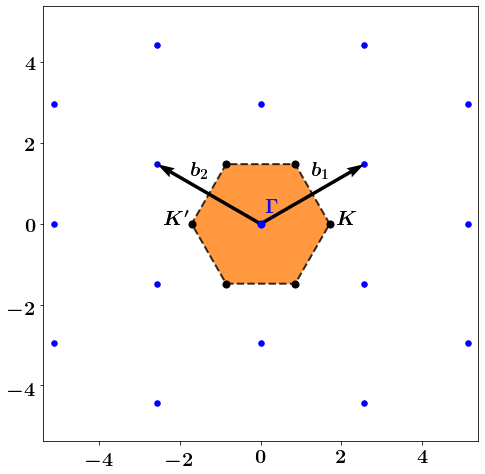}
\caption{Left: Graphene monolayer atomic structure, where sublattice A is colored in blue and sublattice B in red.
The lattice vectors are $\vec a_1$ and $\vec a_2$, and a unit cell is colored in orange. Right: Graphene monolayer reciprocal lattice colored in blue, and a fundamental cell (Brillouin zone) in orange. The reciprocal lattice vectors are $\vec b_1$ and $\vec b_2$ and the Dirac points $\vec K$ and $\vec K'$.}
\end{figure}

When two \textit{slightly mismatched} graphene layers are stacked on top of each other, a moir\'e pattern will emerge. We assume the mismatch is created by a \textit{uniform} deformation on the lattice. We can write the fundamental matrices of the deformed lattices as
\begin{equation}
	\strain_j \in \mathbb R^{2\times 2}, \quad A_j = \strain_j A, \quad \vec \tau_j^\sigma  = \strain_j \vec \tau^\sigma,
\end{equation}
where we make the Cauchy-Born assumption that sublattices move according to the uniform deformation \cite{Cauchy-Born}, and
where the strain matrices are
\begin{equation}\label{eq:strain_eps}
    \mathcal{F}_j = I + \mathcal{E}_j, \quad   \quad j \in \{1,2\},
\end{equation}
and the deformations are small, i.e., $\left\| \mathcal{E}_j \right\| \ll 1$. More precisely, we make the following assumption.
\begin{assumption}[Symmetric and small deformation]\label{as:small_deform}
We assume that 
\begin{equation}
	\Eps_1 = -\Eps_2 = \frac{\Eps}{2}, \quad \| \mathcal{E} \|_\mathrm{F} \ll 1.
\end{equation}
Here $\mathcal E$ measures the mismatch between two deformed lattices, and  $\| \cdot \|_\mathrm{F}$ denotes the Frobenius norm for matrices. Frobenius norm is used to define the moir\'e length scale later in this section. In particular, it follows that the $\mathcal{F}_j$ are invertible.
\end{assumption}

Assumption \ref{as:small_deform} covers linearized twists and uniform antisymmetric strain, the type of strain believed to most strongly affect twisted bilayer graphene's electronic structure \cite{Nakatsuji_Koshino_2022}. Layer asymmetric deformations could be considered with our methods at the cost of complicating the presentation. 


\begin{example} \label{ex:linearized_twist}
	For twisted bilayer graphene, it is natural to consider the deformation as rotation matrices
	\begin{equation}
	\strain_1 := \rot{-\theta/2}, \quad \strain_2 := \rot{\theta/2}, \quad 
		 \rot{\omega} :=
		\begin{pmatrix}
			\cos (\omega) & -\sin (\omega) \\
			\sin (\omega) & \cos (\omega)
		\end{pmatrix}.
	\end{equation}
	But these matrices do not satisfy \cref{as:small_deform}. Instead, we consider linearized rotation
	\begin{equation}
		 \strain_1 :=
		\begin{pmatrix}
			1 & \theta/2 \\
			-\theta/2 & 1
		\end{pmatrix},\quad
		 \strain_2 := 
		\begin{pmatrix}
			1 & -\theta/2 \\
			\theta/2 & 1
		\end{pmatrix},
	\end{equation}
	which is a valid approximation around the magic angle $\theta \approx 1.05^\circ$.
\end{example}

\begin{figure}[h!]
\includegraphics[width=.22\linewidth]{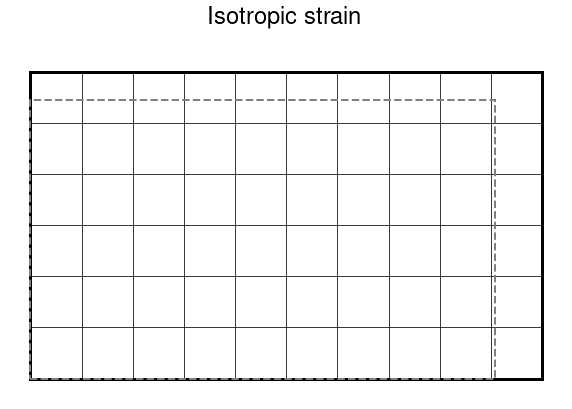}	
\includegraphics[width=.22\linewidth]{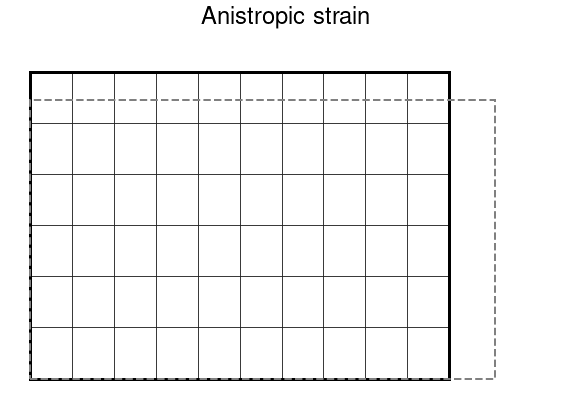}	
\includegraphics[width=.22\linewidth]{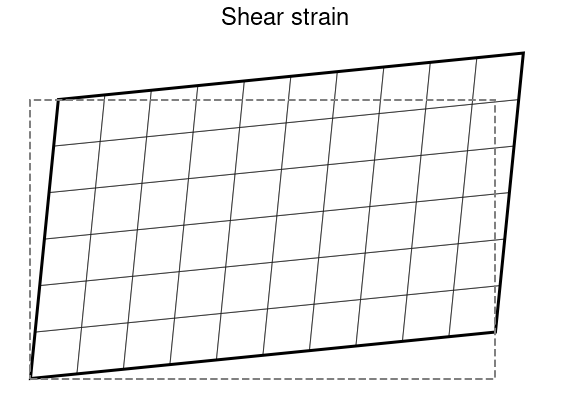}	
\includegraphics[width=.22\linewidth]{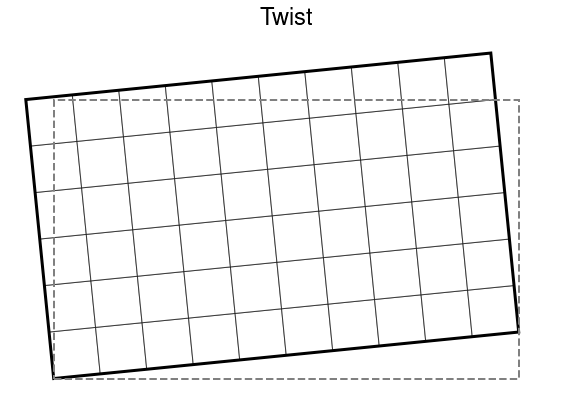}
\caption{\label{fig:strain_types} Example of the four types of strain acting on a square lattice. }	
\end{figure}

\begin{example}\label{ex:strain}
	In general, any uniform antisymmetric strain can be decomposed into the four fundamental modes that can be represented by \cite{biDesigningFlatBands2019}
	\begin{equation}
			\Eps = \begin{pmatrix}
 	\eps_+ + \eps_- & \eps_{xy} +\theta \\
  	\eps_{xy} -\theta & \eps_+ - \eps_-
 	\end{pmatrix},
	\end{equation} 
and $\strain_1 = I + \Eps/2$, $\strain_2 = I - \Eps/2$.
Here $\eps_+, \eps_-, \eps_{xy},$and $\theta \ll 1$ represent isotropic strain, anisotropic strain, shear strain, and twist, respectively (see \cref{fig:strain_types}). As these are all small deformations, compositions of different strain modes can be approximated up to linear order by summing the respective strain matrices.
\end{example}

The deformed Bravais lattice and unit cell are 
\begin{equation}
	\mathcal R_j := \{\vec R_j = A_j \vec n : \vec n \in \mathbb Z^2\}, \quad \Gamma_j := \{A_j \vec \alpha : \vec \alpha \in [0,1)^2\}.\end{equation}
To ensure the relation $A_j^\top B_j = 2\pi I$ is still preserved, the reciprocal fundamental matrix is generated by $B_j = \strain_j^{-\top} B$. The corresponding reciprocal lattice, fundamental cell, and $\vec{K}$ points are defined as
\begin{equation}
    \mathcal R_j^* := \left\{ \vec{G}_j = B_j \vec{n} : \vec{n} \in \mathbb{Z}^2 \right\}, \quad \Gamma^*_j := \left\{ B_j \vec \beta : \vec \beta \in \left[0,1\right)^2 \right\}, \quad \vec K_j = \strain_j^{-T}\vec K.
\end{equation}
Note that the strained $\vec K_j$ are no longer invariant under $2\pi/3$ rotation for anisotropic and shear strain defined above.

\begin{assumption}[Existence of two-dimensional moir\'e]\label{as:moire}
We fix an invertible matrix $\bar \Eps $ with $\| \bar \Eps \|_{\mathrm F} = 1$, and assume that there exists  $0 < \eps \ll 1$ such that the strain matrix is
\begin{equation}
	\Eps := \eps \bar\Eps.
\end{equation}
This guarantees the existence of a two-dimensional moir\'e pattern for the mismatched lattices. Since
	\begin{equation}
		\strain_1^{-1} - \strain_2^{-1} =  \strain_1^{-1}(\strain_2 - \strain_1) \strain_2^{-1} = - \strain_1^{-1}\Eps \strain_2^{-1},
	\end{equation}
we have that the matrix $(\strain_1^{-1} - \strain_2^{-1})$ is invertible. 
\end{assumption}

Under \cref{as:small_deform}, we can define the moir\'e fundamental reciprocal lattices as the difference between the  mismatched reciprocal lattices
\begin{equation}
	B_\m := B_1 - B_2 = (\strain_1^{-1} - \strain_2^{-1})^\top B, \quad \mathcal R_\m^* := \left\{ \vec{G}_\m = B_\m \vec{n} : \vec{n} \in \mathbb{Z}^2 \right\}.
\end{equation}
An important quantity is the momentum shift $\vec q_1$, defined as the difference of the $\vec K$ points between layers
\begin{equation}
	\vec q_1 := \vec K_1 - \vec K_2 = (\strain_1^{-1} - \strain_2^{-1})^\top \vec K.
\end{equation}
Under \cref{as:moire}, we can define the real space moir\'e lattice
\begin{equation} \label{eq:A_m_def}
	A_\m := 2\pi B_\m^{-\top} = (\strain_1^{-1} - \strain_2^{-1})^{-1}A, \quad \mathcal R_\m := \left\{ \vec{R}_\m = A_\m \vec{n} : \vec{n} \in \mathbb{Z}^2 \right\}.
\end{equation}
We can then define a moir\'e length by $a_\m := \frac{1}{\sqrt{2}} \| A_\m \|_\mathrm{F}$ where the factor of $\sqrt{2}$ is included by analogy with $a = \frac{1}{\sqrt{2}}\|A\|_\mathrm{F}$. Note that when the moir\'e is generated by twist, $a_\m$ is simply the magnitude of the primitive moir\'e lattice vectors, but more generally moir\'e primitive lattice vectors can have different magnitudes. This is the reason for considering the Frobenius matrix norm rather than the spectral norm throughout this section. We will see below that the moir\'e lattice defined in this way is exactly the period of the interpolated interlayer disregistry; see Section \ref{sec:relax}.

The simplest case where \cref{as:moire} fails is when the deformation produces a one-dimensional moir\'e pattern.
\begin{example}[Rank-deficient and 1D moir\'e]
Consider a horizontal, uniaxial simple shear with
\begin{equation}
\Eps = \begin{pmatrix}
			0 & \eps_0 \\
			0 & 0
		\end{pmatrix}, \quad
\strain_1 = \begin{pmatrix}
			1 & \eps_0/2 \\
			0 & 1
		\end{pmatrix},\quad
\strain_2 = \begin{pmatrix}
			1 & -\eps_0/2 \\
			0 & 1
		\end{pmatrix}.
\end{equation}
In this case, $\strain_1^{-1} - \strain_2^{-1}$ does not have full rank, and the deformation creates a one-dimensional moir\'e pattern \cite{cazeauxRelaxationDomainWall2023}. The moir\'e pattern can be derived by considering the Moore–Penrose inverse of $\strain_1^{-1} - \strain_2^{-1}$.
\end{example}
	
When both \cref{as:small_deform} and \cref{as:moire} are satisfied, we can estimate the 
moir\'e length by noticing
\begin{equation} 
\begin{aligned}
	 A_\m & = (\strain_1^{-1} - \strain_2^{-1})^{-1}A = - \left(I - \frac{\Eps}{2}\right) \Eps^{-1} \left(I + \frac{\Eps}{2} \right) A  =   \left(\frac{\Eps}{4} - \Eps^{-1} \right) A.
\end{aligned}
\end{equation}
In particular, the ratio of atomistic length and the moir\'e length  $ a / a_\m$ is comparable to $\| \Eps \|_\mathrm{F} = \eps $ as $\eps \downarrow 0$, which makes multiple-scales analysis applicable. The shape of a moir\'e unit cell depends on $\bar\Eps$ introduced in \cref{as:moire}. 

For a concrete example, consider the linearized twist in \cref{ex:linearized_twist} with
\begin{equation}
	\Eps = \begin{pmatrix}
			0 & \theta \\
			- \theta & 0
		\end{pmatrix}, \quad 
	\Eps^{-1} = \begin{pmatrix}
			0 & - 1 / \theta \\
			1 / \theta & 0
		\end{pmatrix}, \quad 0 < \theta \ll 1.
\end{equation}
In this case the moir\'e lattices are
\begin{equation}
	A_\m = \left(\frac{\theta}{4} + \frac{1}{\theta} \right) \cdot
	\begin{pmatrix}
	0 & 1 \\ -1 & 0	
	\end{pmatrix} A,
\end{equation} 
so that $\| A_\m \|_\mathrm{F} =  \frac{4 + \theta^2 }{4\theta}  \| A \|_\mathrm{F}$. We have an explicit asymptotic expansion  $a / a_\m =  \frac{4\theta}{4 + \theta^2 }  \sim \theta$ as $\theta \downarrow 0$.



\subsection{Modeling relaxation via disregistry-dependent displacement functions}
\label{sec:relax}

For simplicity, we first consider mechanical relaxation without sublattice dependence, or equivalently two layers with one atom per unit cell. At the origin, the atoms for both layers are directly on top of each other. Two equivalent models of continuum approximations were proposed in \cite{cazeaux2018energy}. First, we can assume the mechanical relaxation can be described by continuous displacement fields that are periodic with respect to the moir\'e lattice, i.e., functions on the moir\'e torus $\U_j : \Gamma_\m \to \mathbb R^2$. We will only consider in-plane relaxation in this work. This implies there are no out of plane corrugation effects in graphene bilayers \cite{dai2016twisted}, which is left for future work. 
 The atoms are moved through
\begin{equation}
	\vec R_1 \mapsto \vec R_1 + \U_1(\vec R_1), \quad \vec R_2 \mapsto \vec R_2 + \U_2(\vec R_2).
\end{equation}

Equivalently, we can consider the displacement fields to be functions of local disregistry. For any $\vec R_2$, its disregistry with respect to the opposite lattice $\mathcal R_1$ is the unique  $\vec x \in \Gamma_1$ such that $\vec R_2 = \vec x + \vec R_1'$ for some $\vec R_1' \in \mathcal R_1$.
The continuous interpolation of disregistry can be defined through the matrices
\begin{equation}
\begin{split}
  \gamma_1 := I - \strain_1 \strain_2^{-1}, \quad  \gamma_2 := \strain_2 \strain_1^{-1} - I. 
\end{split}
\end{equation}
Acting on lattice sites, the disregistry matrix gives $\gamma_1 \vec R_2 = \vec R_2 - \widetilde{\vec R}_1$ for $\widetilde{\vec R}_1 = \strain_1\strain_2^{-1} \vec R_2 \in \mathcal R_1$, so the $\gamma_1\vec R_2$ is the disregistry up to some lattice translation in layer 1.  The disregistry $\gamma_2$ of layer $1$ with respect to layer $2$ is $\strain_2 \strain_1^{-1} - I$ rather than $I-\strain_2 \strain_1^{-1}$  since it corresponds to a frame with normal pointing from layer $1$ to layer $2$ rather than from layer $2$ to layer $1.$
We then assume the displacement fields are defined on the tori
\begin{equation}
	\vec R_1 \mapsto \vec R_1 + \vec U_1(\gamma_2 \vec R_1), \quad \vec R_2 \mapsto \vec R_2 + \vec U_2(\gamma_1\vec R_2), \quad \vec U_1 : \Gamma_2 \to \mathbb R^2, \quad \vec U_2:\Gamma_1 \to \mathbb R^2.
\end{equation}

We see these two models are equivalent as real space displacements can be related to disregistry space displacements by
\begin{equation}\label{eq:def_u_cont}
 \begin{split}
 	 	\U_1(\vec R_1) = \vec U_1(\gamma_2 \vec R_1), \quad 
 	 	\U_2(\vec R_2) = \vec U_2(\gamma_1 \vec R_2).
 \end{split}
 \end{equation}
 The disregistry matrices map moir\'e unit cells to atomistic unit cells, 
\begin{equation}\label{eq:gamma_period}
	\gamma_1 A_\m = A_1, \quad \gamma_2 A_\m = A_2,
\end{equation}
 from which we see that periodicity of $\vec U_1$ and $\vec U_2$ with respect to the unit cells of each layer implies the moir\'e periodicity of the real space displacement, 
and vice versa. We consider the moir\'e lattice to be defined as the period of the interpolated interlayer disregistry, i.e., as the lattice generated by vectors $\vec P$ such that $\gamma_1 \vec P = \vec R_1$ for $\vec R_1 \in \mathcal R_1$, in which case equation \eqref{eq:gamma_period} actually defines $A_\m$. A short calculation shows that \eqref{eq:gamma_period} implies the equivalent definition \eqref{eq:A_m_def}. Note that because the moir\'e is defined via the continuously interpolated disregistry no assumption is necessary on commensurability of the layer Bravais lattices.

We observe that the norm of $\gamma_j$ is on the same order as $\eps$ in the sense that
there exist positive constants $C_1, C_2 > 0$ such that $C_1 \varepsilon \leq \| \gamma_j \| \leq C_2 \varepsilon$.
Since $\U_j$ is periodic on the moir\'e lattice, we have from \cref{eq:gamma_period} that $\vec U_j$ is periodic with respect to lattice shifts in layer $P_j$, where we use $P_1=2$ and $P_2=1$ to denote the opposite layer.  
Using symmetries, we can assume without loss of generality that the configuration space displacement functions average out to be zero
\begin{equation}
	 \fint_{\Gamma_{P_j}} \vec U_j(\vec x) \dee \vec x = 0, \quad \fint_{\Gamma_{\m}}  \U_j(\vec x) \dee \vec x = 0, \quad j\in \{1,2\}.
\end{equation}
 We also impose the following crucial assumption on the derivatives of displacement functions in disregistry space, so that they are independent of the small parameter $\eps$. 

\begin{assumption}[Regularity of displacement functions]\label{as:displacement}
We assume that $\vec U_1, \vec U_2$ are odd, and have bounded fourth derivatives. There exists $\kappa > 0$ independent of $\eps$ such that for any multi-index $\vec\alpha \in \mathbb N_0^2$,
\begin{equation}
	\max_{\vec x \in\Gamma_{P_j}} \| \partial^{\vec \alpha} \vec U_j(\vec x) \| < \kappa, \quad |\vec\alpha|\leq 4.
	\end{equation}
\end{assumption}
To see that this makes the real space displacements slowly varying, note that if $\mathbf D \vec U_j(\vec x)$ is the Jacobian of $\vec U_j(\vec x)$, after a change of variables we conclude that the real space displacements $\vec \U_j$ satisfies $\| \mathbf D \vec \U_j\| \leq C_2\kappa\eps$, so that the real space displacement is slowly varying. 

\begin{remark}
	We note that only second derivatives of $\vec U_j$ are required for a formal derivation of the continuum model. The higher derivatives controls the smoothness of coefficients in the PDE Hamiltonian, which further bound the Sobolev norms of the functions that the continuum Hamiltonian acts on in \cref{lem:sobolev_norms}. The regularity of $\vec U_j$ is determined by the interlayer coupling energy \cite[Theorem 4.10]{cazeaux2018energy}, which we will introduce later in this section. 
\end{remark}

\begin{figure}[h!]
\includegraphics[width=.65\linewidth]{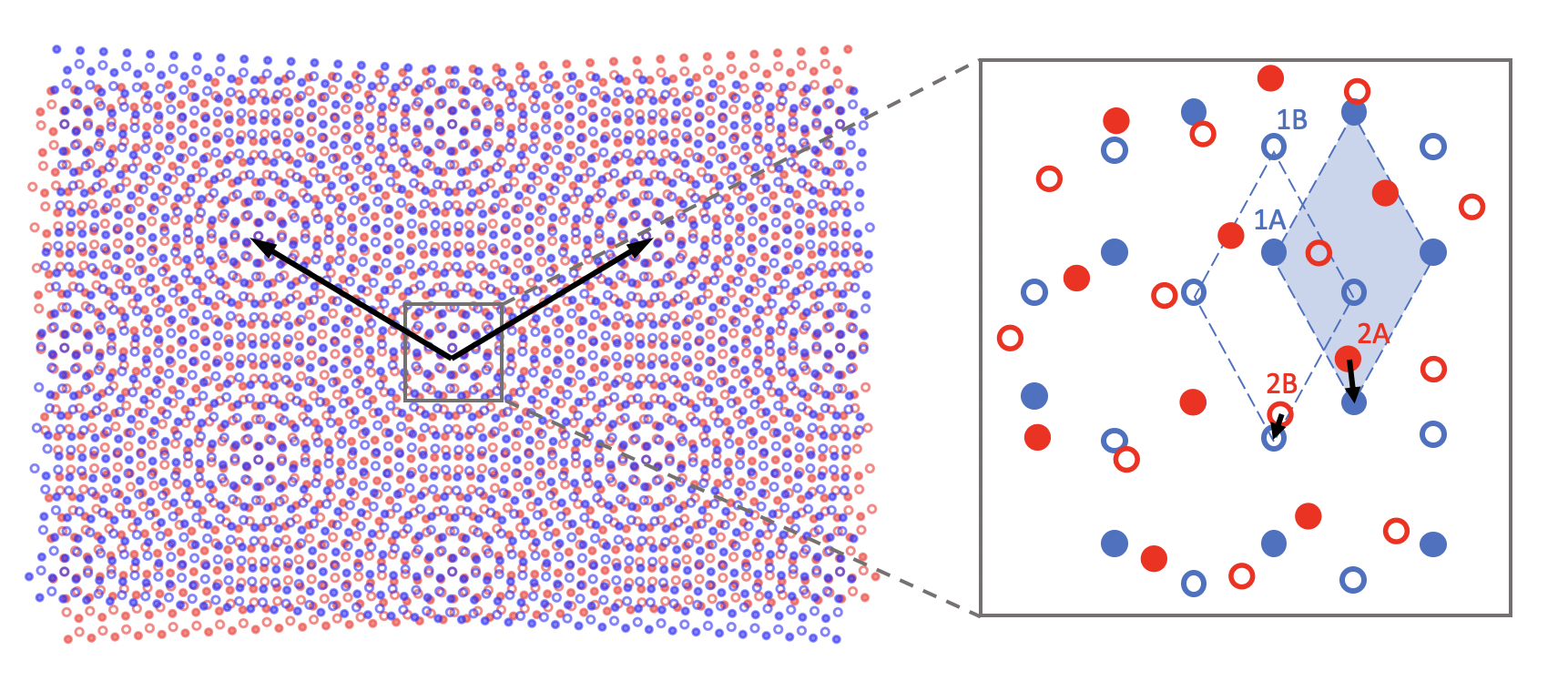}	 \hfill
\includegraphics[width=.3\linewidth]{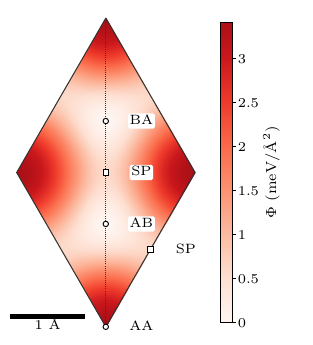}
\caption{Left: The atomistic configuration of twisted bilayer graphene and the moir\'e lattice vectors. The inset includes two examples of disregistry of an atom on layer 2 using the fundamental cell of layer 1 (in the same sublattice). Right: The GSFE of graphene in disregistry space with physical parameters \cite{relaxphysics18}. \label{fig:gsfe} 
}
\end{figure}

We will justify \cref{as:displacement} using physical parameters of twisted bilayer graphene around the magic angle.
The total mechanical energy in the system is modeled through the energy functional for real space displacements \cite{cazeaux2018energy,relaxphysics18}
\begin{equation}\label{eq:relax_optim}
	\mathcal E [\U_1, \U_2] := \sum_{j=1}^2 \mathcal E_\mathrm{intra}(\U_j) +  \mathcal E_\mathrm{inter}(\U_1 -  \U_2).
\end{equation}
The intralayer elastic energy can be approximated by the linearized elasticity
\begin{equation}\label{eq:relax_intra}
    \mathcal E_\mathrm{intra}(\U) := \fint_{\Gamma_\m} \frac{\lambda}{2} (\operatorname{div} \U )^2 + \mu \vec\eps(\U) : \vec\eps(\U) \dee \vec x, \quad \vec\eps(\U) := \frac{1}{2}\left(\mathbf D \U + \mathbf D \U ^\top \right),
\end{equation}
where $\lambda, \mu>0$ are the Lam\'e parameters of graphene. We assume that these parameters are the same for slightly deformed graphene as well. The interlayer misfit energy can be approximated by
\begin{equation}\label{eq:relax_inter}
    \mathcal E_\mathrm{inter}(\mathfrak v) := \frac{1}{2} \fint_{\Gamma_\m} \Phi_1(\gamma_2 \vec x - \mathfrak v(\vec x)) + \Phi_2(\gamma_1 \vec x - \mathfrak v (\vec x)) \dee \vec x.
\end{equation}
Here $\Phi_1: \Gamma_2 \to \mathbb R$ and $\Phi_2: \Gamma_1 \to \mathbb R$ are the generalized stacking fault energies (GSFE). They are assumed to have the form
\begin{equation}\label{eq:gfse}
	\Phi_1(\vec X) = C_\Phi \phi(2\pi A_2^{-1} \vec X), \quad \Phi_2(\vec X) = C_\Phi \phi(2\pi A_1^{-1} \vec X),
\end{equation}
where $\phi$ is a dimensionless smooth periodic function on defined on $[0,2\pi)^2$ and $C_\Phi$ controls the typical stacking fault energy scale. For graphene, the GSFE is maximized at the AA configuration and minimized at the AB and BA configurations, which are connected through saddle points (see \cref{fig:gsfe}). The regularity of $\phi$ determines the existence and regularity of local minimizers of the functional \cref{eq:relax_optim}. For a detailed discussion, see \cite{cazeaux2018energy,cazeauxRelaxationDomainWall2023}. The one-dimensional analog of \eqref{eq:relax_optim} has been formally derived from an atomic-scale model defined via interatomic potentials \cite{zhouFormalJustificationContinuum2025}, and convergence of the minimizers of a one-dimensional atomic-scale model to those of a continuum limit functional is proved in \cite{lanContinuumLimitOneDimensional2026}.

After a change of variables, we can rewrite the energy functional \cref{eq:relax_optim} so that it depends on disregistry space displacements
\begin{equation}\label{eq:relax_optim_disregistry}
	\tilde{\mathcal E} [\vec U_1, \vec U_2] := \sum_{j=1}^2 \tilde{\mathcal E}_{j}(\vec U_j) +  \tilde{\mathcal E}_\mathrm{inter}(\vec U_1,  \vec U_2).
\end{equation}
From \cref{eq:def_u_cont}, the derivatives on $\U_j$ can rewritten using chain rules  
\begin{equation}
	\mathbf D \U_1(\vec x) =  \mathbf D  \vec U_1(\gamma_2 \vec x)  \gamma_2 , \quad \mathbf D \U_2(\vec x) = \mathbf D  \vec U_2(\gamma_1 \vec x) \gamma_1 .
\end{equation}
By introducing a change of variables  $\vec y = \gamma_2 \vec x$,  the intralayer elastic energy for disregistry space displacements in layer 1 is
\begin{equation}\label{eq:intralayer_disregistry}
\begin{gathered}
	 \tilde{\mathcal E}_1 (\vec U_1) = \fint_{\Gamma_{2}}  \frac{\lambda}{2}\Tr(\mathbf D \vec U_1(\vec y) \gamma_2 )^2 + \mu \vec\eps_{\gamma_2}(\vec U_1) : \vec\eps_{\gamma_2}(\vec U_1) \dee \vec y, \\
	 \vec \eps_{M}(\vec U) := \frac{1}{2}\left((\mathbf D \vec U) M + M^\top (\mathbf D  \vec U)^\top \right).
\end{gathered}
\end{equation}
The elastic energy therefore is on the scale of $\eps^2 (\lambda + \mu)$. We can introduce dimensionless operators $W_j$ such that
\begin{equation}
		\tilde{\mathcal E}_j (\vec U_j) = \eps^2(\lambda + \mu) W_j(\mathbf D \vec U_j).
\end{equation}

Further introducing a change of variables $\vec z = \gamma_1 \vec x$, the interlayer misfit energy is 
\begin{equation}\begin{aligned}\label{eq:interlayer_disregistry}
 \tilde {\mathcal E}_\mathrm{inter}(\vec U_1, \vec U_2)  = & \frac{1}{2} \fint_{\Gamma_2}  \Phi_1(\vec y - \vec U_1(\vec y) + \vec U_2(\gamma_1\gamma_2^{-1}\vec y)) \dee \vec y   \\
  &  \quad + \frac{1}{2} \fint_{\Gamma_1}  \Phi_2(\vec z + \vec U_2(\vec z) - \vec U_1(\gamma_2\gamma_1^{-1}\vec z)) \dee \vec z.
\end{aligned}\end{equation}
The typical interlayer energy scale is still $C_\Phi$ after the change of variables, so we can write
\begin{equation}
	 \tilde {\mathcal E}_\mathrm{inter}(\vec U_1, \vec U_2)  = C_\Phi V(\vec U_1, \vec U_2).
\end{equation}

The optimization problem \cref{eq:relax_optim} is thus transformed into the dimensionless problem
\begin{equation}\label{eq:relax_optim_nd}
	\tilde{\mathcal E}_{\mathrm{nondim}} [\vec U_1, \vec U_2] := \eta_{\mathrm{mech}} \sum_{j=1}^2 W_j(\mathbf D \vec U_j) + V(\vec U_1, \vec U_2), \quad \eta_{\mathrm{mech}} := \frac{\eps^2(\lambda + \mu)}{C_\Phi}.
\end{equation}


We conclude that the estimates on the optimal displacements $\vec U_\ell$ depend only on the dimensionless parameter $\eta_{\mathrm{mech}}$, which is first introduced in \cref{eq:eta_def}. When the intralayer energy scale is much larger than the interlayer energy scale, or $\eta_{\mathrm{mech}} \gg 1$, relaxation is essentially negligible. In the opposite situation, relaxation is strong, leading to the formation of sharp domain walls at the boundaries of each moir\'e cell whose variation is rapid compared to the moir\'e period \cite{cazeauxRelaxationDomainWall2023}. 

In fact the elastic parameters for graphene are $\lambda = 7.241 \text { eV}/\mathrm{\r{A}}^2$ and $\mu = 9.035 \text { eV}/\mathrm{\r{A}}^2$, while the interlayer stacking energy parameter is $C_\Phi =  3.68  \text { meV}/\mathrm{\r{A}}^2$ \cite{relaxphysics18}. Therefore at the magic angle $\eps \approx  \theta_{\mathrm{MA}} \approx 1^\circ$, we have the remarkable fact that $\eta_{\mathrm{mech}} \approx 1.26$,  so that the intralayer elasticity in configuration space is essentially balanced with the interlayer stacking. In particular, it is reasonable to assume that the derivatives of $\vec U_j$ are independent of $\eps$ as we take the $\eps \downarrow 0$ limit at fixed $\eta_{\text{mech}}$, which makes it more convenient to work with the disregistry based displacement functions. The real space displacement functions $\U_j$ are instead functions varying over the scale $a$ exactly over the length of a single moir\'e period $a_\m$.

To reintroduce the sublattice degrees of freedom, we make the additional assumption that sublattice atoms relax by
\begin{equation}
	\vec R_1 + \vec \tau_1^\sigma \mapsto \vec R_1 + \vec \tau_1^\sigma + \vec \U_1(\vec R_1 + \vec \tau_1^\sigma), \quad
	\vec R_2 + \vec \tau_2^\sigma \mapsto \vec R_2 + \vec \tau_2^\sigma + \vec \U_2(\vec R_2 + \vec\tau_2^\sigma).
\end{equation}
We can view this as a Cauchy-Born assumption \cite{Cauchy-Born}, or as assuming that the disregistry of atoms in each sublattice are calculated by comparing them to the same sublattice of the opposite layer.
To see this, note that in disregistry space we have
\begin{equation}
	\U_1(\vec R_1 + \vec \tau_1^\sigma) = \vec U_1 (\gamma_2(\vec R_1 + \vec \tau_1^\sigma)) 
	, \quad
	 \U_2(\vec R_2 + \vec \tau_2^\sigma) = \vec U_2 (\gamma_1(\vec R_2 + \vec \tau_2^\sigma)), 
\end{equation}
where $\vec U_j$ are the converged minimizers to \cref{eq:relax_optim_nd}. This is a valid generalization since for each $\vec R_2 \in \mathcal R_2$, there is $\widetilde{\vec R}_1 = \strain_1 \strain_2^{-1}\vec R_2 \in \mathcal R_1$ such that 
$ \gamma_1(\vec R_2 + \vec \tau_2^\sigma) =  \vec R_2 - \widetilde{\vec R}_1 + \vec \tau_2^\sigma  - \vec \tau_1^\sigma$,
and that $\gamma_1(\vec R_2 + \vec \tau_2^\sigma)$ measures (up to lattice translations in $\mathcal R_1$) the relative position of A/B sublattice in layer 2 to the same sublattice in layer 1, encoded by $ \vec \tau_2^\sigma - \vec\tau_1^\sigma$ since the sublattice shifts moves the atoms so they are no longer on top of each other at origin.

\subsection{Bilayer tight-binding Hamiltonian with relaxation and non-dimensionalization} 
\label{sec:tb_nondim}
The single-particle dynamics of electrons in graphene bilayers can be described by the Schr\"odinger equation
\begin{equation} \label{eq:schrodinger}
	i\hbar\partial_t \psi = H_{\mathrm{TB}}  \psi,  \quad \psi(0) = \psi_0.
\end{equation}
The wave functions $\psi$ are evaluated on the lattice sites, and can be decomposed into layer and sublattice degrees of freedom
\begin{equation}
	\psi = (\psi_{1,\A}, \psi_{1,\B}, \psi_{2,\A}, \psi_{2,\B})^\top, \quad \psi \in \mathcal H := \ell^2(\mathcal R_1; \mathbb C^2) \oplus \ell^2(\mathcal R_2; \mathbb C^2).
\end{equation} 
The Hamiltonian $H_{\mathrm{TB}} :   \mathcal H \to \mathcal H$ is a self-adjoint operator that acts on wave functions through
\begin{equation}
	H_{\mathrm{TB}}\psi = 
	\begin{pmatrix}
		H_{11} & H_{12} \\ H_{12}^\dagger & H_{22}
	\end{pmatrix}
	\begin{pmatrix}
		\psi_1 \\ \psi_2
	\end{pmatrix}.
\end{equation}

For simplicity we will state only the layer 1 rows of the Hamiltonian ($(H_{\mathrm{TB}}\psi)_{\vec R_1}$), the layer 2 rows can be derived by exchanging the layer indices.
The Hamiltonian has the form
\begin{equation}\label{eq:H_tot}
\begin{split}
(H_{\mathrm{TB}} \psi)_{\vec R_1,\sigma} 	 = & \;  (H_{11} \psi_1)_{\vec R_1,\sigma} +   (H_{12} \psi_2)_{\vec R_1,\sigma}\\
= & \sum_{\vec R_1'\in\mathcal R_1} \sum_{\sigma'} \mathfrak h_{11}^{\sigma\sigma'}(\vec R_1 ,\vec R_1' )\psi_{\vec R_1',\sigma'} + \sum_{\vec R_2'\in\mathcal R_2} \sum_{\sigma'} \mathfrak h_{12}^{\sigma\sigma'}(\vec R_1, \vec R_2')\psi_{\vec R_2',\sigma'}.
 \end{split}
\end{equation}
The tight-binding model is parameterized by the overlap of localized Wannier functions. Here we assume a minimal model, where the hopping depends on the physical displacement vector between atom sites after strain and relaxation.
The hopping between atoms on the same layer $\mathfrak h_{11}^{\sigma\sigma'}$ is described by a intralayer hopping function $\mathfrak h_{\mathrm{intra}}$\begin{equation}\label{eq:h_intra_def}
	\mathfrak h_{jj}^{\sigma\sigma'}(\vec R_j,\vec R_j') := \mathfrak h_{\mathrm{intra}}(\vec R_j + \vec \tau_j^\sigma + \vec U_j(\gamma_{P_j} (\vec R_j +  \vec \tau_j^\sigma )) - \vec R_j' - \vec \tau_j^{\sigma '} - \vec U_j(\gamma_{P_j} (\vec R_j' + \vec \tau_j^{\sigma '}))).
\end{equation}
Similarly, the hopping between atoms on different layers is described by an interlayer hopping function $\mathfrak h_{\mathrm{inter}}$
\begin{equation}\label{eq:h_inter_def}
	\mathfrak h_{12}^{\sigma\sigma'}(\vec R_1, \vec R_2) := \mathfrak h_{\mathrm{inter}}(\vec R_1 + \vec \tau_1^\sigma + \vec U_1(\gamma_2(\vec R_1+ \vec \tau_1^\sigma) ) - \vec R_2 - \vec\tau_2^{\sigma'} - \vec U_2(\gamma_1( \vec R_2 + \vec\tau_2^{\sigma'}))).
\end{equation}

It is then natural to non-dimensionalize the Hamiltonian and the wavefunctions. We first introduce the dimensionless length by setting the lattices to
\begin{equation}
	\t{\vec R_j} = \vec R_j /a, \quad \t {\vec \tau}_j^\sigma := \vec\tau_j^{\sigma} / a, \quad j \in \{1, 2\}, \, \sigma \in \{\A, \B\},
\end{equation}
The disregistries are already dimensionless quantities. We make their magnitudes explicit by setting a $\eps-$scaled disregistry
\begin{equation}
	\bar {\gamma}_j := \gamma_j / \eps.
\end{equation}
We then non-dimensionalize the disregistry dependent displacement
\begin{equation}
	\vec u_j (\tilde{\vec X}) := \frac{1}{a} \vec U_j(\vec X),
\end{equation}
so that the disregistry space displacement functions are transformed into
\begin{equation}
\begin{split}
	&   \vec u_1 \left( \bar{\gamma}_2 \eps (\t{\vec R}_1+ \t{\vec{\tau}}_1^\sigma) \right)=\frac{1}{a} \vec U_1\left( \gamma_2 ({\vec R}_1 + \vec{\tau}_1^\sigma ) \right), \\
	&  \vec u_2 \left( \bar{\gamma}_1 \eps (\t{\vec R}_2+ \t{\vec{\tau}}_2^\sigma) \right)=\frac{1}{a} \vec U_2\left( \gamma_1 ({\vec R}_2 + \vec{\tau}_2^\sigma ) \right)  . \\\end{split}
\end{equation}

We also rescale the hopping functions by their typical energies
\begin{equation}
	h_{\mathrm{intra}}(\tilde{\vec X}) := \frac{1}{E_{\mathrm{intra}}} \mathfrak h_{\mathrm{intra}}( \vec X), 	\quad h_{\mathrm{inter}}(\tilde{\vec X} ) := \frac{1}{E_{\mathrm{inter}}} \mathfrak h_{\mathrm{inter}}(\vec X). 
\end{equation}

With the appropriate length and energy scale, we introduce the dimensionless time
\begin{equation}
	 \t t := \frac{ E_{\mathrm{intra}}t}{\hbar }.
\end{equation}
The wave function should also depend on dimensionless spatial and temporal variables
\begin{equation}
	 \t \psi_{\t{\vec R}_j, \sigma}(\t t) := \psi_{\vec R_j,\sigma}(t).
\end{equation}

Lastly, we introduce the following assumption on the interlayer energy.
\begin{assumption}
	We assume the layers are weakly coupled. That is, the ratio  of typical interlayer hopping energy and intralayer hopping energy is on the same scale as $\eps$,
\begin{equation}
	\frac{E_\mathrm{inter}}{E_\mathrm{intra}} =  \frac{\eps}{\eta_{\mathrm{elec}}},
\end{equation}
where $\eta_{\mathrm{elec}}$ is the constant introduced in \cref{eq:eta_def}. To simplify the algebra, we further assume that $\eta_{\mathrm{elec}} = 1$ in this work. 
\end{assumption}

The non-dimensionalized tight-binding Schr\"odinger equation, Hamiltonian, and hopping functions are then
\begin{equation}
		i \partial_{\t t} \t \psi =\t H_{\mathrm{TB}} \t \psi,
\end{equation}
\begin{equation}\label{eq:H_nondim}
\begin{split}
		\left( \t H_{\mathrm{TB}} \t \psi \right)_{\t{\vec R}_1, \sigma} = \sum_{\vec n'}\sum_{\sigma'}  h_{11}^{\sigma\sigma'}(\t{\vec R}_1, \t{\vec R}'_1)\t \psi_{\t{\vec R}'_1, \sigma'} + \sum_{\vec n'}\sum_{\sigma'}  h_{12 }^{\sigma\sigma'}(\t{\vec R}_1, \t{\vec R}'_2) \t \psi_{\t{\vec R}'_2, \sigma'},
\end{split}
\end{equation}
with 
\begin{equation}\label{eq:h_11_def}
	h_{11}^{\sigma\sigma'}(\t{\vec R}_1, \t{\vec R}'_1) = h_{\mathrm{intra}}\left(\t{\vec R}_1 + \t{\vec{\tau}}_1^\sigma  + \vec u_1 \left( \bar{\gamma}_2 \eps (\t{\vec R}_1+ \t{\vec{\tau}}_1^\sigma) \right) - \t{\vec R}'_1 - \t{\vec{\tau}}_1^{\sigma'} - \vec u_1 \left( \bar{\gamma}_2 \eps (\t{\vec R}_1'+ \t{\vec{\tau}}_1^{\sigma'}) \right)\right),
\end{equation}
\begin{equation}\label{eq:h_12_def}
	h_{12 }^{\sigma\sigma'}(\t{\vec R}_1, \t{\vec R}'_2) = \eps h_{\mathrm{inter}}\left(\t{\vec R}_1 + \t{\vec{\tau}}_1^\sigma + \vec u_1 \left( \bar{\gamma}_2 \eps (\t{\vec R}_1+ \t{\vec{\tau}}_1^\sigma) \right)  - \t{\vec R}'_2 - \t{\vec{\tau}}_2^{\sigma'} -  \vec u_2 \left( \bar{\gamma}_1 \eps (\t{\vec R}_2'+ \t{\vec{\tau}}_2^{\sigma'}) \right) \right).
\end{equation}

For convenience of notation,  we will drop the tilde symbol for dimensionless spatial and temporal variable in the remainder of this paper. We will also use the following notation for lattice sites
\begin{equation}
	\vec R_{j,\sigma} := \vec R_{j} + \vec\tau_j^\sigma. 
\end{equation}

We first impose the following decay condition on the hopping functions $h_{\mathrm{intra}}$ and  $h_{\mathrm{inter}}$.
\begin{assumption}[Regularity and decay of hopping functions] \label{as:decay}
We assume that $h_{\mathrm{intra}}, h_{\mathrm{inter}} : \mathbb R^2 \to \mathbb R$ are real-valued and even, $h_{\mathrm{intra}}$ is invariant under $2\pi/3$ rotations, and twice continuously differentiable away from the origin.  We also assume $h_{\mathrm{inter}}$ is continuous, and there exist constants $C_{\mathrm{inter}}, \beta_{\mathrm{inter}}>0$ and $C_n, \beta_n>0$, $n \in \{0,1,2\}$, such that
\begin{equation}\label{eq:decay_inter}
	\left| h_{\mathrm{inter}} (\vec x)\right| \leq C_{\mathrm{inter}} e^{-\beta_{\mathrm{inter}} \|\vec x\|}, \quad \vec x \in \mathbb R^2,
\end{equation}
and for every multi-index $\vec \alpha \in \mathbb N_0^2$,
\begin{equation}\label{eq:decay_intra}
	\left| \partial^{\vec \alpha} h_{\mathrm{intra}}(\vec x) \right| \leq C_n e^{-\beta_n \|\vec x\|}, \quad |\vec \alpha | = n \in \{0,1,2\}, \quad \vec x \in \mathbb R^2\setminus\{\vec 0\}.
\end{equation}
The derivatives of order $1,2$ are what allow us to expand the intralayer hopping to first order in $\eps$ with a second-order remainder in \cref{prop:non_dim}.
\end{assumption}
This exponential decay of the hopping functions ensures that the Hamiltonian $ H_{\mathrm{TB}}$ is a bounded and self-adjoint operator \cite{dos17,Watson_Kong_MacDonald_Luskin_2023,Kong_Liu_Luskin_Watson_2024}. 
We now introduce a new operator, which we term the multiscale Hamiltonian, which makes the multiscale structure of $H_{\mathrm{TB}}$ explicit in orders of $\eps$. In passing to this operator, we make some error which can be uniformly bounded in time, see Proposition \ref{prop:non_dim} below (see \cref{sec:appendix_nondim} for details).  

The multiscale Hamiltonian is 
\begin{equation}\label{eq:H_nondim_ms}
\begin{split}
		\left( H_{\mathrm{TB,ms}} \psi \right)_{\vec R_{1},\sigma}
		& = \sum_{\vec R_1'\in\mathcal R_1}\sum_{\sigma'}  h_{11} \left(\vec R_{1,\sigma} - \vec R_{1,\sigma'}'\right) \psi_{\vec R'_{1},\sigma'} \\
		& \qquad + \eps \sum_{\vec R_1'\in\mathcal R_1}\sum_{\sigma'}  g^1_{11} \left(\vec R_{1,\sigma} - \vec R_{1,\sigma'}',  \frac{\eps}{2}(\vec R_{1,\sigma} + \vec R'_{1,\sigma'}) \right) \psi_{\vec R'_{1},\sigma'}\\
		& \qquad + \eps \sum_{\vec R_2'\in\mathcal R_2}\sum_{\sigma'}  h_{12}^{\sigma\sigma'} \left( \strain_1^{-1} \vec R_{1,\sigma} - \strain_2^{-1} \vec R_{2,\sigma'}', \frac{\eps}{2}(\vec R_{1,\sigma} + \vec R'_{2,\sigma'}) \right) \psi_{\vec R'_{2},\sigma'}. \\ 
\end{split}
\end{equation} 
The multiscale Hamiltonian depends on fast (independent of $\eps$) variables and slow (proportional to $\eps$) variables. Note that the fast variables are all in convolution form, and the slow variable is evaluated at the midpoint of the two sites. The leading order term of $\t H_{\mathrm{TB,ms}}$ is the tight-binding Hamiltonian of \emph{unstrained} single layer graphene
\begin{equation}
	h_{jj}(\vec R_j) := h_{\mathrm{intra}}\left(\strain_j^{-1} \vec R_j \right).
\end{equation}
The first order intralayer correction is
\begin{equation}
	g^1_{jj}(\vec R_j,  {\vec X}) := \nabla h_{\mathrm{intra}}\left(\strain_j^{-1} \vec R_j\right)^\top \vec \omega_j(\vec R_j, \vec X), \quad \vec \omega_j(\vec R_j, {\vec X}) := \left[\frac{(-1)^{j-1}}{2} \bar\Eps \strain_j^{-1} + \mathbf D \vec u_j(\bar{\gamma}_{P_j} {\vec X})\bar{\gamma}_{P_j}  \right] \vec R_j,,
\end{equation}
where we recall the $\eps-$scaled strain matrix $\bar\Eps := \Eps/\eps$.
We also note that $\frac{(-1)^{j-1}}{2} \bar\Eps \strain_j^{-1} \vec R_j $ is a purely uniform strain contribution that is independent of the slow variable $\vec X$, while the rest is relaxation contributions.

The remaining term is an exact re-writing of the interlayer hopping
in the presence of displacement fields. Following the periodicity of $\vec u_1, \vec u_2$, the hopping terms depend only on the displacement vector $\vec R_{1,\sigma} - \vec R_{2,\sigma'}$  (see \cref{sec:appendix_nondim})
\begin{equation}
		 h_{\mathrm{inter}}\left(\vec R_{1,\sigma} - \vec R_{2,\sigma'}' + \vec u_1(\bar{\gamma}_2 \eps \vec R_{1,\sigma}) - \vec u_2(\bar{\gamma}_1 \eps \vec R_{2,\sigma'}') \right) = h_{12, \vec u}^{\sigma\sigma'} (\vec R_{1,\sigma} - \vec R_{2,\sigma'}),
\end{equation}
where the updated interlayer hopping function is
\begin{equation}\label{eq:h_u_def}
	h_{12, \vec u}^{\sigma\sigma'} (\vec x) :=  h_{\mathrm{inter}}\left(\vec x + \vec u_1\left(-\vec x + \vec\tau_2^{\sigma\sigma'}\right) - \vec u_2\left(-\vec x + \vec\tau_1^{\sigma\sigma'} \right )\right), \quad \vec \tau_j^{\sigma\sigma'} := \vec\tau_j^\sigma - \vec \tau_j^{\sigma'}.
\end{equation}
We then observe that we can separate the fast and slow variables in the displacement vector
\begin{equation}\label{eq:interlayer_average}
		 \vec R_{1,\sigma} - \vec R_{2,\sigma'}' = I_{\mathrm h}  \left( \strain_1^{-1} \vec R_{1,\sigma} - \strain_2^{-1} \vec R_{2,\sigma'}' \right)  +  \Eps \frac{\vec R_{1,\sigma} + \vec R'_{2,\sigma'}}{2}, \quad I_{\mathrm{h}} : = \strain_1 \strain_2 =  I - \frac{\Eps^2}{4},
\end{equation}
so that we can re-write the interlayer terms  in \cref{eq:H_nondim_ms} in terms of the function \cref{eq:h_u_def}
\begin{equation}
	h_{12}^{\sigma\sigma'}(\vec R, \vec X) :=  h_{12,\vec u}^{\sigma\sigma'}\left( I_\mathrm{h} \vec R +  \bar{\Eps}\vec X \right).
\end{equation}
We now state a result on closeness between solutions generated by \eqref{eq:H_tot} and those generated by the multi-scale Hamiltonian \eqref{eq:H_nondim_ms} which justifies studying \eqref{eq:H_nondim_ms} for the remainder of the paper.
\begin{proposition}\label{prop:non_dim}
 Suppose $h_{\mathrm{intra}}$ and $h_{\mathrm{inter}}$ satisfy \cref{as:decay}, and the displacements $\vec u_j$ satisfy \cref{as:displacement}.
 The dimensionless Hamiltonian $H_{\mathrm{TB}}$ in \cref{eq:H_nondim} and its multi-scale expansion $H_{\mathrm{TB,ms}}$ in \cref{eq:H_nondim_ms} are both self-adjoint, and there exists a constant $C>0$ depending on $h_{\mathrm{intra}}$, $h_{\mathrm{inter}}$ and $\vec u_j$ such that
\begin{equation}
	 \left\| H_{\mathrm{TB}} - H_{\mathrm{TB,ms}} \right \|_{\mathcal H \to \mathcal H} \leq C \eps^2.
\end{equation} 
Duhamel's formula then gives for any initial data $\psi_0 \in \mathcal H$ with $\| \psi_0 \|_\mathcal{H} = 1$,
\begin{equation}
	\left \| \exp(-it H_{\mathrm{TB}}) \psi_0 - \exp(-it H_{\mathrm{TB,ms}}) \psi_0 \right\|_{\mathcal H} \leq C \eps^2 t,
\end{equation}
so we can approximate dynamics of original tight-binding model by the multiscale model up to $\mathcal O(\eps^2 t)$ error. This is also the highest convergence rate we can obtain from our leading order continuum model.
\end{proposition}
\begin{proof}
See \cref{sec:appendix_nondim} for a formal derivation of $H_{\mathrm{TB,ms}}$ and the proof of convergence.
\end{proof}

\begin{remark}[Origin of interlayer hopping]
We comment on the seemingly mysterious construction of the interlayer hopping term. 
The reason to use the expansion above is that we want a similar form as the intralayer terms where we can decompose the hopping term into a convolution of fast variables evaluated on the same lattice (in this case, $I_{\mathrm{h}} A$), and explicit dependence on the average between two sites. We use $I_{\mathrm{h}}$ to denote the resulting lattice is the harmonic mean of two strained lattices, since $I_{\mathrm{h}} A = 2 (A_1^{-1} + A_2^{-1})^{-1}$. We can also verify that
\begin{equation}
	h_{12}^{\sigma\sigma'}(\vec R, \vec X) = \overline{ h_{21}^{\sigma'\sigma}(-\vec R, \vec X)},
\end{equation}
so that $H_{\mathrm{TB,ms}}$ is self-adjoint. Furthermore, we have the property that 
\begin{equation}
	\bar\Eps \left(\vec X + \eps A_\m\vec n \right) = \bar\Eps \vec X - I_{\mathrm{h}} A \vec n, \quad \vec n \in \mathbb Z^2.
  \end{equation} 
A shift of the slow variable by a scaled moir\'e lattice vector is therefore undone by the relabelling $\vec D \mapsto \vec D + A \vec n$ of the fast argument $\vec D := \strain_1^{-1} \vec R_{1,\sigma} - \strain_2^{-1} \vec R_{2,\sigma'}'$, which is what will give the moir\'e
quasi-periodicity of the interlayer hopping potential in \cref{eq:T_periodicity}.

Note that the $\eps$-dependence of interlayer terms can also be expressed using disregistry. If we expand around $\vec R_{1,\sigma}$ using its disregistry, we have
\begin{equation} \label{eq:express_disreg}
	\vec R_{1,\sigma} - \vec R'_{2,\sigma'} = - \bar{\gamma}_2 \eps \vec R_{1,\sigma} + \bar{\vec R}_{2,\sigma} - \vec R'_{2,\sigma'}, \quad \bar{\vec R}_{2,\sigma} := \strain_2\strain_1^{-1}\vec R_{1,\sigma},
\end{equation}
which is indeed a convolution on the same lattice (lattice for layer 2) for the fast variable, and explicit dependence on the slow variable.
Exchanging $\sigma \leftrightarrow \sigma'$ and $1 \leftrightarrow  2$ for the 2-1 component, we have instead 
\begin{equation}
	\vec R_{2,\sigma'} - \vec R'_{1,\sigma} = \bar{\gamma}_1 \eps \vec R_{2,\sigma'} + \bar{\vec R}_{1,\sigma'} - \vec R'_{1,\sigma}, \quad \bar{\vec R}_{1,\sigma'} := \strain_1\strain_2^{-1}\vec R_{2,\sigma'}.
\end{equation}
These two terms need to be symmetric for the continuum model to be self-adjoint, but they are expanded around $\eps \vec R_{1,\sigma}$ and $\eps \vec R_{2,\sigma'}$ respectively, which makes the interlayer hopping potential differ by $\mathcal O(\eps)$ in the continuum approximation. 
For this reason we express $\vec R_{1,\sigma} - \vec R_{2,\sigma'}$ using \eqref{eq:interlayer_average} instead of \eqref{eq:express_disreg}. Note that this issue does not arise for radially symmetric hopping functions and purely twisted layers.

\end{remark}

\begin{remark}
	While we assumed that $h_{\mathrm{intra}}$ has fast decaying second derivatives on $\mathbb R^2/\{\vec 0\}$, the final model and proof only requires the decay of derivatives on neighborhoods around lattice sites. In fact, one procedure of obtaining accurate tight-binding parameters for single-layer graphene is through density functional theory (DFT) calculations \cite{fangstrain}. The values reported from physics literature only contains evaluation of $h_{\mathrm{intra}}$ at lattice sites with a finite cut-off radius, while evaluation of $\nabla h_{\mathrm{intra}}$ at lattice sites can be fitted from the linear response to strain \cite{fangstrain}. This information
	 is enough to construct the first-order correction to the strained and relaxed tight-binding Hamiltonian, and hence the leading order continuum model. Higher-order corrections would also require the Hessian of the hopping function, which is not obtainable from linear response computations.
\end{remark}

\section{Multiple scales expansion of the Hamiltonian}\label{sec:multiscale_derivation}
In this section, we first present a formal multi-scale expansion of the dimensionless Hamiltonian 
\begin{equation} \label{eq:schrodinger_ms}
\begin{split}
		\left( H_{\mathrm{TB,ms}} \psi \right)_{\vec R_{1},\sigma} 
		& = \sum_{\vec R_1'\in\mathcal R_1}\sum_{\sigma'}  h_{11} \left(\vec R_{1,\sigma} - \vec R_{1,\sigma'}'\right) \psi_{\vec R'_{1},\sigma'} \\
		& \qquad + \eps \sum_{\vec R_1'\in\mathcal R_1}\sum_{\sigma'}  g^1_{11} \left(\vec R_{1,\sigma} - \vec R_{1,\sigma'}',  \frac{\eps}{2}(\vec R_{1,\sigma} + \vec R'_{1,\sigma'}) \right) \psi_{\vec R'_{1},\sigma'}\\
		& \qquad + \eps \sum_{\vec R_2'\in\mathcal R_2}\sum_{\sigma'}  h_{12}^{\sigma\sigma'} \left( \strain_1^{-1} \vec R_{1,\sigma} - \strain_2^{-1} \vec R_{2,\sigma'}', \frac{\eps}{2}(\vec R_{1,\sigma} + \vec R'_{2,\sigma'}) \right)  \psi_{\vec R'_{2},\sigma'}. 
\end{split}
\end{equation} 
We then show the effective model can approximate the dynamics of the initial value problem
\begin{equation} \label{eq:schrodinger_tb}
		i \partial_{ t}  \psi = H_{\mathrm{TB,ms}} \psi, \quad \psi(0) = \psi_0.
\end{equation}

To start, it is natural to assume that the wave functions have an analogous multiple-scale form
\begin{equation}
	 \psi_{\vec R_{j},\sigma}(t) = \Psi_{\vec R_{j},\sigma} (\vec X, t, T)\bigg|_{\substack{\vec X = \eps \vec R_{j,\sigma} \\ T = \eps t}}.
\end{equation}
Plugging in the ansatz, the left hand side of \cref{eq:schrodinger_tb} is 
\begin{equation}\label{eq:psi_t}
	i \partial_t \Psi_{\vec R_{j},\sigma}(\vec X, t, T) + i \eps \partial_T \Psi_{\vec R_{j},\sigma}(\vec X, t, T).
\end{equation}

We now rewrite the Hamiltonian acting on a multiple-scale wave function in terms of the slow variable $\vec X$ and a convolution in the fast variable, so that the sums over sites in \cref{eq:schrodinger_ms} become operators with $\eps$-independent coefficients. To this end, for a fixed pair of sites $\vec R_{j,\sigma}$ and $\vec R'_{j',\sigma'}$, we denote their difference and center by
\begin{equation}\label{eq:diff_center}
	\vec D := \vec R_{j,\sigma} - \vec R'_{j',\sigma'}, \quad \vec C := \frac{\vec R_{j,\sigma} + \vec R'_{j',\sigma'}}{2}.
\end{equation}
Define $\vec X := \eps \vec R_{j,\sigma}$, we then have
\begin{equation}
	\eps \vec C = \vec X  - \frac{1}{2}\eps\vec D, \quad \eps \vec R'_{j',\sigma'} = \vec X - \eps\vec D.
\end{equation}
The kernel and the wave function are therefore evaluated at $\vec X - \frac{1}{2}\eps \vec D$ and $\vec X - \eps \vec D$ respectively. In order to write everything in terms of $\vec X$ while treating the two sites symmetrically, it is convenient to introduce a translation operator on the slow variable
\begin{equation}
	 s_{\vec D} :=  \vec D^\top (-i\nabla_{\vec X}), 
	\quad \Theta_{\vec D} := \exp \left(\frac{-i \eps}{2}  s_{\vec D}\right) = \exp \left( \frac{-i \eps }{2} \vec D^\top (-i\nabla_{\vec X})\right),
\end{equation}
$\Theta_{\vec D}$ is therefore unitary translation by $-\frac{\eps}{2}\vec D$ in the slow variable, and
\begin{equation}
	\Theta_{\vec D}^{-1} = \Theta_{\vec D}^\dagger = \Theta_{-\vec D}.
\end{equation}
\begin{lemma}
	For every $\vec D$, kernel $h(\vec D, \vec X)$ and wave function $\Psi (\vec X)$, we have
	\begin{equation}
		h\left(\vec D, \vec X - \frac{1}{2}\eps \vec D \right)\Psi(\vec X - \eps \vec D) = \left[\Theta_{\vec D} h(\vec D, \vec X) \Theta_{\vec D} \right] \Psi(\vec X).
	\end{equation}
\end{lemma}
\begin{proof}
The multiplication operator is shifted by
$ h\left(\vec D, \cdot - \frac{1}{2}\eps \vec D \right) = \left[\Theta_{\vec D} h(\vec D, \cdot) \Theta_{\vec D}^{-1} \right],$
and the wave function is shifted by $\Psi(\vec X - \eps \vec D) =  \Theta_{\vec D}^2 \Psi(\vec X)$.
\end{proof}

\begin{lemma}\label{lem:shift_expansion}
Expanding the exponential $\Theta_{\vec D}$ in powers of $\eps$, we have
\begin{equation}
	\Theta_{\vec D} h \Theta_{\vec D} = \sum_{n = 0}^\infty \frac{1}{n!}\left(\frac{-i\eps}{2}\right)^n \sum_{r=0}^n {n \choose r} s_{\vec D}^r h s_{\vec D}^{n-r} = h - \frac{i\eps}{2} \{ s_{\vec D}, h\} - \frac{\eps^2}{8}\{ s_{\vec D}, \{ s_{\vec D}, h\} \} + \mathcal O(\eps^3),
\end{equation}
where $\{A, B \} := AB + BA$ is the anticommutator. 	
\end{lemma}

The leading order term of the right hand side of \cref{eq:schrodinger_tb} does not have slow variable dependence, so $s_{\vec D}$ commutes with $h_{11}$, and 
\begin{equation} \label{eq:psi_hg}
\begin{split}
		& h_{11} \left(\vec R_{1,\sigma} - \vec R_{1,\sigma'}'\right) \psi_{\vec R'_{1},\sigma'} \\
		& = h_{11} \left(\vec R_{1,\sigma} - \vec R_{1,\sigma'}'\right) \Psi_{\vec R'_{1},\sigma'}(\vec X) \bigg|_{\vec X = \eps \vec R_{1,\sigma}} \\
		& \quad + \eps  h_{11} \left(\vec R_{1,\sigma} - \vec R_{1,\sigma'}'\right) \left(-i(\vec R_{1,\sigma} - \vec R_{1,\sigma'}')\right)^\top  \left[ -i \nabla_{\vec X} \Psi_{\vec R'_{1},\sigma'}(\vec X) \bigg|_{\vec X = \eps \vec R_{1,\sigma}} \right] + \mathcal O(\eps^2).
\end{split}
\end{equation}

The remainder of the expansion is controlled using the exponential decay of the hopping function $h_\mathrm{G}$ (see \cref{sec:appendix_proof}). Similarly the intralayer correction terms are
\begin{equation}\label{eq:psi_gjj}
	\begin{split}
	&\eps  g^1_{11} \left(\vec R_{1,\sigma} - \vec R_{1,\sigma'}',  \frac{\eps}{2}(\vec R_{1,\sigma} + \vec R'_{1,\sigma'})  \right) \psi_{\vec R'_{1},\sigma'} \\
		&  = \eps  g^1_{11} \left(\vec R_{1,\sigma} - \vec R_{1,\sigma'}',  \vec X  \right)  \Psi_{\vec R'_{1},\sigma'}(\vec X, t, T) \bigg|_{{\vec X = \eps \vec R_{1,\sigma}}} + \mathcal O(\eps^2).
	\end{split}
\end{equation}

Lastly the interlayer term becomes
\begin{equation}\label{eq:psi_hjj}
\begin{split}
	&\eps h_{12}^{\sigma\sigma'} \left( \strain_1^{-1} \vec R_{1,\sigma} - \strain_2^{-1} \vec R_{2,\sigma'}', \frac{\eps}{2}(\vec R_{1,\sigma} + \vec R'_{2,\sigma'}) \right)  \psi_{\vec R'_{2},\sigma'} \\
		&  = \eps  h_{12}^{\sigma\sigma'} \left( \strain_1^{-1} \vec R_{1,\sigma} - \strain_2^{-1} \vec R_{2,\sigma'}',  \vec X  \right)  \Psi_{\vec R'_{2},\sigma'}(\vec X) \bigg|_{{\vec X = \eps \vec R_{1,\sigma}}} + \mathcal O(\eps^2). \\
	\end{split}
\end{equation}

We then make dependence of the wave function  $\Psi$ on the small scale $\eps$ explicit by assuming $\Psi$ can be expanded into $\eps$-independent components
\begin{equation}
	\Psi = \Psi^0 + \eps \Psi^1 + \eps^2 \Psi^2 + \dots,
\end{equation}
we will then separate all the terms by their order in $\eps$ in \cref{sec:O_1,sec:O_eps}.

\subsection{$\mathcal O(1)$ term and wave packet ansatz} \label{sec:O_1}

The resulting $\mathcal O(1)$ order equation is
\begin{equation}\label{eq:O_1}
	i \partial_t \Psi_{\vec R_{j},\sigma}^{0}(\vec X, t, T) = \sum_{\vec R_j',\sigma'}  h_{jj} \left(\vec R_{j,\sigma} - \vec R_{j,\sigma'}'\right)  \Psi_{\vec R_{j}',\sigma'}^{0}(\vec X, t, T),	\quad j \in \{1,2\}.
	\end{equation}
This term depends only on the fast variables $\vec R_{j,\sigma} - \vec R_{j,\sigma'}' $ and $t$. 
The kernel is exactly the tight-binding Hamiltonian of monolayer graphene with Bloch transform (after unstraining the lattices by $\vec R_\sigma = \strain_j^{-1} \vec R_{j,\sigma}$)
\begin{equation}\label{eq:O_1_graphene}
	\left[\mathsf H_{\mathrm{G}} \Psi \right]_{\vec R,\sigma} := \sum_{\vec R \in \mathcal R}\sum_{\sigma'}h_{\mathrm{intra}}(\vec R_{\sigma} - \vec R'_{\sigma'}) \Psi_{\vec R', {\sigma'}}
\end{equation}
\begin{equation}
	\tilde {\mathsf H}_{\text G}(\vec k) = 
	\begin{bmatrix} 
		\tilde h_{\text G}^{\A\A}(\vec k) & \tilde h_{\text G}^{\A\B}(\vec k) \\ \tilde h_{\text G}^{\B\A}(\vec k) & \tilde h_{\text G}^{\B\B}(\vec k)
	\end{bmatrix},
	\quad 	
	\tilde h_{\text G}^{\sigma\sigma'}(\vec k) := \sum_{\vec R \in \mathcal R} h_{\mathrm{intra}}\left(\vec R + \vec\tau^{\sigma\sigma'} \right) e^{-i\vec k \cdot \left(\vec R + \vec\tau^{\sigma\sigma'}\right)}.
\end{equation}
We will seek solutions in a small energy window around the monolayer {neutral} graphene Fermi energy $\mu_\mathrm{F}$. This corresponds to concentrating the energy around the unstrained Dirac points $\vec K$ and $\vec K'$. Around these Dirac points, the Bloch Hamiltonian has repeated eigenvalues $ {\mathsf H}_{G}( {\vec K}) = {\mathsf H}_{G}({\vec K'}) = \mu_\mathrm{F} I_{2\times 2}$ \cite{Quinn_Kong_Luskin_Watson_2025}. Solving \cref{eq:O_1_graphene} and reintroducing the strain matrices therefore gives the general $\mu_\text{F}$ time harmonic solution
\begin{equation}\label{eq:wave_packet_sol}
\begin{split}
		\Psi_{\vec R_j,\sigma}^{0}(\vec X, t, T) &=  c_1 e^{i({\vec K} \cdot \strain_j^{-1} \vec R_{j,\sigma} - \mu_\mathrm{F} t)} f^0_{j,\sigma, {\vec K}} (\vec X, T) + c_2 e^{i({\vec K'} \cdot \strain_j^{-1} \vec R_{j,\sigma} - \mu_\mathrm{F} t)} f^0_{j,\sigma, {\vec K'}} (\vec X, T)\\
		& = c_1 e^{i(\vec K_j \cdot  \vec R_{j,\sigma} - \mu_\mathrm{F} t)} f^0_{j,\sigma, {\vec K}} (\vec X, T) + c_2 e^{i(\vec K_j' \cdot \vec R_{j,\sigma} - \mu_\mathrm{F} t)} f^0_{j,\sigma, {\vec K'}} (\vec X, T),
\end{split}
\end{equation}
where we recall $\vec K_j = \strain_j^{-\top} \vec K$.
In this work, we will focus on the dynamics around the ${\vec K}$ valley. The ${\vec K'}$ valley is related through time-reversal symmetry. We therefore suppress the valley index, and assume without loss of generality the wave packet ansatz 
\begin{equation}\label{eq:wave_packet}
	\Psi_{\vec R_j,\sigma}^{0}(\vec X, t, T) = c e^{i(\vec K_j \cdot  \vec R_{j,\sigma} - \mu_\mathrm{F} t)}f^0_{j,\sigma}(\vec X, T).
\end{equation}
The overall envelope function $f^0 = (f^0_{1,\A}, f^0_{1,\B}, f^0_{2,\A}, f^0_{2,\B})^\top$ only depends on the moir\'e scale space and time variables.

\subsection{$\mathcal O(\eps)$ terms}\label{sec:O_eps}
The $\mathcal O(\eps)$ equation for layer 1 is ($\vec X$ here is always evaluated at $\eps \vec R_{1,\sigma}$)
\begin{equation}\label{eq:O_eps}
\begin{split}
&   i \partial_t   \Psi_{\vec R_1,\sigma}^{1}(\vec X, t, T) + i   \partial_T \Psi_{\vec R_1,\sigma}^{0}(\vec X, t, T) \\ 
    & =   \sum_{\vec R_1', \sigma'} h_{11} \left(\vec R_{1,\sigma} - \vec R_{1,\sigma'}'\right)  \Psi_{\vec R_{1}',\sigma'}^{1}(\vec X) \\
    &  \qquad +    \sum_{\vec R_1', \sigma'}  h_{11} \left(\vec R_{1,\sigma} - \vec R_{1,\sigma'}'\right) \left(-i(\vec R_{1,\sigma} - \vec R_{1,\sigma'}')\right)^\top  \left[ -i \nabla_{\vec X} \Psi^0_{\vec R'_{1},\sigma'}(\vec X) \right] \\
 	&   \qquad +   \sum_{\vec R_1', \sigma'} g^1_{11} \left(\vec R_{1,\sigma} - \vec R_{1,\sigma'}',  \vec X  \right)  \Psi^0_{\vec R'_{1},\sigma'}(\vec X)   +  \sum_{\vec R_2', \sigma'} h_{12}^{\sigma\sigma'} \left( \strain_1^{-1} \vec R_{1,\sigma} - \strain_2^{-1} \vec R_{2,\sigma'}',  \vec X  \right)  \Psi^0_{\vec R'_{2},\sigma'}(\vec X).
\end{split}
\end{equation}
We then plug in the wave packet ansatz for $\Psi^0$
\begin{equation}\label{eq:O_eps_constraint}
\begin{split}
&   i \partial_t   \Psi_{\vec R_1,\sigma}^{1}(\vec X, t, T) -  \sum_{\vec R_1', \sigma'} h_{11} \left(\vec R_{1,\sigma} - \vec R_{1,\sigma'}'\right) \Psi_{\vec R_{1}',\sigma'}^{1}(\vec X, t, T) \\ 
    & =  e^{-i \mu_\mathrm{F} t} \biggl[ - i  e^{i\vec K_1 \cdot \vec R_{1,\sigma}} \partial_T f_{1,\sigma}^{0}(\vec X, T)  \\
    & \qquad \qquad + \sum_{\vec R_1',\sigma'} e^{i\vec K_1 \cdot \vec R'_{1,\sigma'}}  h_{11} \left(\vec R_{1,\sigma} - \vec R_{1,\sigma'}'\right) \left(-i(\vec R_{1,\sigma} - \vec R_{1,\sigma'}')\right)^\top  \left[ -i \nabla_{\vec X} f_{1,\sigma'}^{0}(\vec X, T) \right] \\
 	&   \qquad\qquad +  \sum_{\vec R_1', \sigma'} e^{i\vec K_1 \cdot \vec R'_{1,\sigma'}}  g^1_{11} \left(\vec R_{1,\sigma} - \vec R_{1,\sigma'}',  \vec X  \right)  f_{1,\sigma'}^{0}(\vec X, T) \\
 	& \qquad \qquad  +  \sum_{\vec R_2', \sigma'}  e^{i\vec K_2 \cdot \vec R'_{2,\sigma'}}   h_{12}^{\sigma\sigma'} \left( \strain_1^{-1} \vec R_{1,\sigma} - \strain_2^{-1} \vec R_{2,\sigma'}',  \vec X  \right)  f_{2,\sigma'}^{0}(\vec X, T)\biggr) \biggr].
\end{split}
\end{equation}
 
To eliminate secular terms, we need the terms on the right-hand side proportional to $e^{-i \mu_\mathrm{F} t}$ to vanish. This enforces the following condition on the envelope function $f^0$ terms
\begin{equation}
i\partial_T f^0(\vec X,T) = \begin{pmatrix}
	\mathsf H^{(1)}_{11} + \mathsf S_{11}(\vec X) & \mathsf T(\vec X) \\
	\mathsf T(\vec X)^\dagger & \mathsf H^{(1)}_{22} + \mathsf S_{22}(\vec X)
\end{pmatrix} f^0(\vec X, T)
\end{equation}
with matrix-valued operators that are independent of the small scale $\eps$ to leading order. The remaining dependence on $\eps$, through $\strain_j = I + \mathcal O(\eps)$, $I_{\mathrm h} = I + \mathcal O(\eps^2)$, and $\bar\gamma_j = -\bar\Eps + \mathcal O(\eps)$, is of higher order, and all bounds on the coefficients are uniform in $\eps$. Respectively, they are the linear dispersion of monolayer graphene Hamiltonian (the parenthesis denotes the order of derivatives in the operator)
\begin{equation}\label{eq:H_jj}
\begin{split}
		\left[\mathsf H^{(1)}_{jj} \right]^{\sigma\sigma'} := & \sum_{\vec R_j} e^{-i\vec K_j\cdot\left(\vec R_{j} +\vec\tau_j^{\sigma\sigma'} \right)} h_{jj} \left(\vec R_{j} +\vec\tau_j^{\sigma\sigma'} \right) \left(-i \left(\vec R_{j} +\vec\tau_j^{\sigma\sigma'} \right) \right)^\top (-i \nabla_{\vec X}) ,  
\end{split}
\end{equation}
the first order intralayer potential from strain and relaxation
\begin{equation}\label{eq:S_local}
	\mathsf S_{jj}^{\sigma\sigma'}(\vec X) := \sum_{\vec R_j} e^{-i\vec K_j\cdot\left(\vec R_{j} +\vec\tau_j^{\sigma\sigma'} \right)} g^1_{jj} \left(\vec R_{j} +\vec\tau_j^{\sigma\sigma'},  \vec X  \right) ,
\end{equation}
and interlayer potential
\begin{equation}\label{eq:T_local}
\begin{split}
		\mathsf T^{\sigma\sigma'}(\vec X) & := \sum_{\vec R_2 \in \mathcal R_2} h_{12}^{\sigma\sigma'}\left(\strain_1^{-1} \vec R_{1,\sigma} - \strain_2^{-1} \vec R_{2,\sigma'}',  \vec X \right) e^{-i (\vec K_1 \cdot \vec R_{1,\sigma}- \vec K_2 \cdot \vec R_{2,\sigma'})} \\
		& = \sum_{\vec R_2 \in \mathcal R_2} h_{12}^{\sigma\sigma'}\left(\strain_1^{-1} \vec R_{1,\sigma} - \strain_2^{-1} \vec R_{2,\sigma'}',  \vec X \right) e^{-i \vec K \cdot (\strain_1^{-1} \vec R_{1,\sigma} - \strain_2^{-1} \vec R_{2,\sigma'})} \\
		& = \sum_{\vec n \in \mathbb Z^2} h_{12, \vec u}^{\sigma\sigma'}\left(I_{\mathrm{h}} \left(A \vec n + \vec\tau^{\sigma\sigma'}\right) + \bar{\Eps} \vec X \right) e^{-i \bar{\vec K} \cdot I_{\mathrm{h}} \left(A \vec n + \vec\tau^{\sigma\sigma'}\right)}.
\end{split}
\end{equation}
We define $\bar{\vec K} := I_{\mathrm{h}}^{-\top} \vec K = \frac{1}{2}(\vec K_1 + \vec K_2)$ as the geometric midpoint of the strained Dirac points.

These summations are finite from the exponential decay of $h_{\mathrm{intra}}$ and $h_{\mathrm{inter}}$.
It is easy to verify using the periodicity of the disregistry space displacements that for any $\vec R_\m \in \mathcal R_\m$, $\mathsf S_{jj}(\vec X + \eps \vec R_\m ) = \mathsf S_{jj}(\vec X)$.
Letting $\vec R_\m = A_\m \vec n$, we also have
\begin{equation}\label{eq:T_periodicity}
	\mathsf T(\vec X + \eps \vec R_\m)= \mathsf T(\vec X) e^{-i {\vec K} \cdot A\vec n} = \mathsf T(\vec X) e^{-i ((\strain_1^{-\top} - \strain_2^{-\top}){\vec K}) \cdot A_\m \vec n} = \mathsf T(\vec X) e^{-i (\vec q_1 / \eps) \cdot \eps \vec R_m},
\end{equation}
so that $\mathsf T$ is quasi-periodic with respect to translation of a scaled moir\'e lattice vector. The translation introduces an extra phase because the Dirac points on each layer are $\vec K_1 - \vec K_2 = \vec q_1$ apart. 

Since the right-hand side of \cref{eq:O_eps_constraint} is set to be zero, we also have the following condition on $\Psi^1$ terms
\begin{equation}\label{eq:O_eps_1}
	 i \partial_t   \Psi_{\vec R_1,\sigma}^{1}(\vec X, t, T) =  \sum_{\vec R_1', \sigma'} h_{11} \left(\vec R_{1,\sigma} - \vec R_{1,\sigma'}'\right) \Psi_{\vec R_{1}',\sigma'}^{1}(\vec X, t, T).
\end{equation}
Since in this work we are only interested in leading-order behavior, at this point we set $\Psi^1 = 0$. The higher-order corrections can be obtained by further expanding the Hamiltonian  using \cref{lem:shift_expansion}.

\subsection{Convergence of effective models}\label{sec:convergence}
In this section, we will state the effective models derived from the multi-scale expansion, and prove their convergence. We start by recalling the norm for the Hilbert space of bilayer tight-binding wave functions
\begin{equation}
	\| \phi \|_{\mathcal H} := \left( \sum_{j \in \{1, 2\} } \sum_{\sigma \in \{\A, \B\}} \sum_{\vec R_j \in \mathcal R_j} \left | \phi_{\vec R_j,\sigma} \right|^2 \right)^{1/2}.
\end{equation}
We make the assumption on the smoothness of initial wave envelope functions.
\begin{assumption}\label{as:envelope}
	We assume the initial envelope function $f_0 = (f_{0,1,\A}, f_{0,1,\B}, f_{0,2,\A}, f_{0,2,\B})^\top$ has bounded fourth Sobolev norm. There is constant $C_{f_0}$ such that
	\begin{equation}
		\sup_{j\in\{1, 2\}} \sup_{\sigma\in\{\A, \B \}} \left \| f_{0,j,\sigma} \right \|_{H^4(\mathbb R^2)} \leq C_{f_0}.
	\end{equation} 
\end{assumption}

\begin{remark}
	The assumption on Sobolev norms appears also in the previous works \cite{Watson_Kong_MacDonald_Luskin_2023, Quinn_Kong_Luskin_Watson_2025}. Sobolev embedding theorem guarantees  the continuity of $f_0$. We require higher Sobolev norms to control the error when evaluating the continuous function $f_0$ at discrete points $\mathcal R_1$ and $\mathcal R_2$. 
\end{remark}
	
\begin{assumption}\label{as:h_hat_decay}
	We assume that $\hat{h}_{\mathrm{inter},\vec u}$, the Fourier transform of $h_{\mathrm{inter},\vec u}$, and its derivatives decay exponentially. In particular, there exist constants $C_i, \kappa_i$, such that
	\begin{equation}
		\left | \hat{h}_{\mathrm{inter},\vec u}(\vec \xi)  \right | \leq C_0e^{- \kappa_0 \|\vec \xi \|}, 
        \quad \left\| \nabla\hat{h}_{\mathrm{inter},\vec u}(\vec \xi)  \right\| \leq C_1e^{- \kappa_1 \|\vec \xi \|}. 
	\end{equation}
\end{assumption}
\cref{as:h_hat_decay} is used  to bound the interlayer part of the residual of the continuum approximation.
\begin{remark}[Comparison to previous works]
	Since $|\hat h_{\mathrm{inter},\vec u}(\vec\xi)|\le C_0e^{-\kappa_0\|\vec\xi\|}$, $h_{\mathrm{inter},\vec u}$ is smooth with $\sup_{\vec x}|\partial^{\vec\alpha}h_{\mathrm{inter},\vec u}(\vec x)|\le C_{\vec\alpha}$ for every $\vec\alpha$, and $\mathsf T$ can be expressed as a quasi-periodic Fourier series with exponentially decaying coefficients. 
    Note that \cref{as:h_hat_decay} only requires an upper bound of $\hat h_{\mathrm{inter},\vec u}$. In our previous works \cite{Watson_Kong_MacDonald_Luskin_2023,Quinn_Kong_Luskin_Watson_2025}, the Fourier transform of the interlayer hopping function is assumed to be bounded both above and below by decaying exponentials, which guarantees that nearest-neighbor momentum hops dominate and $\mathsf T$ can be truncated to finitely many Fourier modes. In this work, we keep every Fourier mode of $\mathsf T$, and the upper bounds in \cref{as:h_hat_decay} suffice to bound the interlayer residuals.
	Additionally, our previous works assume the nearest-neighbor momentum hops have magnitude $\hat h_{\mathrm{inter},\vec u}(\vec K)$ on the same order as $\eps$. In this work, the size of the interlayer hopping is instead fixed by the prefactor $\eps$ in \cref{eq:h_12_def} to ensure the interlayer terms is indeed of order $\mathcal O(\eps)$. We make the change of assumptions in the present work in order to simplify arguments, clarify the multiple-scales structure of the model, and additionally because relaxation makes the interlayer hopping less regular and hence dropping longer range momentum space hopping is not such a good approximation \cite{relaxedblg23}.
\end{remark}
\begin{remark}[Justification of decay of interlayer hopping Fourier transform] The condition on the decay of  $\hat{h}_{\mathrm{inter},\vec u}$ holds under physically realistic assumptions on the hopping function and relaxation profile. For example, we may assume the interlayer hopping function depends on the three-dimensional distance, ${h}_{\mathrm{inter}}(\vec x) := h^\sharp (\sqrt{ \|\vec x\|^2 + L^2})$ for an exponentially decaying $h^\sharp$, which is also analytic except at the origin. The relaxed hopping function has the form 
	\begin{equation}
		\quad {h}_{\mathrm{inter}, \vec u}^{\sigma\sigma'}(\vec x) := h^\sharp \left(\sqrt{ \|\vec x +  \vec u_1(-\vec x + \vec\tau_2^{\sigma\sigma'}) - \vec u_2(-\vec x +  \vec\tau_1^{\sigma\sigma'})\|^2 + L^2}\right).
	\end{equation}

We define $\Delta \vec u^{\sigma\sigma'}(\vec x) := \vec u_1(-\vec x  + \vec\tau_2^{\sigma\sigma'}) - \vec u_2(- \vec x  +  \vec\tau_1^{\sigma\sigma'})$, which is real analytic. Indeed, the minimizers of \cref{eq:relax_optim} solve the Euler-Lagrange equations which is a semilinear elliptic system on the periodic moir\'e cell. The GSFE used in \cite{relaxphysics18} is assumed to be analytic. Elliptic regularity then shows that $\U_1, \U_2$ are smooth \cite[Theorem 4.10]{cazeaux2018energy}  (see also \cite{gilbargEllipticPartialDifferential2001}), and smooth solutions of analytic nonlinear elliptic systems are real analytic \cite{morreyAnalyticitySolutionsAnalytic1958}. Since $\vec u_j$ is obtained from $\U_j$ by a linear change of variables \cref{eq:def_u_cont}, $\Delta \vec u^{\sigma\sigma'}$ is real analytic as well. 
	 Finally, we assume that $\| \Delta \vec u^{\sigma\sigma'} \| < L / 2$ uniformly on the closed strip $\{\vec x + i \vec y : \|\vec y\| \leq L/2\}$. On $\mathbb R^2$, this bound is a consequence of matching the relative strengths of intralayer and interlayer mechanical energies.

	Let $\vec \xi = (\xi_1, \xi_2)^\top$ and $\Delta \vec u^{\sigma\sigma'} = (\Delta u_1, \Delta u_2)^\top$, the Fourier transform of ${h}_{\mathrm{inter},\vec u}$ is 
	\begin{equation}
		 \hat{h}^{\sigma\sigma'}_{\mathrm{inter},\vec u}(\vec \xi) = \int_{\mathbb R}\int_{\mathbb R}e^{-i(\xi_1 x + \xi_2 y)} h^\sharp \left(\sqrt{ (x +\Delta u_1(x,y))^2 + (y + \Delta u_2(x,y))^2 + L^2}\right) \dee x \dee y.
	\end{equation}
For complex $\vec z = (x, y)^\top \in \mathbb C^2$, the integrand is analytic as long as $\|\Im(\vec z + \Delta \vec u(\vec z))\| < L$. The bound on $\Delta \vec u$ guarantees this whenever $\|\Im \vec z\| \leq L/2$, so shifting the contour of integration by $-i\frac{L}{2}$ gives the first bound in \cref{as:h_hat_decay} with $\kappa_0 = L/2$. This is an instance of the Paley-Wiener theorem, where we relate analyticity in a strip around $\mathbb R^2$ to exponential decay of the Fourier transform at a rate given by the width of the strip. The argument also holds for any order of derivative of $\hat{h}_{\mathrm{inter},\vec u}$, given that the decay of $h^\sharp$ ensures the double integral converges.

\end{remark}

Before we state the main theorem, we first recall the definition of the leading order continuum Hamiltonian with the individual blocks defined in \cref{eq:H_jj,eq:S_local,eq:T_local}
\begin{equation}\label{eq:H_0}
	 \mathsf H^0(\vec X) := \begin{pmatrix}
	\mathsf H^{(1)}_{11} + \mathsf S_{11}(\vec X) & \mathsf T(\vec X) \\
	\mathsf T(\vec X)^\dagger & \mathsf H^{(1)}_{22} + \mathsf S_{22}(\vec X)
\end{pmatrix}.
\end{equation}

\begin{theorem}[Convergence of continuum to the mulsticale discrete model]\label{thm:leading_order}
Suppose the initial envelope function $f_0$ satisfies \cref{as:envelope},
and the initial value of the tight-binding Schr\"odinger equation is 
\begin{equation}
			 (\psi_0)_{\vec R_j, \sigma} = \eps f_{0,j,\sigma}(\vec X) \bigg|_{\vec X = \eps \vec R_{j,\sigma}} e^{i \vec K_j \cdot\vec R_{j,\sigma} }, \quad \|\psi_0 \|_{\mathcal H} = 1.
\end{equation}
Let $\psi(t)$ be the solution of the  tight-binding Schr\"odinger equation defined in \cref{eq:schrodinger_tb}
\begin{equation}
	i\partial_t \psi = H_{\mathrm{TB,ms}} \psi, \quad \psi(0) = \psi_0,
\end{equation}
and let $f(\vec X,T)$ be the solution of the continuum Schr\"odinger equation defined in \cref{eq:H_0}
\begin{equation}
	i\partial_T f(\vec X, T) = \mathsf H^0(\vec X) f(\vec X, T), \quad f(\vec X,0) = f_0(\vec X).
\end{equation}
Then the time-evolved tight-binding wave function can be approximated by
\begin{equation}
	\psi_{\vec R_j, \sigma}(t) = \eps f_{j,\sigma}(\vec X,  T)\bigg|_{\substack{\vec X = \eps \vec R_{j,\sigma} \\ T = \eps t}} e^{i (\vec K_j \cdot\vec R_{j,\sigma} - \mu_\mathrm{F} t) } + \zeta_{\vec R_j, \sigma}(t),
\end{equation}
where $\zeta$ is the corrector that satisfies satisfies
\begin{equation}
	\| \zeta \|_{\mathcal H} \leq C \eps^{2}t.
\end{equation}
\end{theorem}
\begin{proof} See \cref{sec:proof_leading_order}. We emphasize that the constant $C$ depends on $C_{f_0}$ in \cref{as:envelope}, the hopping functions through \cref{as:decay}, \cref{as:h_hat_decay}, and $\kappa$ in \cref{as:displacement}. It is independent of $\eps$ and $t$.
\end{proof}

\begin{theorem}\label{thm:leading_order_main}
Let $f(\vec X,T)$ be the same as in \cref{thm:leading_order}, and 
$\psi^\sharp(t)$ be the solution of the original tight-binding Schr\"odinger equation defined in \cref{eq:H_nondim}
\begin{equation}
	i\partial_t \psi^\sharp = H_{\mathrm{TB}} \psi^\sharp, \quad \psi^\sharp(0) = \psi_0.
\end{equation}
Then the time-evolved tight-binding wave function can be approximated by
\begin{equation}
	\psi^\sharp_{\vec R_j, \sigma}(t) = \eps f_{j,\sigma}(\vec X,  T)\bigg|_{\substack{\vec X = \eps \vec R_{j,\sigma} \\ T = \eps t}} e^{i (\vec K_j \cdot\vec R_{j,\sigma} - \mu_\mathrm{F} t) } + \zeta^\sharp_{\vec R_j, \sigma}(t),
\end{equation}
where  $\| \zeta^\sharp \|_{\mathcal H} \leq C \eps^{2}t$.
\end{theorem}
\begin{proof} The main theorem follows from summing the error estimates in \cref{prop:non_dim,thm:leading_order}.
\end{proof}

\begin{remark}
	Our previous result \cite{Watson_Kong_MacDonald_Luskin_2023,Quinn_Kong_Luskin_Watson_2025} on the Bistritzer-MacDonald model has $\mathcal O(\eps^{2-c}t)$ convergence, for $c$ arbitrarily small. The improvement comes from the fact that we did not truncate the interlayer potential to a finite number of momentum modes in our effective model. In \cite{Watson_Kong_MacDonald_Luskin_2023,Quinn_Kong_Luskin_Watson_2025}, we only kept the leading order Fourier modes of interlayer potential $\mathsf T$ using its quasi-periodicity \cref{eq:T_periodicity} and stronger decay estimates on the interlayer hopping function $h_\mathrm{inter}$. To account for the weaker assumption on $h_\mathrm{inter}$ proposed in \cref{as:h_hat_decay}, we instead require higher regularity of $f_0$.
\end{remark}

\section{Continuum Hamiltonian in physical units and consequences}

In this section, we recover physical units from our dimensionless effective models, and compare our results to existing literature. 
The tight-binding Hamiltonian and wave packet ansatz in physical units read
\begin{equation}\label{eq:wave_packet_physical}
	i\hbar \partial_t \Psi = H_{\mathrm{TB}} \Psi, \quad \Psi_{\vec R_j, \sigma} (t) =  e^{i( {\vec K_j} \cdot \vec R_{j,\sigma} - \mu_\mathrm{F} t)} \mathfrak f_j^{\sigma} (\vec R_{j,\sigma},  t).
\end{equation}
\begin{remark}
Notice that in the wave packet ansatz \cref{eq:wave_packet_physical}, the physical location of the relaxed position of an atom in layer $j$ labeled by $\vec R_{j,\sigma}$ is $\vec R_{j,\sigma} +  \U_j(\vec R_{j,\sigma})$. In our multiscale analysis, we use the Lagrangian frame for simplicity of derivation, in which we evaluate the wave function ansatz at the unrelaxed reference point $\vec R_{j,\sigma}$. If for example, we want to compute physical quantities such as electron density $\rho$ at point $\t{\vec x}$ on layer $j$, it is no longer given by the square amplitude of the wave packet $\rho(\t{\vec x}) \neq |\mathfrak f_j(\t{\vec x})  |^2$. Instead, we should first define the mapping from reference location to physical location
\begin{equation}
	\vec y_j(\vec x) = \vec x + \vec \U_j(\vec x),
\end{equation}
so that the actual electron density is given by $\rho (\t {\vec x}) = \left |\mathfrak f_j(\vec y_j^{-1}(\t{\vec x}) \right |^2$. The existence of $\vec y_j^{-1}$ is implied by the assumption that $\U_j$ is slowly varying with $\|\mathbf D \U_j \| \lesssim \eps $.
\end{remark}

The envelope function $\mathfrak f$ in physical units is obtained by a change of variable from the dimensionless envelope function $f$ by

\begin{equation}
	\mathfrak f_j^{\sigma} (\vec x,  t) : = \eps f_j^\sigma (\eps a^{-1}  \vec x, \eps t),
\end{equation}
and is governed by
\begin{equation}
	i\hbar \partial_t \mathfrak f(\vec x, t) = H^{\mathrm{eff}} \mathfrak f(\vec x, t).
\end{equation}
The effective Hamiltonian is derived by reintroducing the correct energy and length scale to the dimensionless Hamiltonian
\begin{equation}
	H^{\mathrm{eff}}(\vec x) :=  \eps E_{\mathrm{intra}} \mathsf H^{0}( \eps a^{-1} \vec x).
\end{equation}
We then will then separate the intralayer and interlayer components
\begin{equation}\label{eq:H_eff_phys_1}
	H^{\mathrm{eff}}(\vec x)  = 
	\begin{pmatrix}
		\mathfrak H^{(1)}_{11}  + \mathfrak S_{11} (\vec x) & \mathfrak T_{12}(\vec x) \\
		\mathfrak T_{12}(\vec x) ^\dagger & \mathfrak H^{(1)}_{22} +\mathfrak S_{22}(\vec x)
	\end{pmatrix},
\end{equation}
They can be expressed explicitly using the physical hopping functions $\mathfrak h_\mathrm{intra}$, $\mathfrak h_\mathrm{inter}$, strain parameters $\strain_1$, $\strain_2, \Eps$ and displacement functions $\vec U_1$, $\vec U_2$. We will give explicit formulas for all the terms in \cref{eq:H_eff_phys_1} in the next subsection, and discuss the moir\'e periodicity of these operators.  The superscript $ \mathfrak X^{(n)}$ denotes that the differential operator $\mathfrak X$ has order $n$.

\subsection{Formula of Hamiltonian in physical units}\label{sec:physical}
In this subsection we provide the formula for the operators that enter \cref{eq:H_eff_phys_1}. For a detailed derivation of these terms, please refer to \cref{sec:appendix_phys_deri}.

We first note the leading order monolayer dispersion is a first-order differential operator with coefficients defined by the Bloch transform of the intralayer hopping function
\begin{equation}\label{eq:h_intra_1}
	\left[\mathfrak H^{(1)}_{jj} \right]^{\sigma\sigma'} : =  \left[ \strain_j \nabla \t {\mathfrak h} _{\mathrm{intra}}^{\sigma\sigma'}(\vec K) \right]^\top  (-i\nabla_{\vec x} ).
\end{equation}
In particular for $2\pi/3$-rotation symmetric intralayer hopping functions, we know the gradient at the Dirac points is \cite{Quinn_Kong_Luskin_Watson_2025}
\begin{equation}
\begin{gathered}\label{eq:grad_bloch_h}
	        \nabla \t {\mathfrak h} _{\mathrm{intra}}^{\sigma\sigma}(\vec K)  = (0,0)^\top, \quad 
	          \nabla \t {\mathfrak h} _{\mathrm{intra}} ^{AB} ({\vec K}) = \alpha (1,-i)^\top,
\end{gathered}
\end{equation}
where  $\alpha$  depends on the specific choice of $\mathfrak h_{\mathrm{intra}}$. We recover the Dirac cone structure of  monolayer graphene, with an additional correction from uniform strain $\strain_j$. 

We will also separate the strain and relaxation contributions by letting $\mathfrak S_{jj}(\vec x) = \mathfrak S_{jj,\mathrm{strain}} + \mathfrak S_{jj,\mathrm{relax}}(\vec x)$. 
The intralayer uniform strain correction is a constant energy shift
\begin{equation}
\begin{split}
		\mathfrak S_{jj,\mathrm{strain}}^{\sigma\sigma'} = \frac{(-1)^{j-1}}{2} \Tr\left[ \Eps \mathcal M^{\sigma\sigma'} (\vec K) \right], 
\end{split}
\end{equation}
where we denote
\begin{equation}\label{eq:def_Mk}
\begin{split}
		\mathcal M^{\sigma\sigma'} (\vec k) & := \sum_{\vec R \in \mathcal R} e^{-i \vec k \cdot \left( \vec R + \vec \tau^{\sigma\sigma'} \right) } \left( \vec R + \vec \tau^{\sigma\sigma'} \right) \left[\nabla \mathfrak h_{\mathrm{intra}}\left( \vec R + \vec \tau^{\sigma\sigma'} \right)\right]^\top. \\
\end{split}
\end{equation}
Recall the Bloch transform of the Jacobian of the intralayer hopping function $\left[\nabla \mathfrak h_{\mathrm{intra}}\left( \vec R + \vec \tau^{\sigma\sigma'} \right)\right]^\top$ is
 \begin{equation}
	\widetilde{\nabla \mathfrak h^{\sigma\sigma'}_{\mathrm{intra}}}(\vec k) := \sum_{\vec R \in \mathcal R} e^{-i \vec k \cdot \left( \vec R + \vec \tau^{\sigma\sigma'} \right) }  \left[\nabla \mathfrak h_{\mathrm{intra}}\left( \vec R + \vec \tau^{\sigma\sigma'} \right)\right]^\top, 
\end{equation}
we can also represent $\mathcal M$ as the derivative of the Bloch transform $ \mathcal M^{\sigma\sigma'} (\vec k) = i\nabla_{\vec k} \left[\widetilde{\nabla \mathfrak h^{\sigma\sigma'}_{\mathrm{intra}}}(\vec k)\right]$.

The intralayer relaxation terms are 
\begin{equation}
\begin{split}
 \left[\mathfrak S_{jj,\mathrm{relax}}(\vec x)\right]^{\sigma\sigma'}	& = - \Tr \left[ \Eps \mathcal M^{\sigma\sigma'}(\vec K) { \mathbf D \vec U_j }(\gamma_{P_j} \vec x)  \right],
\end{split}
\end{equation}
which is periodic with respect to the moir\'e lattice,
so they can be decomposed into Bloch coefficients
\begin{equation}
	\mathfrak S_{jj,\mathrm{relax}}(\vec x) = \sum_{\vec G_\m \in \mathcal R_\m^*} \t {\mathfrak S}_{jj,\mathrm{relax}} (\vec G_\m) e^{i\vec G_\m \cdot \vec x}, \quad 	 
	\left[\tilde {\mathfrak S}_{jj,\mathrm{relax}} (\vec G_\m)\right]^{\sigma\sigma'} := -\Tr \left[ \Eps \mathcal M^{\sigma\sigma'}(\vec K) \widehat{  \mathbf D \vec U_j }(B_{P_j}B_\m^{-1}\vec G_\m) \right].
\end{equation}
We use $P_1 = 2$ and $P_2 = 1$ to represent the index of the other layer, and $\widehat{  \mathbf D \vec U_j  }$ denotes the Fourier transform of the Jacobian $\mathbf D \vec U_j$ over its periodic domain $\Gamma_{P_j}$.

Lastly, following \cref{eq:T_periodicity}, we can then express the interlayer potential $\mathfrak T$ by its Fourier series
\begin{equation}\label{eq:T_def_bloch}
	\mathfrak T (\vec x) = e^{-i\vec q_1 \cdot \vec x}\sum_{\vec G_\m \in \mathcal R_\m^*} \tilde{\mathfrak T}(\vec G_\m) e^{-i \vec G_\m \cdot \vec x}, \quad \tilde{\mathfrak T}(\vec G_\m) := \frac{1}{|\Gamma_{\mathrm h}|}  e^{i \bar{\vec G} \cdot  \vec \tau_\mathrm{h}^{\sigma\sigma'} } \widehat {\mathfrak h_{12}^{\sigma\sigma'}}\left( \bar{\vec K} + \bar{\vec G} \right).
\end{equation}
Here $\Gamma_{\mathrm h} := \{ I_{\mathrm{h}} A\vec\alpha: \vec \alpha \in [0, 1)^2 \}$ is the unit cell generated by the harmonic mean of the real space lattices of the strained bilayers, and $\bar{\vec K} := \frac{1}{2}(\vec K_1 + \vec K_2)$, and $\bar{\vec G} := \frac{1}{2} (B_1 + B_2)B_\m^{-1}\vec G_\m$ are the arithmetic mean of the reciprocal lattice vectors, and $\vec \tau_\mathrm{h}^{\sigma\sigma'} := I_{\mathrm{h}} (\vec\tau^{\sigma} - \vec\tau^{\sigma'})$ is the sublattice shift in the lattice generated by $I_{\mathrm{h}} A$. We also recall the relaxed interlayer hopping function 
\begin{equation}
	\mathfrak h_{12}^{\sigma\sigma'}(\vec x) := \mathfrak h_{\mathrm{inter}} \left( \vec x + \vec U_1(-\vec x + (\vec \tau_2^\sigma - \vec\tau_2^{\sigma'}) ) - \vec U_2(- \vec x + (\vec \tau_1^\sigma - \vec \tau_1^{\sigma'})) \right).
\end{equation}

\subsection{Derivation of BM model}\label{sec:BM}

In this subsection, we apply our model to the twisted bilayer graphene, by considering only linearized rotation for the strain matrix
\begin{equation}
	 \strain_1 =
		\begin{pmatrix}
			1 & \theta/2 \\
			-\theta/2 & 1
		\end{pmatrix},\quad
		 \strain_2 = 
		\begin{pmatrix}
			1 & -\theta/2 \\
			\theta/2 & 1
		\end{pmatrix}, \quad \theta \lesssim 1.05^\circ.
	\end{equation}
	
The original BM model is related to the limit where  $\eta_{\mathrm{mech}} \uparrow \infty$ (see \cref{tab:parameter_regimes}). Recall that the energy functional \cref{eq:relax_optim_nd} for mechanical relaxation is
\begin{equation}
	\tilde{\mathcal E}_{\mathrm{nondim}} [\vec U_1, \vec U_2] := \eta_{\mathrm{mech}} \sum_{j=1}^2 W_j(\mathbf D \vec U_j) + V(\vec U_1, \vec U_2),
\end{equation}
when $\eta_{\mathrm{mech}} \uparrow \infty$, the functional is dominated by intralayer elasticity, which is minimized when the displacements vanish, and $\vec U_j = 0$. 
Setting $\strain_1,\strain_2$ as above and  $\vec U_j = 0$ , the leading order effective model \cref{eq:H_eff_phys_1} becomes the original Bistritzer-MacDonald (BM) Hamiltonian \cite{Bistritzer_MacDonald_2011}
\begin{equation} \label{eq:H_BM}
   \Hbm (\vec x) = 
    \begin{pmatrix} \alpha \vec{\sigma}_{-\theta/2} \cdot (-i \nabla_{\vec x} )  &   T(\vec x) \\   T^\dagger(\vec x) & \alpha \vec{\sigma}_{\theta/2}\cdot (-i \nabla_{\vec x}) 
    \end{pmatrix},
    \end{equation}
where 
\begin{equation}
	\vec\sigma_{\pm\theta/2}\cdot(k_1, k_2)^\top = \begin{pmatrix}
 0 & (1\pm i\theta/2)(k_1 - ik_2) \\
 (1\mp i\theta/2)(k_1 + ik_2) & 0	
 \end{pmatrix}
\end{equation}
 is computed directly from \cref{eq:h_intra_1,eq:grad_bloch_h}. The intralayer potential vanishes since $\mathbf D \vec U_j = 0$. We can further approximate the moir\'e-periodic  interlayer potential  $T$ by restricting $\mathfrak T$ to the three closest moir\'e reciprocal lattice vectors ($\vec G_{\m,0} = \vec 0$, $\vec G_{\m, 1} = B_\m \cdot (0, 1)^\top$, $\vec G_{\m, 2} = B_\m \cdot (-1,0)^\top$). 
\begin{equation}
\label{eq:T_matrix}
	T(\vec x) = \sum_{j=0}^2 T_j e^{-i (\vec q_1 + \vec G_{\m,j}) \cdot \vec x}, 
	\quad T_j = 
	\begin{pmatrix}
		w_0 & w_1 e^{-i 2\pi j/3} \\ w_1 e^{i 2\pi j/3} & w_0
	\end{pmatrix}.
\end{equation}
The parameters $w_0$ and $w_1$ represent AA and AB hopping strengths, which are equal without relaxation effects
\begin{equation}
\quad w_0 = w_1 =  \frac{1}{|\Gamma_\mathrm{h}|}  \left| \int_{\mathbb R^2} e^{-i \bar{\vec K} \cdot \vec x} \mathfrak h_{\mathrm{inter}} \left(\vec x \right) \dee \vec x \right|.
\end{equation}
Since $\vec\sigma_{\pm\theta/2} = \vec\sigma + \mathcal O(\theta)$, where $\vec \sigma = (\sigma_1, \sigma_2)^\top$ is the vector of Pauli matrices, the $\theta$-dependence of the intralayer Dirac operators in \cref{eq:H_BM} enters the multiple-scales expansion at order $\eps^2$, which is the order of the terms neglected in \cref{thm:leading_order}. We can therefore further drop this dependence and replace $\vec\sigma_{\pm\theta/2}$ by $\vec \sigma$. The resulting model with nearest-neighbor momentum hops is the model we justified in \cite{Watson_Kong_MacDonald_Luskin_2023}, where we proved that the $\theta$-dependence of the monolayer Dirac cones can be neglected. The model of Bistritzer and MacDonald \cite{Bistritzer_MacDonald_2011} retains this $\theta$-dependence, which they also noted to be small.

\subsection{Intralayer pseudo-fields} \label{sec:psuedo_fields}

It is known that strain in honeycomb lattices generates pseudo-electric and pseudo-magnetic fields that couple to the Dirac fermions \cite{kaneSizeShapeLow1997,suzuuraPhononsElectronphononScattering2002,pereiraStrainEngineeringGraphenes2009,guineaEnergyGapsZerofield2010,vozmedianoGaugeFieldsGraphene2010}. A rigorous mathematical derivation can be found in \cite{liPseudomagnetismStrainedDiscrete2026}, and  pseudo-magnetic fields generated by relaxation in TBG is also studied in \cite{Kang_Vafek_2023}. Viewed from a single layer, relaxation induced by the other layer acts as a moir\'e periodic strain applied on top of the uniform strain $\strain_j$. In this subsection, we write the intralayer blocks of \cref{eq:H_eff_phys_1} as a Dirac operator coupled to a pseudo-electric scalar potential $\mathcal V_j$ and a pseudo-magnetic vector potential $\vec {\mathcal A}_j$, both generated by this combined deformation. Throughout, we assume that $\mathfrak h_{\mathrm{intra}}$ is radial.

By \cref{eq:h_intra_1,eq:grad_bloch_h}, these blocks are
\begin{equation}\label{eq:H_eff_jj}
	H^{\mathrm{eff}}_{jj}(\vec x) = \mathfrak H^{(1)}_{jj}  + \mathfrak S_{jj} (\vec x), \quad  \mathfrak H^{(1)}_{jj} = \alpha \vec \sigma_j \cdot(-i\nabla_{\vec x}), \quad \vec \sigma_j := \strain_j \vec \sigma,
\end{equation}
where $\vec \sigma := (\sigma_1, \sigma_2)^\top$ are the Pauli matrices acting on the sublattice index. Since $\vec \sigma_j \cdot \vec k = \vec\sigma \cdot (\strain_j^\top \vec k)$, the operator $\mathfrak H^{(1)}_{jj}$ is the Dirac operator of the uniformly strained layer $j$.

An atom of layer $j$ at position $\vec r$ in unstrained graphene is moved to $\strain_j \vec r$ by the uniform strain and then to $\strain_j \vec r + \U_j(\strain_j \vec r)$ by relaxation, so that the total deformation of layer $j$ is
\begin{equation}
	\varphi_j(\vec r) := \strain_j \vec r + \U_j(\strain_j \vec r).
\end{equation}
We now focus on layer 1, for which $\Eps_1 = \Eps/2$. In the variable $\vec x = \strain_1 \vec r$ of the effective Hamiltonian, the displacement gradient of $\varphi_1$ is
\begin{equation}\label{eq:total_disp_grad}
	\mathbf D \varphi_1(\strain_1^{-1} \vec x) - I = \frac{\Eps}{2} + \mathbf D \U_1(\vec x) \strain_1,
\end{equation}
where the first term is the uniform deformation of \cref{as:small_deform} and the second term is due to relaxation.
We will see that the intralayer potential $\mathfrak S_{11}$ is linear in the displacement gradient \cref{eq:total_disp_grad}. The strain term and the relaxation term is
\begin{equation}
	\mathfrak S_{11,\mathrm{strain}}^{\sigma\sigma'} = \frac{1}{2} \Tr [ \mathcal M^{\sigma\sigma'}(\vec K) \Eps ], \quad \mathfrak S_{11,\mathrm{relax}}^{\sigma\sigma'}(\vec x) = -\Tr [\Eps \mathcal M^{\sigma\sigma'}(\vec K) { \mathbf D \vec U_1 }(\gamma_{2} \vec x)  ].
\end{equation}
The chain rule $\mathbf D \vec U_1(\gamma_2 \vec x) \gamma_2 = \mathbf D \U_1(\vec x)$ turns the relaxation term  into $\mathfrak S_{11,\mathrm{relax}}^{\sigma\sigma'}(\vec x) = \Tr [ \mathcal M^{\sigma\sigma'}(\vec K) \mathbf D \U_1(\vec x) \strain_1 ]$, so that
\begin{equation}\label{eq:S_total}
	\mathfrak S_{11}^{\sigma\sigma'}(\vec x) = \Tr \left[ \mathcal M^{\sigma\sigma'}(\vec K) \left( \frac{\Eps}{2} + \mathbf D \U_1(\vec x) \strain_1 \right) \right].
\end{equation}
For radial $\mathfrak h_{\mathrm{intra}}$, \cref{prop:M} gives
\begin{equation}
	\begin{gathered}\label{eq:eval_M}
	\mathcal M^{\A\A}(\vec K) = \mathcal M^{\B\B}(\vec K) = \beta_0 I_{2\times 2}, \\
	\mathcal M^{\A\B}(\vec K) = \beta_1
	\begin{pmatrix}
		1 & i \\ i & -1
	\end{pmatrix}, \quad
	\mathcal M^{\B\A}(\vec K) = \beta_1
	\begin{pmatrix}
		1 & -i \\ -i & -1
	\end{pmatrix}.
\end{gathered}
\end{equation}

To see how the uniform strain and relaxation combine, we decompose the relaxation term into the same Pauli matrices basis as the uniform strain in \cref{ex:strain},
\begin{equation}\label{eq:strain_tensor}
	\Eps = \begin{pmatrix}
		\eps_+ + \eps_- & \eps_{xy} + \theta \\
		\eps_{xy} - \theta & \eps_+ - \eps_-
	\end{pmatrix}, \quad
	\mathbf D \U_1(\vec x) \strain_1 = \frac{1}{2}\begin{pmatrix}
		e_{1,+}(\vec x) + e_{1,-}(\vec x) & e_{1,xy}(\vec x) + \omega_1(\vec x) \\
		e_{1,xy}(\vec x) - \omega_1(\vec x) & e_{1,+}(\vec x) - e_{1,-}(\vec x)
	\end{pmatrix}.
\end{equation}
Substituting \cref{eq:eval_M,eq:strain_tensor} into \cref{eq:S_total} and evaluating the traces gives
\begin{equation}\label{eq:S_pauli}
	\mathfrak S_{11}(\vec x) = \beta_0 \left[ \eps_+ + e_{1,+}(\vec x) \right] I_{2\times 2} + \beta_1 \vec \sigma \cdot
	\begin{pmatrix}
		\eps_- + e_{1,-}(\vec x) \\ -\eps_{xy} - e_{1,xy}(\vec x)
	\end{pmatrix},
\end{equation}
in which neither the twist $\theta$ nor the local rotation $\omega_1$ appears. Since $\alpha \vec \sigma_1 \cdot \vec {\mathcal A} = \alpha \vec \sigma \cdot (\strain_1^\top \vec {\mathcal A})$, with $\vec \sigma_1 = \strain_1 \vec \sigma$ as in \cref{eq:H_eff_jj}, the intralayer block of layer 1 takes the form of a Dirac operator coupled to pseudo-fields,
\begin{equation}\label{eq:H_pseudo}
	H^{\mathrm{eff}}_{11}(\vec x) = \alpha \vec\sigma_1 \cdot \left(-i\nabla_{\vec x} + \vec {\mathcal A}_1(\vec x) \right) + \mathcal V_1(\vec x) I_{2\times 2},
\end{equation}
with the pseudo-electric scalar potential and the pseudo-magnetic vector potential
\begin{equation}\label{eq:pseudo_potentials}
	\mathcal V_1(\vec x) := \beta_0 \left[ \eps_+ + e_{1,+}(\vec x) \right], \quad
	\vec {\mathcal A}_1(\vec x) := \frac{\beta_1}{\alpha} \strain_1^{-\top}
	\begin{pmatrix}
		\eps_- + e_{1,-}(\vec x) \\ -\eps_{xy} - e_{1,xy}(\vec x)
	\end{pmatrix}.
\end{equation}
Since $\U_1$ is moir\'e periodic, the relaxation modes $e_{1,+}$, $e_{1,-}$, and $e_{1,xy}$ are moir\'e periodic with zero mean. The uniform strain therefore contributes the constant parts of $\mathcal V_1$ and $\vec {\mathcal A}_1$, which shift the energy and the Dirac point of layer 1, while relaxation contributes zero-mean moir\'e periodic fields. 

Since $\strain_1 = I + \mathcal O(\eps)$ and $\mathbf D \U_1 = \mathcal O(\eps)$, replacing $\strain_1$ by $I$ in \cref{eq:strain_tensor,eq:pseudo_potentials} only introduces a relative error of $\mathcal O(\eps)$. Writing $\vec x = (x, y)^\top$ and $\U_1 = (\mathfrak u_{1,x}, \mathfrak u_{1,y})^\top$, the pseudo-fields of layer 1 are approximately
\begin{equation}\label{eq:pseudo_leading}
	\mathcal V_1 \approx \beta_0 \left( \eps_+ + \operatorname{div} \U_1 \right), \quad
	\vec {\mathcal A}_1 \approx \frac{\beta_1}{\alpha}
	\begin{pmatrix}
		\eps_- + \partial_x \mathfrak u_{1,x} - \partial_y \mathfrak u_{1,y} \\
		-\eps_{xy} - \partial_x \mathfrak u_{1,y} - \partial_y \mathfrak u_{1,x}
	\end{pmatrix}.
\end{equation}

For layer 2, the uniform deformation is $\Eps_2 = -\Eps/2$, so the derivation above applies with $\eps_+$, $\eps_-$, $\eps_{xy}$, and $\theta$ replaced by their negatives and $(\strain_1, \U_1)$ replaced by $(\strain_2, \U_2)$. Up to $\mathcal O(\eps)$ corrections from $\strain_j^{-\top}$, the constant parts of the pseudo-fields are therefore opposite in the two layers, so that isotropic heterostrain shifts the energies of the two layers in opposite directions, and anisotropic and shear heterostrain shift their Dirac points in opposite directions. 

In the absence of relaxation, our derivation is a generalization of the strain correction in TBG in previous works of \cite{Nakatsuji_Koshino_2022, Herzog-Arbeitman_Yu_Calugaru_Hu_Regnault_Vafek_Kang_Bernevig_2024}, in which they assumed hopping only occurs between nearest A and B sites. Writing $\mathfrak h_{\mathrm{intra}}(\vec x) = h_{\mathrm{rad}}(\|\vec x\|)$, we can evaluate directly
\begin{equation}\label{eq:alpha_beta_nn}
	\alpha = -\frac{\sqrt 3 a}{2} h_{\mathrm{rad}}\left(\frac{a}{\sqrt{3}}\right), \quad \beta_0 = 0 ,\quad \beta_1 = -\frac{\sqrt 3 a}{4} h_{\mathrm{rad}}'\left(\frac{a}{\sqrt{3}}\right),
\end{equation}
and the constant part of \cref{eq:S_pauli} reduces to $\beta_1 \vec \sigma \cdot (\eps_-, -\eps_{xy})^\top$.

\section{Band Structure for strained and relaxed TBG}\label{sec:bands}

In this section, we present numerical computations of the spectral properties of continuum Hamiltonians accounting for various strain and relaxation effects, and discuss effects of real-space symmetry breaking on the spectral properties. The following lemma provides justification of expressing the spectrum of the Hamiltonian using the Bloch bands in the moir\'e Brillouin zone.

\begin{lemma}
	Let $H^\mathrm{eff}$ be as in \cref{eq:H_eff_phys_1} and let $\Theta$ be the translation operator $\Theta_{\vec R} f(\vec x) := f(\vec x - \vec R)$. Recall the momentum shift $\vec q_1 = \vec K_1 - \vec K_2$, the following commutation relation holds for the momentum shifted translation $\t\Theta_{\vec R_\m}$:
	\begin{equation}
		\t\Theta_{\vec R_\m} H^{\mathrm{eff}} = H^\mathrm{eff} \t\Theta_{\vec R_\m}, \quad \t\Theta_{\vec R_\m} :=  \diag \left(1, 1, e^{i\vec q_1\cdot \vec R_\m}, e^{i\vec q_1\cdot \vec R_\m}\right)  \Theta_{\vec R_\m}, \quad \vec R_\m \in \mathcal R_\m.
	\end{equation}
\end{lemma}
\begin{proof} 
It follows  directly from
$      \mathfrak T(\vec x + \vec R_\m) = \mathfrak T(\vec x)      e^{-i \vec q_1 \cdot \vec R_\m}$,  and moir\'e-periodicity of $\mathfrak S_{jj,\mathrm r}$.
\end{proof}

The phase shifts originate from the fact that the wave packets of each layer are centered at their respectively strained Dirac points $\vec K_1$ and $\vec K_2$, so that real space translations will introduce a phase difference between two layers. The lemma allows us to seek eigenfunctions of $H^\mathrm{eff}$ in forms of  
\begin{equation}
	 \mathcal U^\dagger H^\mathrm{eff}  \mathcal U \phi_{\vec k} = E_{\vec k} \phi_{\vec k}, \quad \mathcal U :=  \diag \left(1, 1, e^{i\vec q_1\cdot \vec x}, e^{i\vec q_1\cdot \vec x}\right),
\end{equation}
where the Bloch eigenfunctions $\phi_{\vec k}(\vec x) := e^{i\vec k \cdot \vec x} v_{\vec k}(\vec x)$ have plane wave and periodic components $v_{\vec k} (\vec x + \vec R_\m) = v_{\vec k}(\vec x)$ and $\vec k \in \Gamma_\m^*$. We are interested in computing the spectrum of the momentum space Hamiltonian
\begin{equation}
	H(\vec k) :=   e^{-i\vec k \cdot \vec x}  \mathcal U^\dagger H^\mathrm{eff}  \mathcal U e^{i\vec k \cdot \vec x},
\end{equation}
which acts on the moir\'e periodic components $v_{\vec k}$. We can then numerically compute the eigenvalues by decomposing $v_{\vec k}$ into its Fourier modes $\t v_{\vec k}(\vec G_\m)$, and truncating the high frequency modes for a finite-dimensional calculation. The truncation is justified by the decay of Bloch coefficients of Hamiltonian $H(\vec k)$, following  \cref{sec:physical}. 

In the following computations, we compute band structures from the leading order model $H^{\mathrm{eff}}$ of \cref{eq:H_eff_phys_1}, truncating momentum hops to five shells.
We will show the band structure $E_{\vec k}$ for strained and relaxed twisted bilayer graphene around the magic angle. That is, recall that in \cref{ex:strain} we represent the strain matrix by	
\begin{equation}
			\Eps = \begin{pmatrix}
 	\eps_+ + \eps_- & \eps_{xy} +\theta \\
  	\eps_{xy} -\theta & \eps_+ - \eps_-
 	\end{pmatrix}, \quad \theta \approx 1.05^\circ.
\end{equation} 
These types of strain model the magic angle TBG in the experimental setting, where a typical sample may contain $\sim 0.1\% - 0.7\%$ strain.

\subsection{Relaxation strength and twist angle variation}
\begin{figure}[h!]
\includegraphics[width=.4\linewidth]{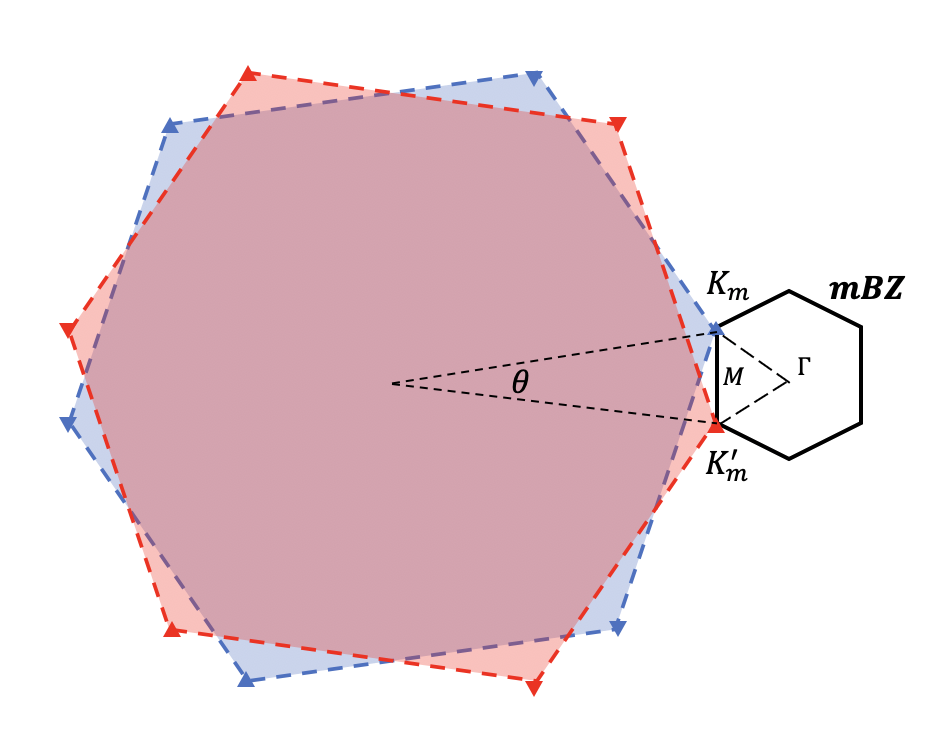}	
\caption{The Brillouin zones for monolayer graphene for layer 1, $\Gamma_1^*$, in blue and layer 2, $\Gamma_2^*,$ in red. They differ by a relative twist angle $\theta$. The moir\'e Brillouin zone (mBZ) $\Gamma_\m^*$ is shown in black. The high-symmetry points of mBZ are the center of the hexagon, $\vec\Gamma$, the vertices of the hexagon, $\vec K_\m$ and $\vec K_\m'$, which are also $\vec K$ points of layer 1 and layer 2, and the midpoint of an edge $\vec M$. Note that the mBZ is a regular hexagon for pure twist, while the strain may change the length of its edges. The high-symmetry points may still be defined in this way. \label{fig:mBZ}}
\end{figure}

We first investigate how structural relaxation affects the electronic properties by plotting the band structure of bilayer graphene with pure twist at the magic angle.  We fix $\eps_+, \eps_-, \eps_{xy} = 0$, $\theta = 1.05^\circ$, and compute the displacement fields $\U_j^\lambda$ where the interlayer misfit energy in the energy functional \cref{eq:relax_optim} is scaled by $\lambda \in [0,1]$
\begin{equation}
	\left(\U_1^\lambda, \U_2^\lambda \right) = \arg \min \left[\sum_{j=1}^2 \mathcal E_\mathrm{intra}(\U_j) +  \lambda \mathcal E_\mathrm{inter}(\U_1 -  \U_2) \right].
\end{equation}
At $\lambda = 0$, we have $\U_j^0 = 0$ and the system is unrelaxed. The realistic relaxation profile is obtained when $\lambda = 1$. In numerical computations, we use parameters from \cite{relaxphysics18} to compute the displacements, and hopping functions from \cite{Fang_Kaxiras_2016}. The band structure $E_{\vec k}$ is plotted along the high-symmetry points of the moir\'e Brillouin zone (see \cref{fig:mBZ}).

\begin{figure}[h!]
\includegraphics[width=.3\linewidth]{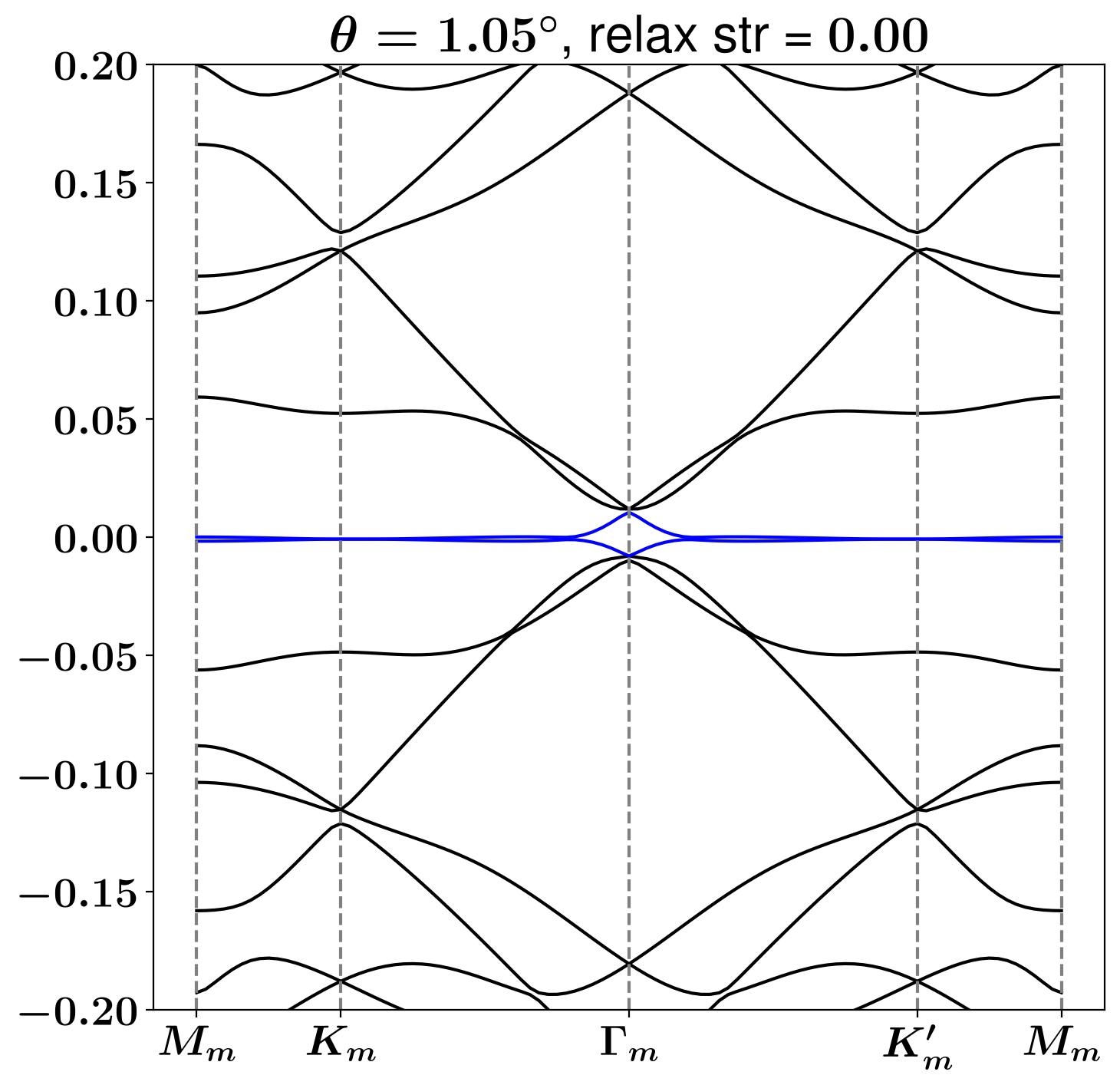}
\includegraphics[width=.3\linewidth]{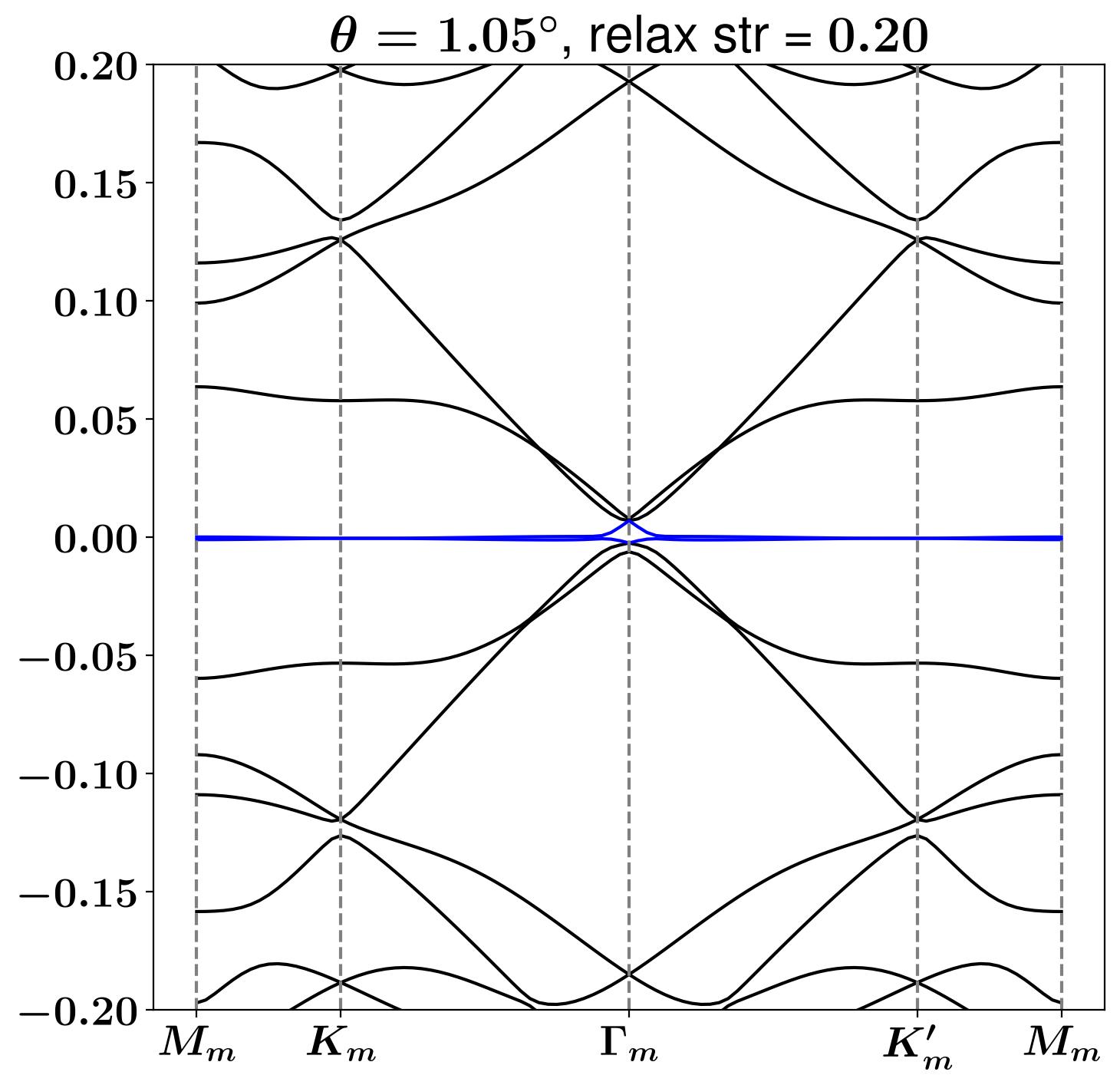}
\includegraphics[width=.3\linewidth]{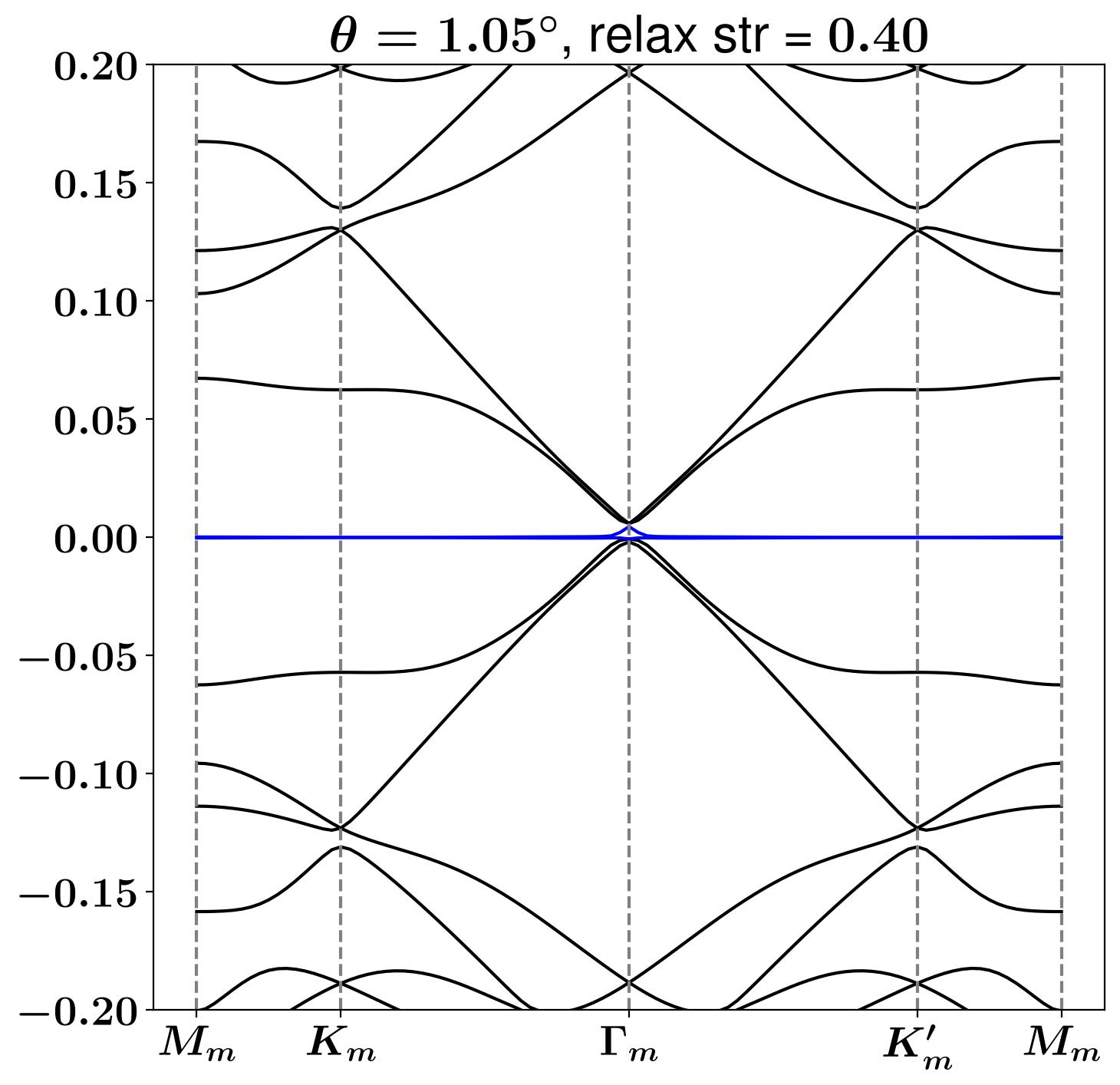}
\includegraphics[width=.3\linewidth]{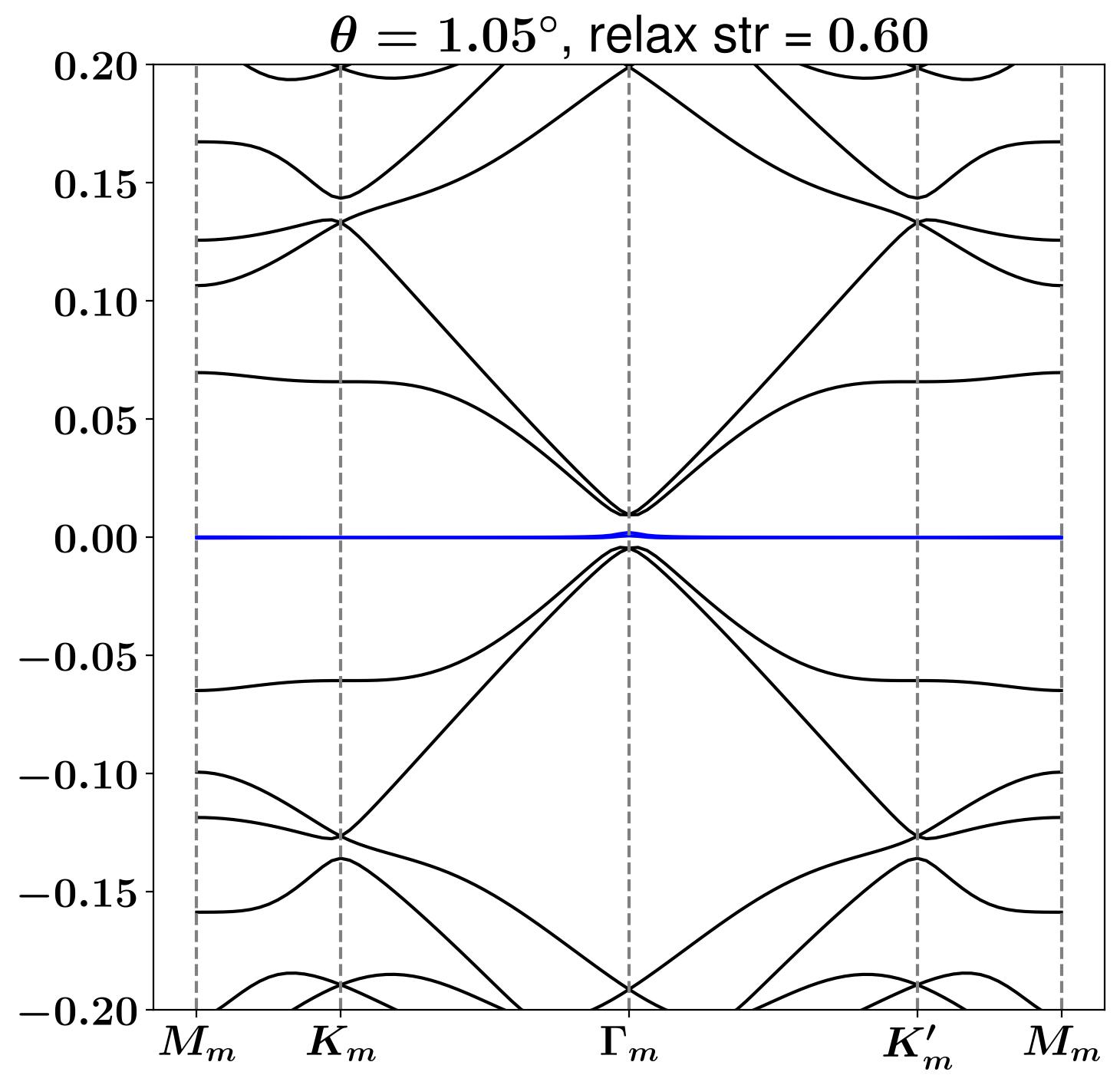}
\includegraphics[width=.3\linewidth]{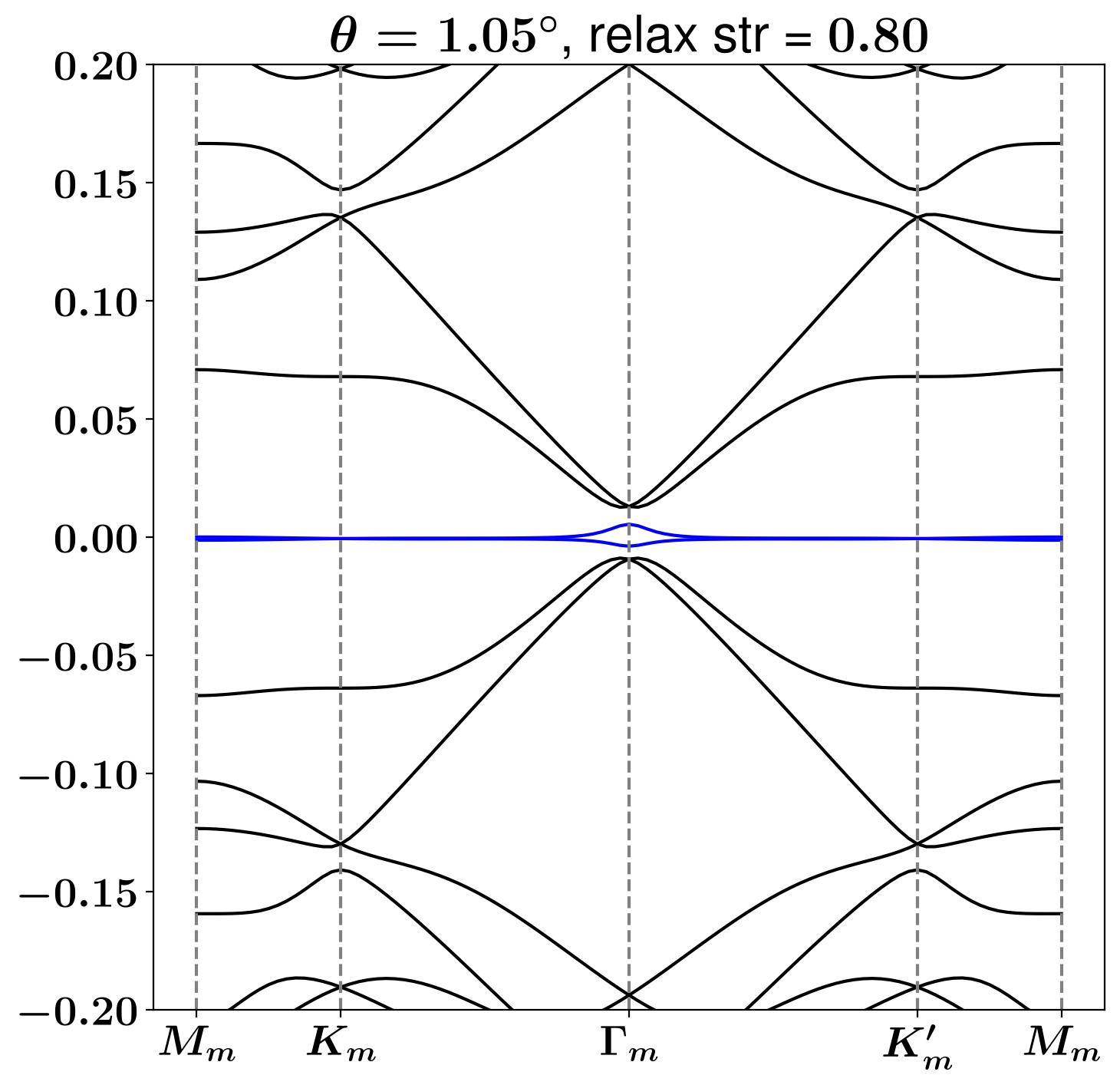}
\includegraphics[width=.3\linewidth]{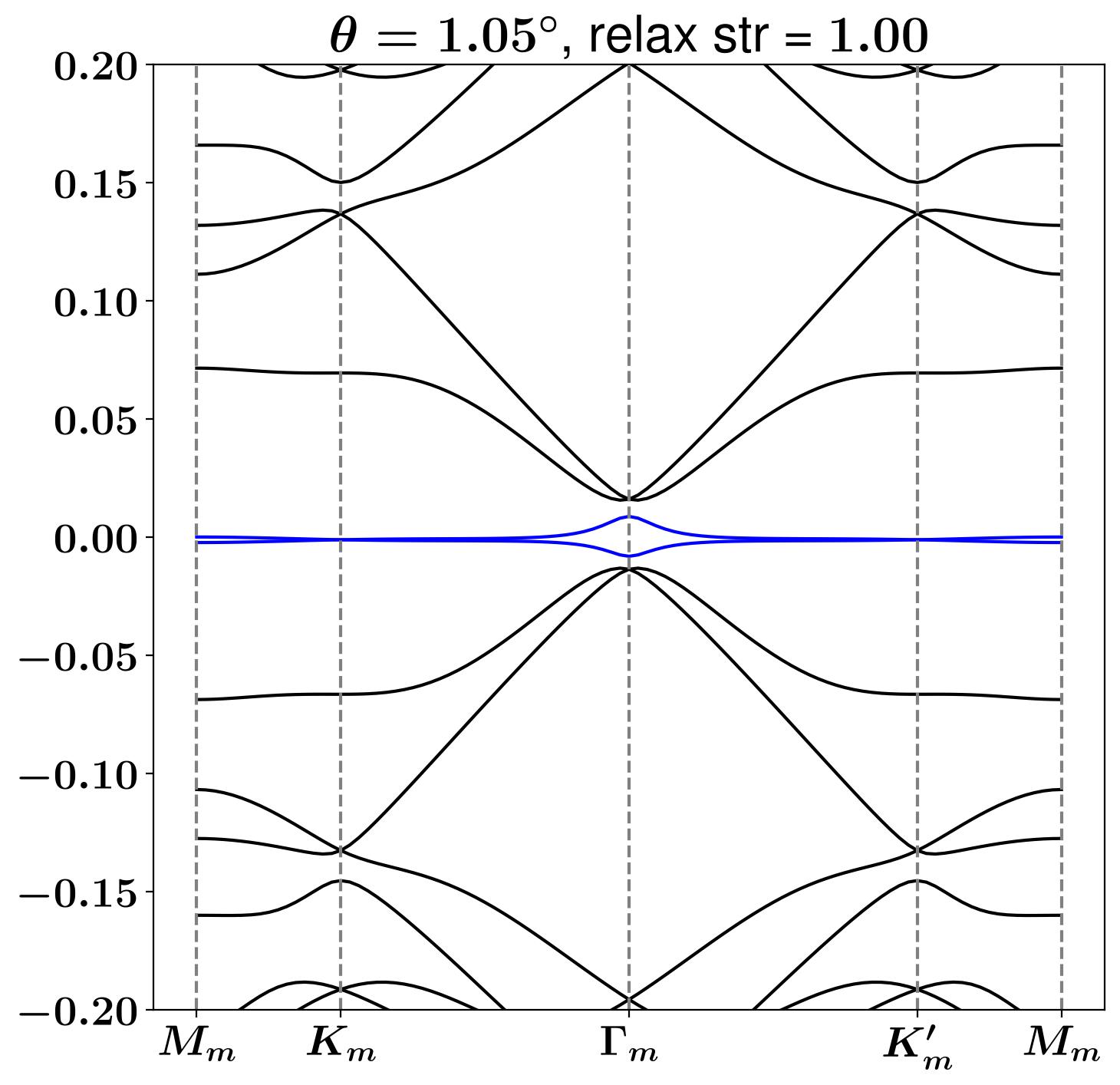}
\caption{\label{fig:relax_str} Band structure of TBG with $\theta = 1.05^\circ$, with different relative relaxation strength $\lambda$. $\lambda = 0$ corresponds to unrelaxed TBG, and $\lambda = 1$ corresponds to realistic relaxation. The energy of the bands is in  eV. The flat bands are highlighted in blue.}
\end{figure}

The resulting band structure after varying the relaxation strength is shown in \cref{fig:relax_str}. We observe as relaxation strength increases, its effects are more noticeable within the flat bands near the Fermi energy. There is a phase transition characterized by an opening of energy gap between the flat bands and the dispersive bottom bands. For $\lambda \leq 0.4$, the flat bands touch the remote bands below them at $\vec\Gamma$, while for $\lambda \geq 0.6$ they are separated from the remote bands below and above. The gap opening comes with an inversion between upper and lower flat bands at $\vec\Gamma$, where the state at the top of the flat bands for $\lambda = 0.4$ moves to the bottom for $\lambda = 0.6$. The relaxed bands still approximately satisfy $E_{\vec k} = - E_{-\vec k}$, so the particle-hole symmetry is only weakly broken in the leading order model. This confirms that the stronger particle-hole asymmetry of the higher-order model for unrelaxed TBG \cite{Quinn_Kong_Luskin_Watson_2025} and of the relaxed bands in \cite{Kang_Vafek_2023, kongRelaxationEffectsHartreeFock2026} comes from corrections beyond the leading order model. The interplay of lattice relaxation and electronic properties is quite sensitive in this regime, and the gap opening is consistent with previous results from \cite{Kang_Vafek_2023, kongRelaxationEffectsHartreeFock2026}.

\begin{figure}[h!]
\includegraphics[width=.3\linewidth]{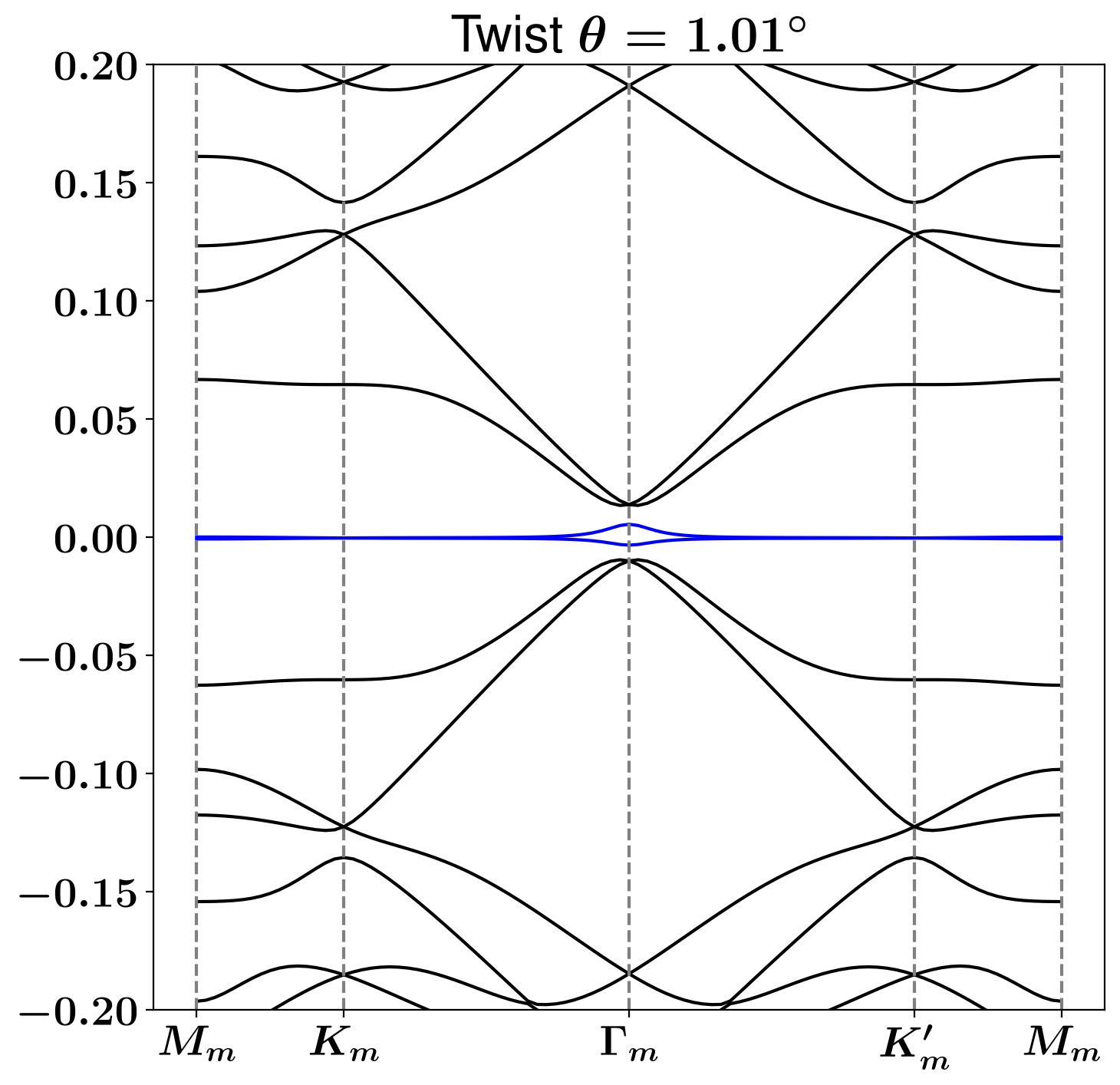}
\includegraphics[width=.3\linewidth]{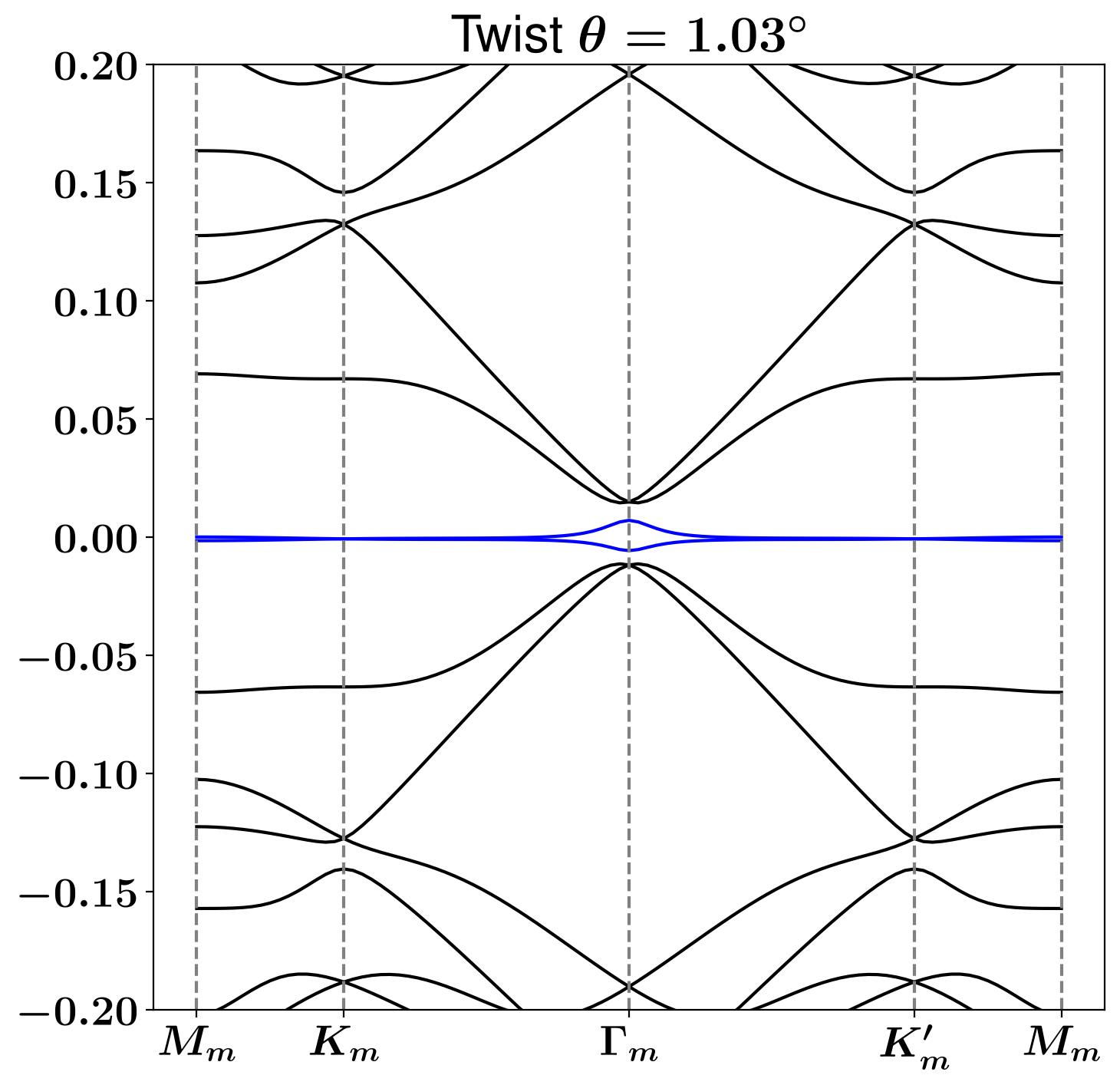}
\includegraphics[width=.3\linewidth]{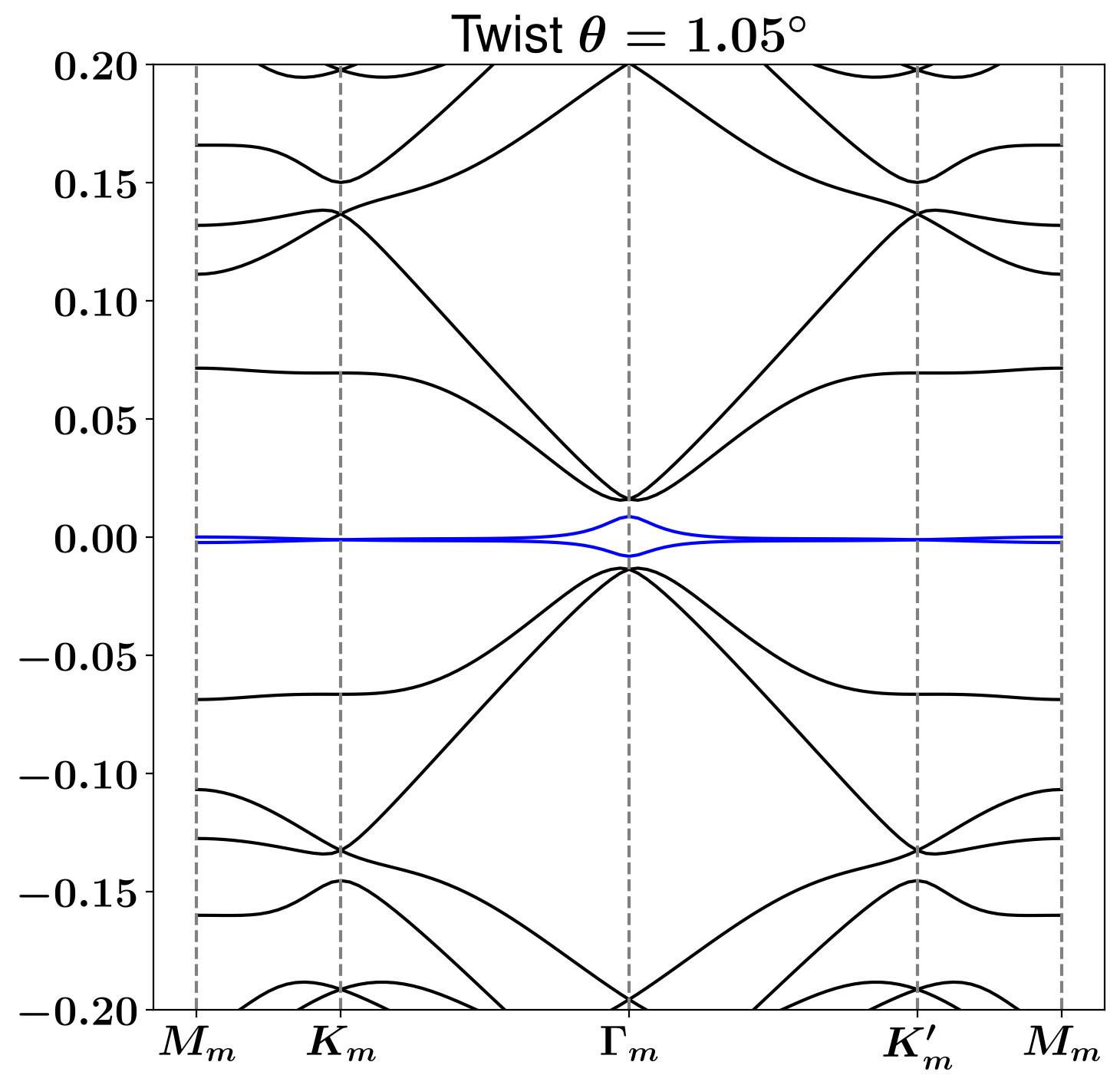}
\includegraphics[width=.3\linewidth]{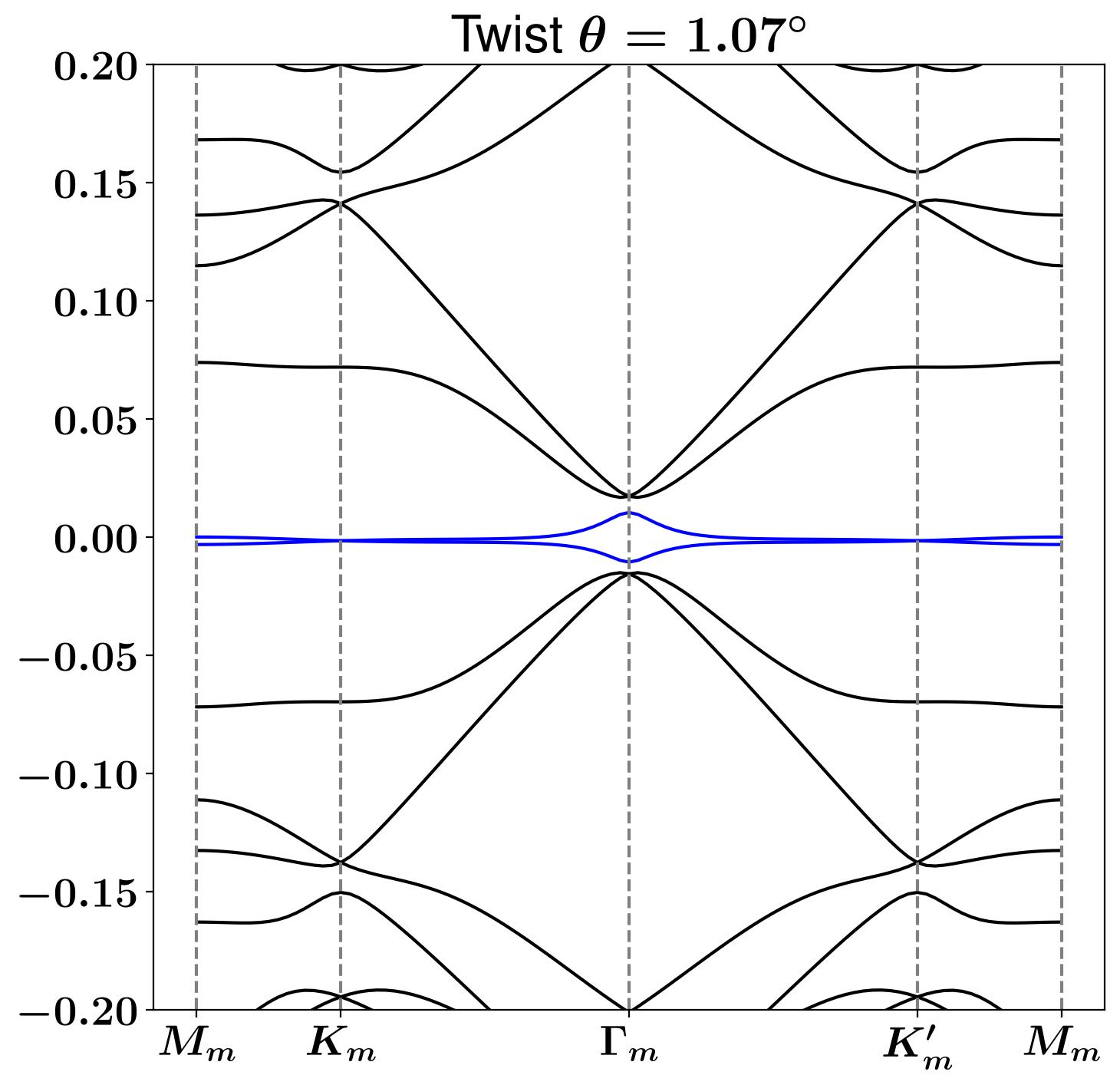}
\includegraphics[width=.3\linewidth]{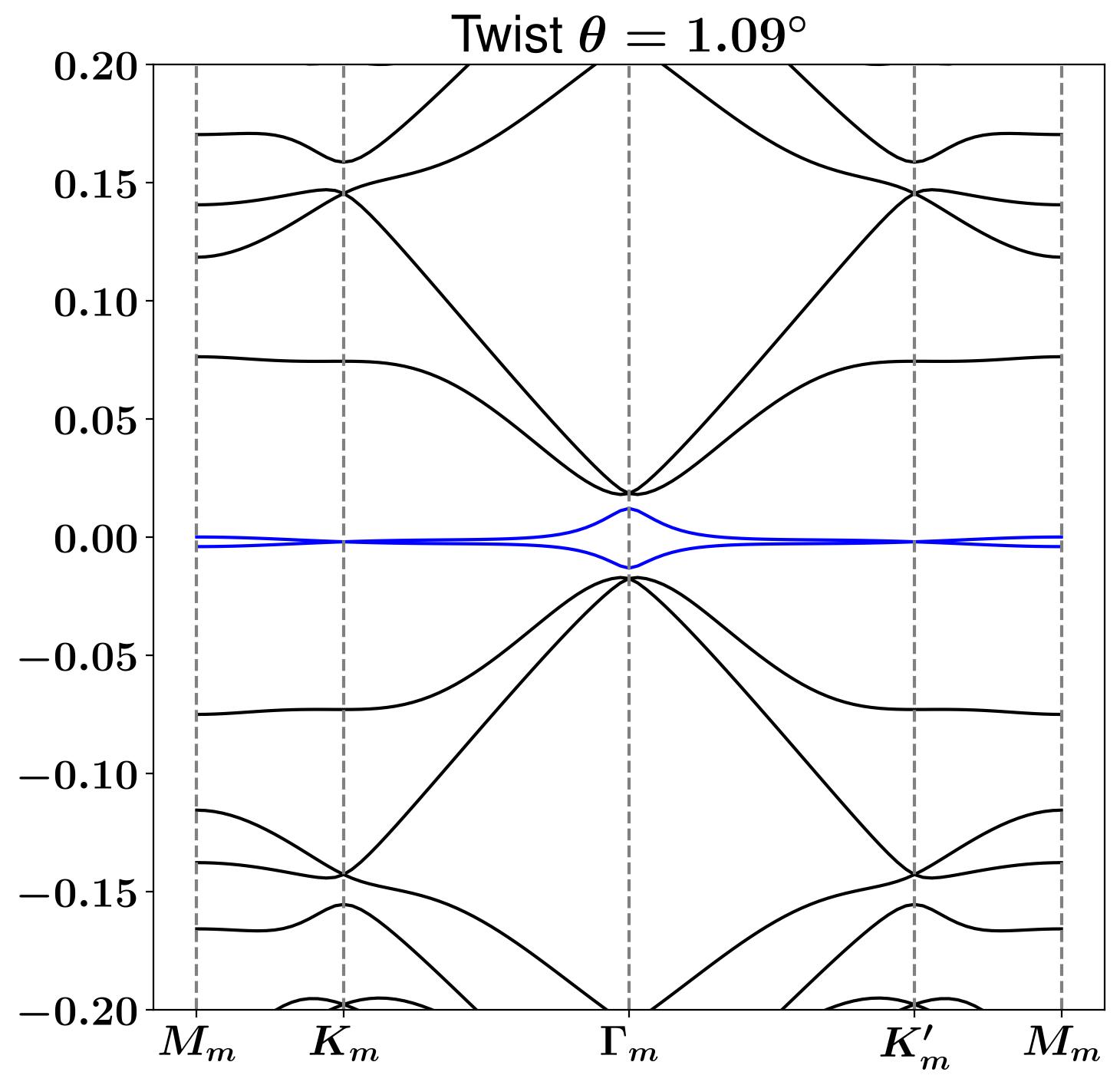}
\caption{Band structure of relaxed TBG with different twist angles close to the magic angle. The energy of the bands is in  eV. The flat bands are highlighted in blue. \label{fig:twist}}
\end{figure}

To investigate the sensitivity of twist angle in this system, we then vary the twist angle by plotting the band structure for  $\theta \in \{1.01^\circ, 1.03^\circ, 1.05^\circ, 1.07^\circ, 1.09^\circ\}$. The resulting band structures in \cref{fig:twist} show that in this range of twist angles, the two bands around the Fermi energy are still relatively flat and gapped away from the remote bands. The flat band dispersions differ near the $\vec{\Gamma}$ points. This finding is consistent with the notion of ``magic range" of twist angles where strongly correlated phases may occur because of flat single-particle dispersion \cite{Bennett2024}.

\subsection{Strained TBG and symmetry breaking}
\begin{figure}[h!]
\includegraphics[width=.3\linewidth]{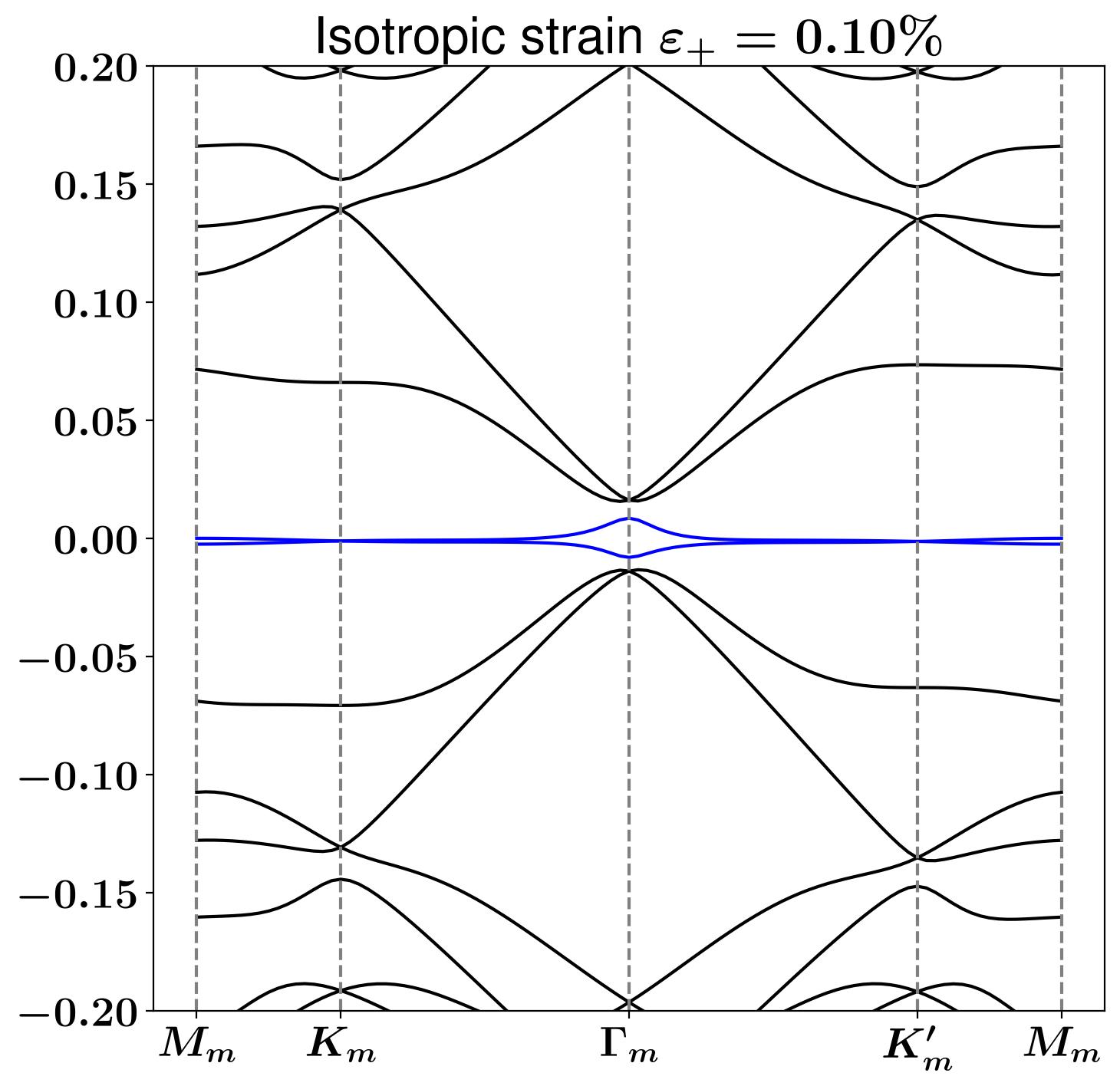}
\includegraphics[width=.3\linewidth]{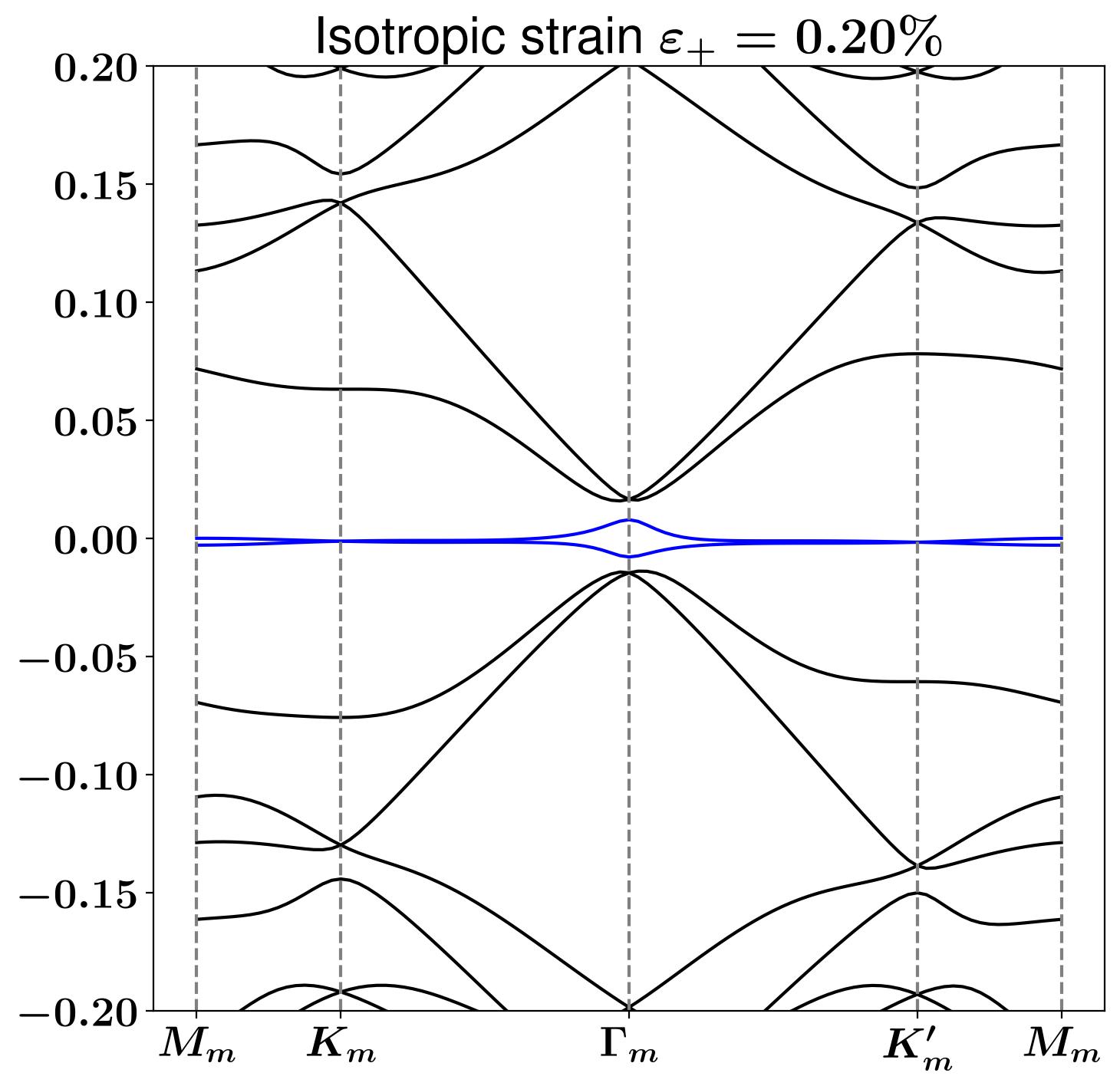}
\includegraphics[width=.3\linewidth]{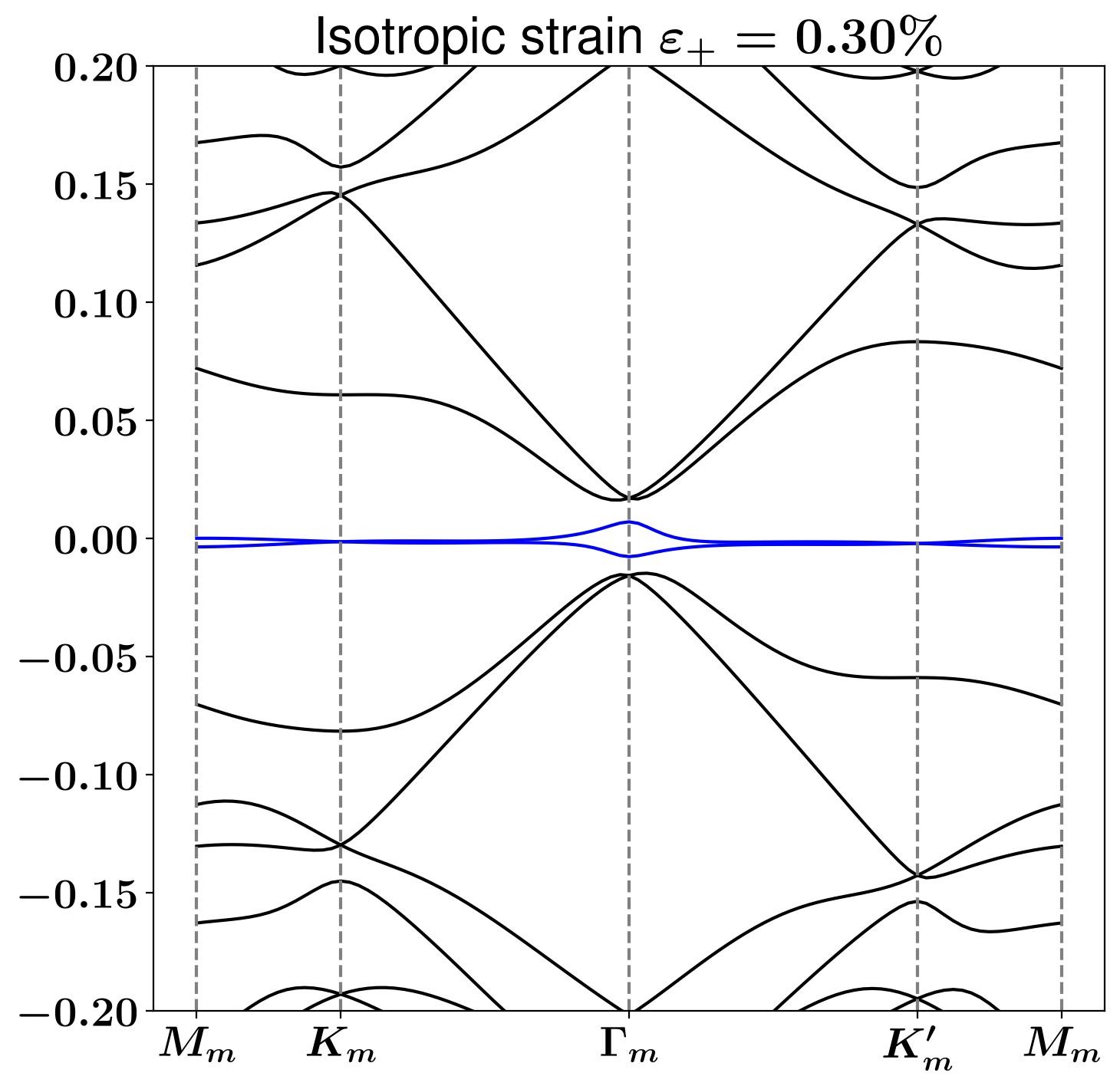}
\includegraphics[width=.3\linewidth]{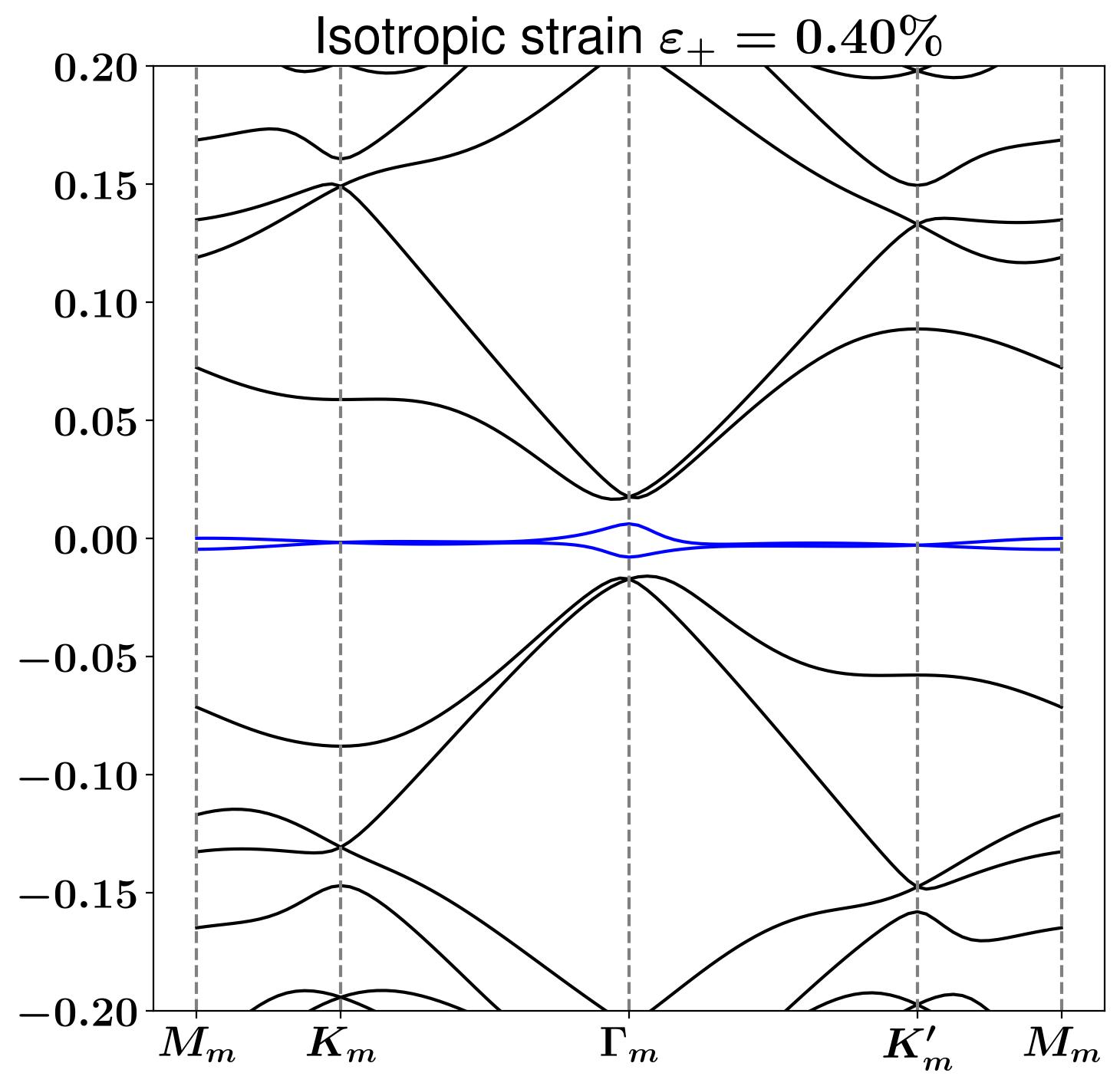}
\includegraphics[width=.3\linewidth]{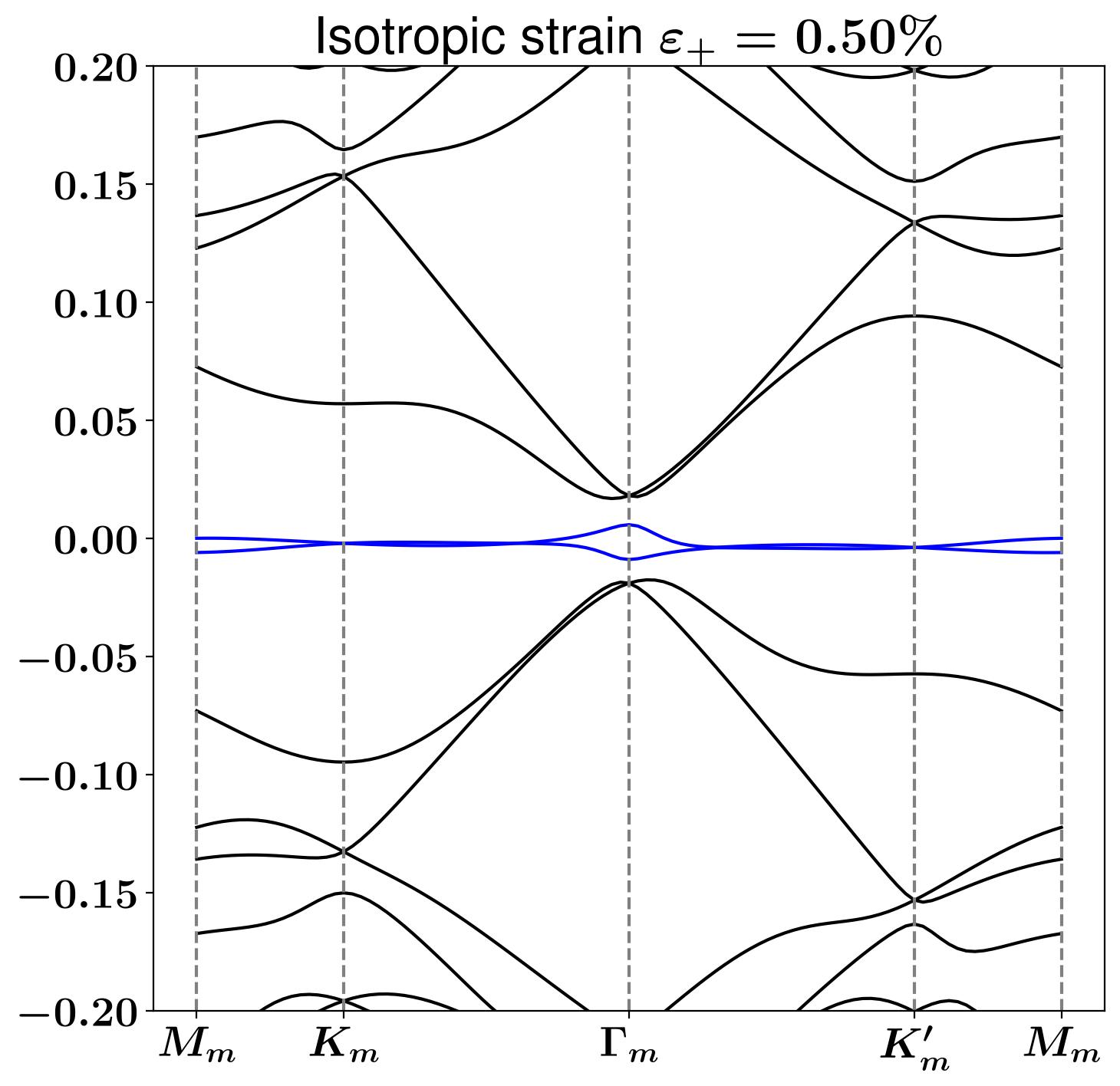}
\caption{Band structure of relaxed TBG with $\theta = 1.05^\circ$ and isotropic strain. The energy of the bands is in  eV. The flat bands are highlighted in blue.\label{fig:isotropic}}
\end{figure}

\begin{figure}[h!]
\includegraphics[width=.3\linewidth]{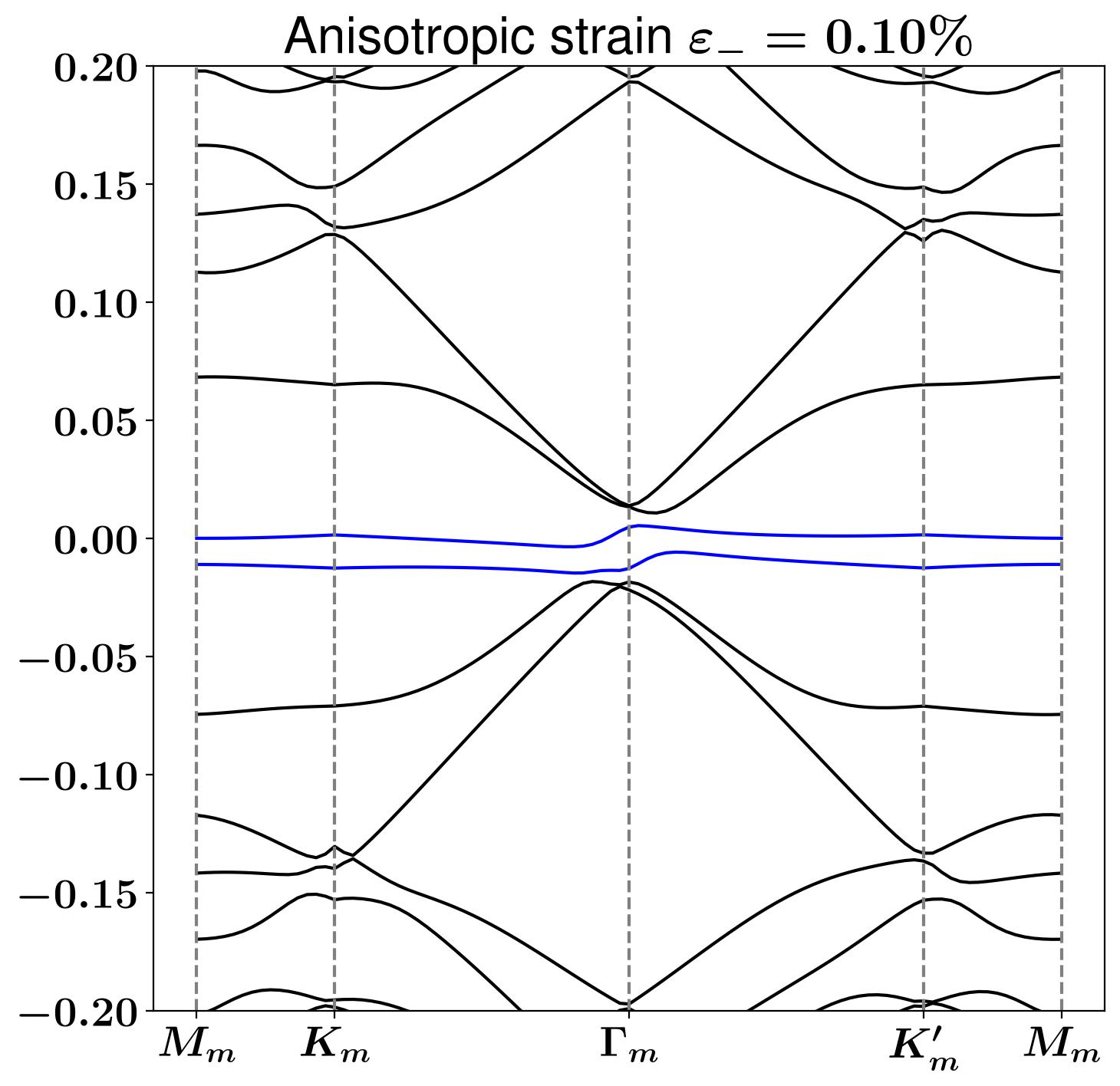}
\includegraphics[width=.3\linewidth]{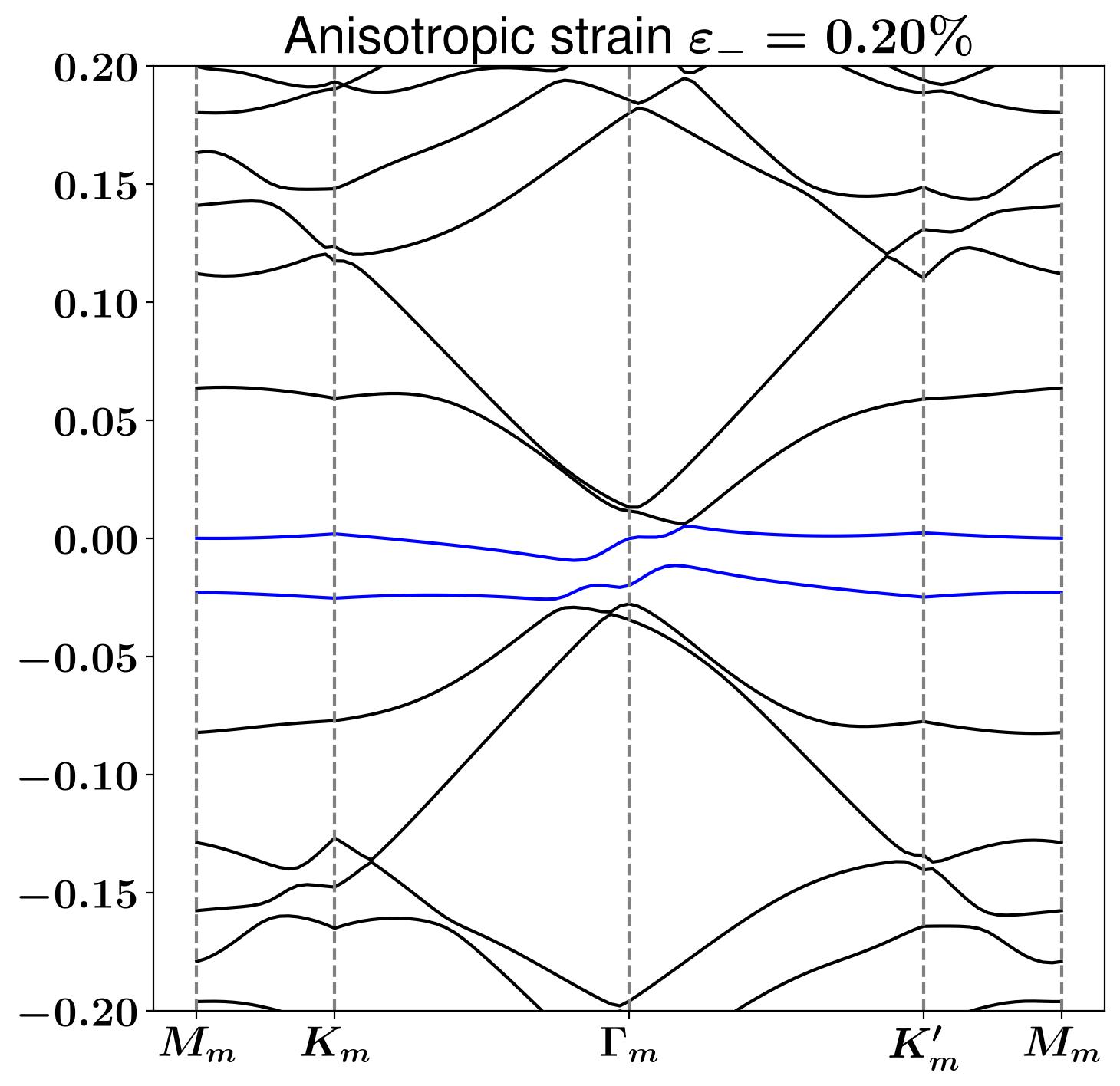}
\includegraphics[width=.3\linewidth]{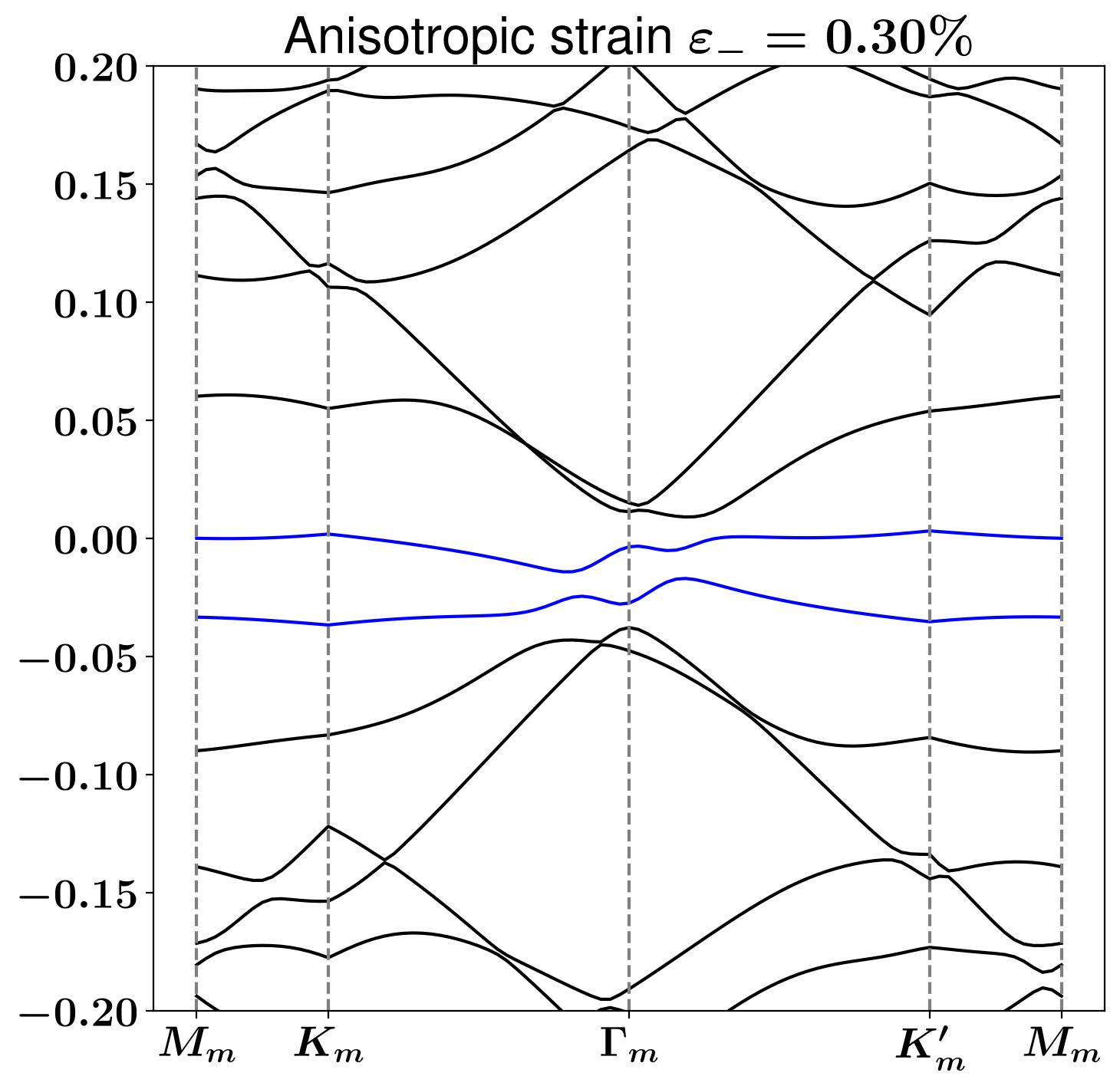}
\includegraphics[width=.3\linewidth]{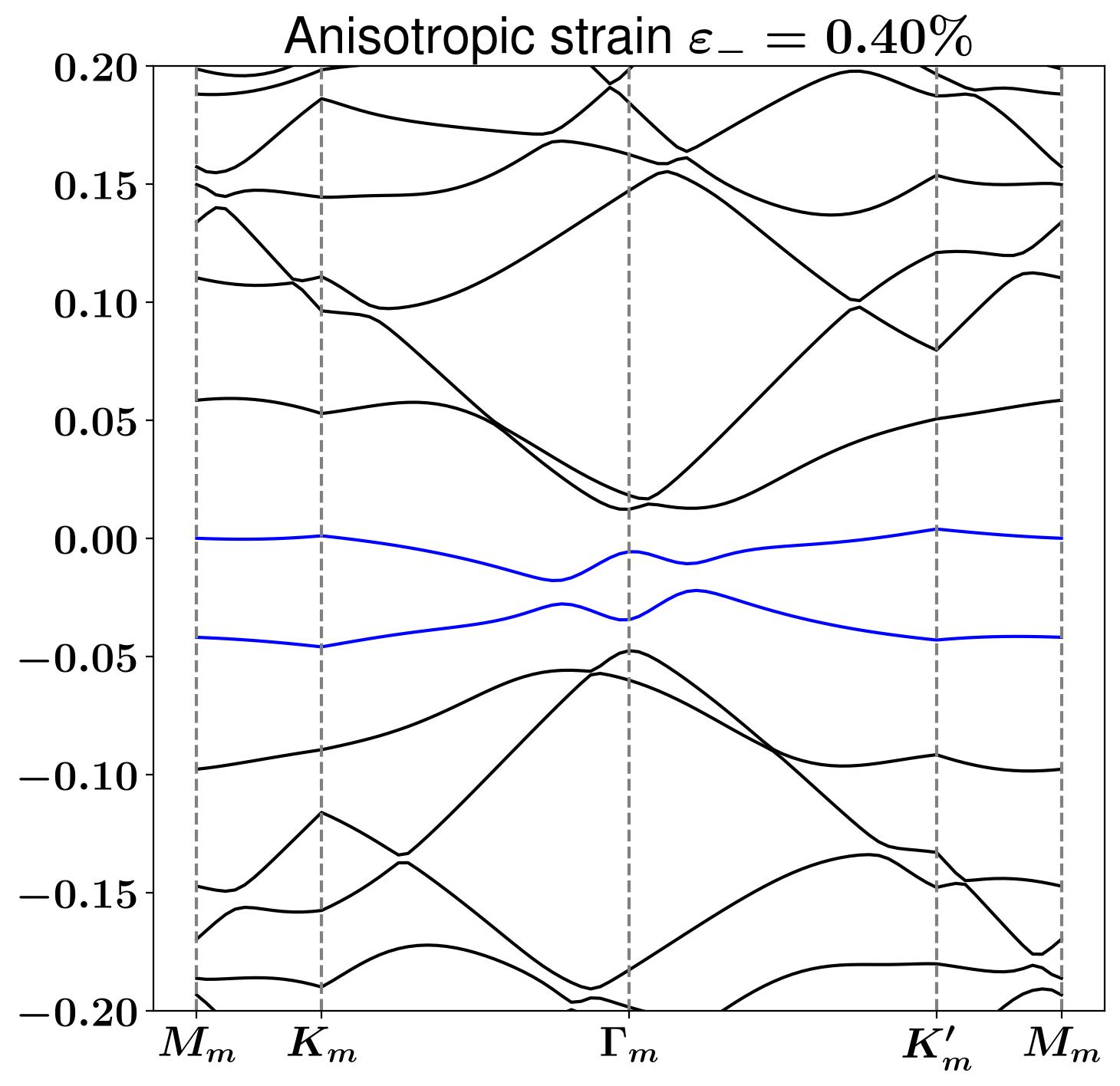}
\includegraphics[width=.3\linewidth]{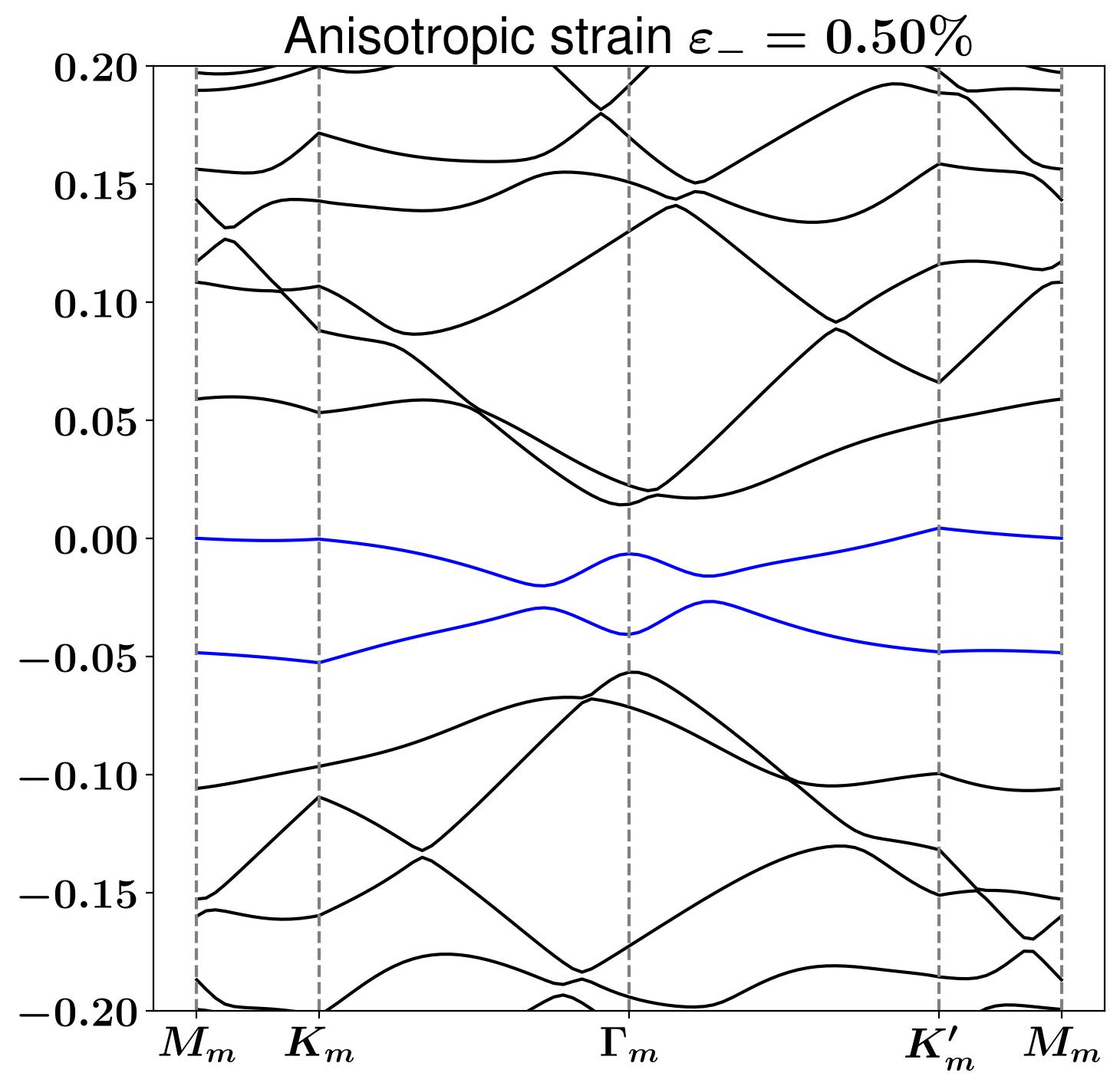}
\caption{Band structure of relaxed TBG with $\theta = 1.05^\circ$ and anisotropic strain. The energy of the bands is in  eV. The flat bands are highlighted in blue.\label{fig:anisotropic}}
\end{figure}

\begin{figure}[h!]
\includegraphics[width=.3\linewidth]{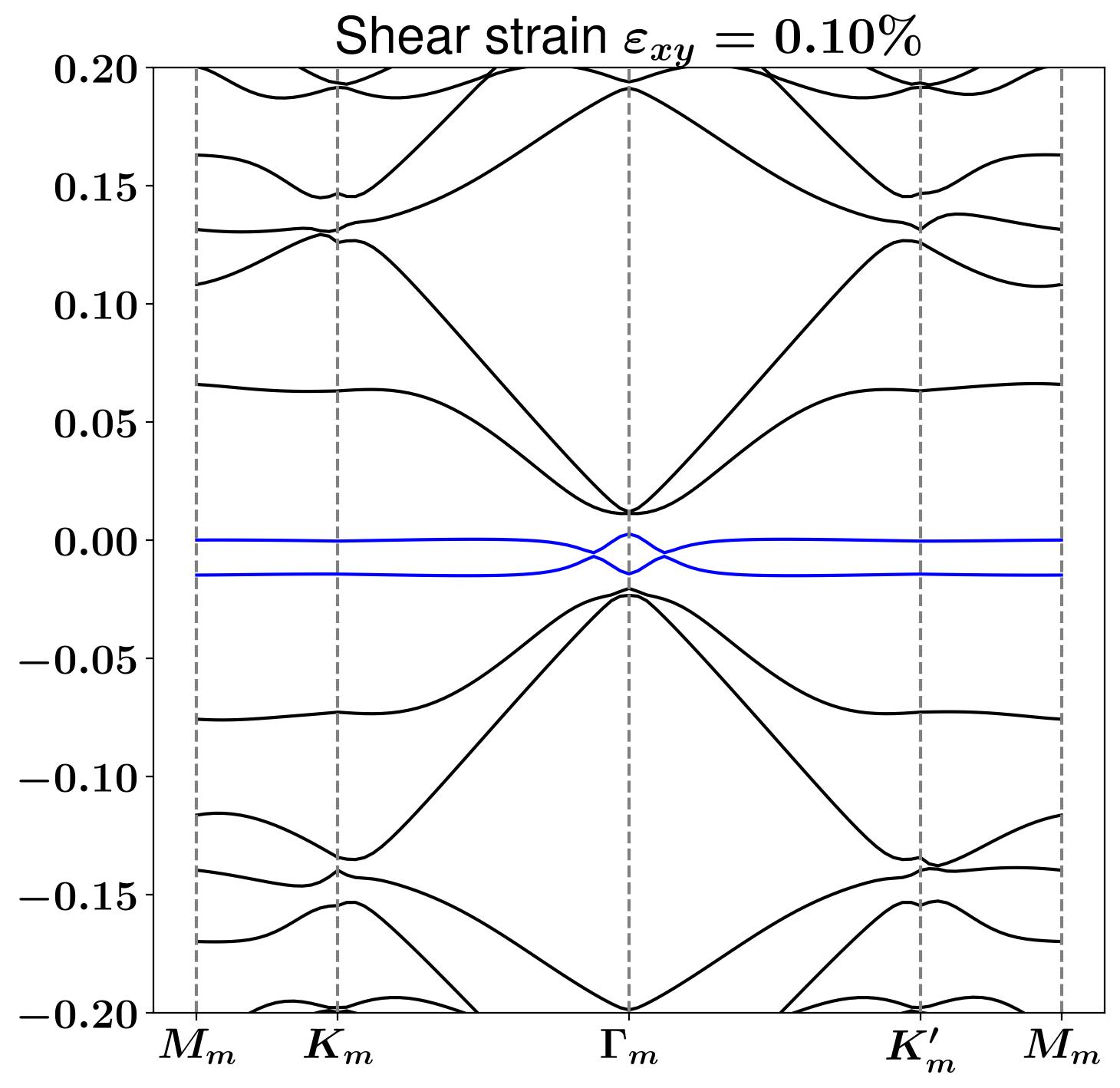}
\includegraphics[width=.3\linewidth]{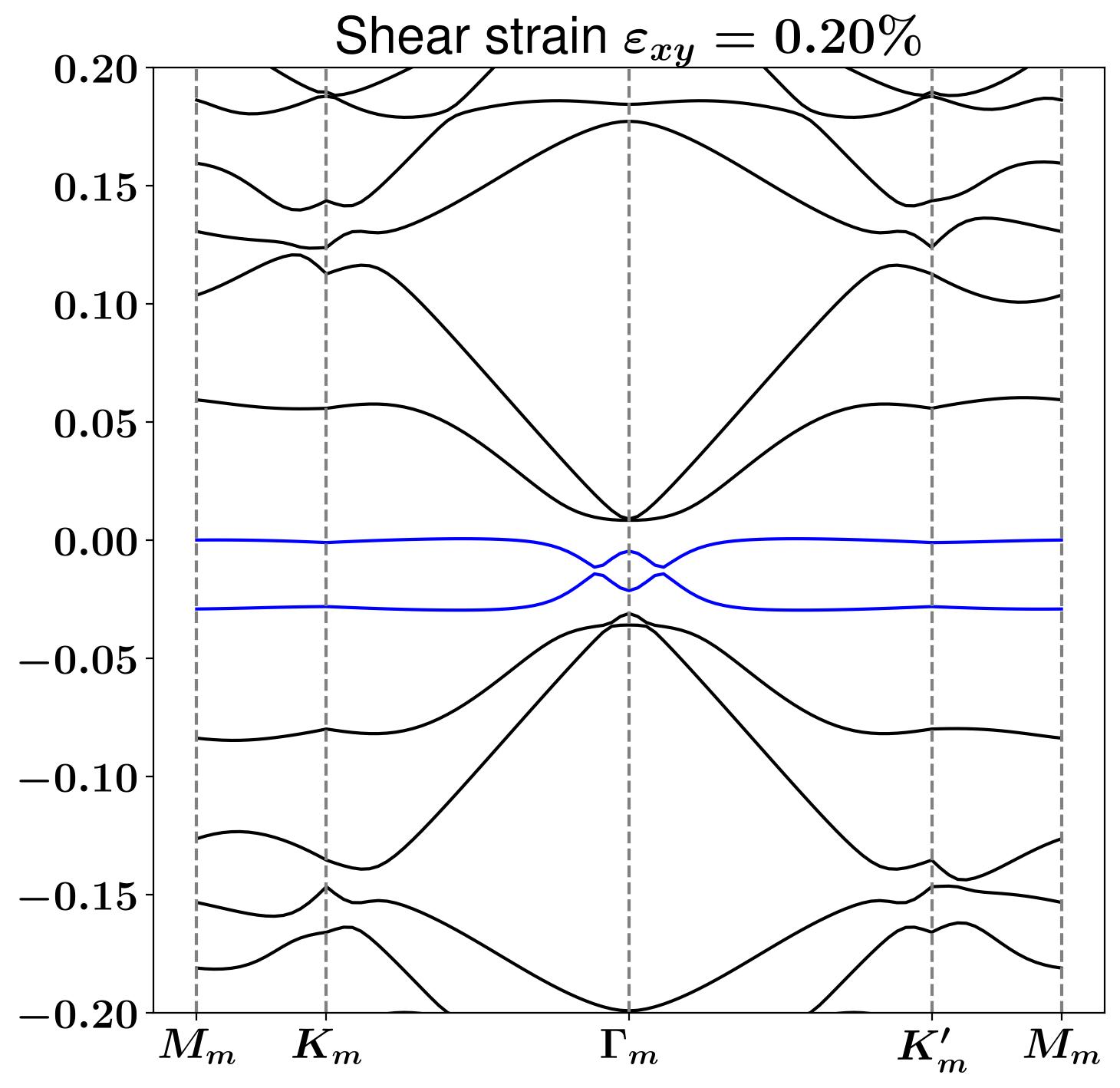}
\includegraphics[width=.3\linewidth]{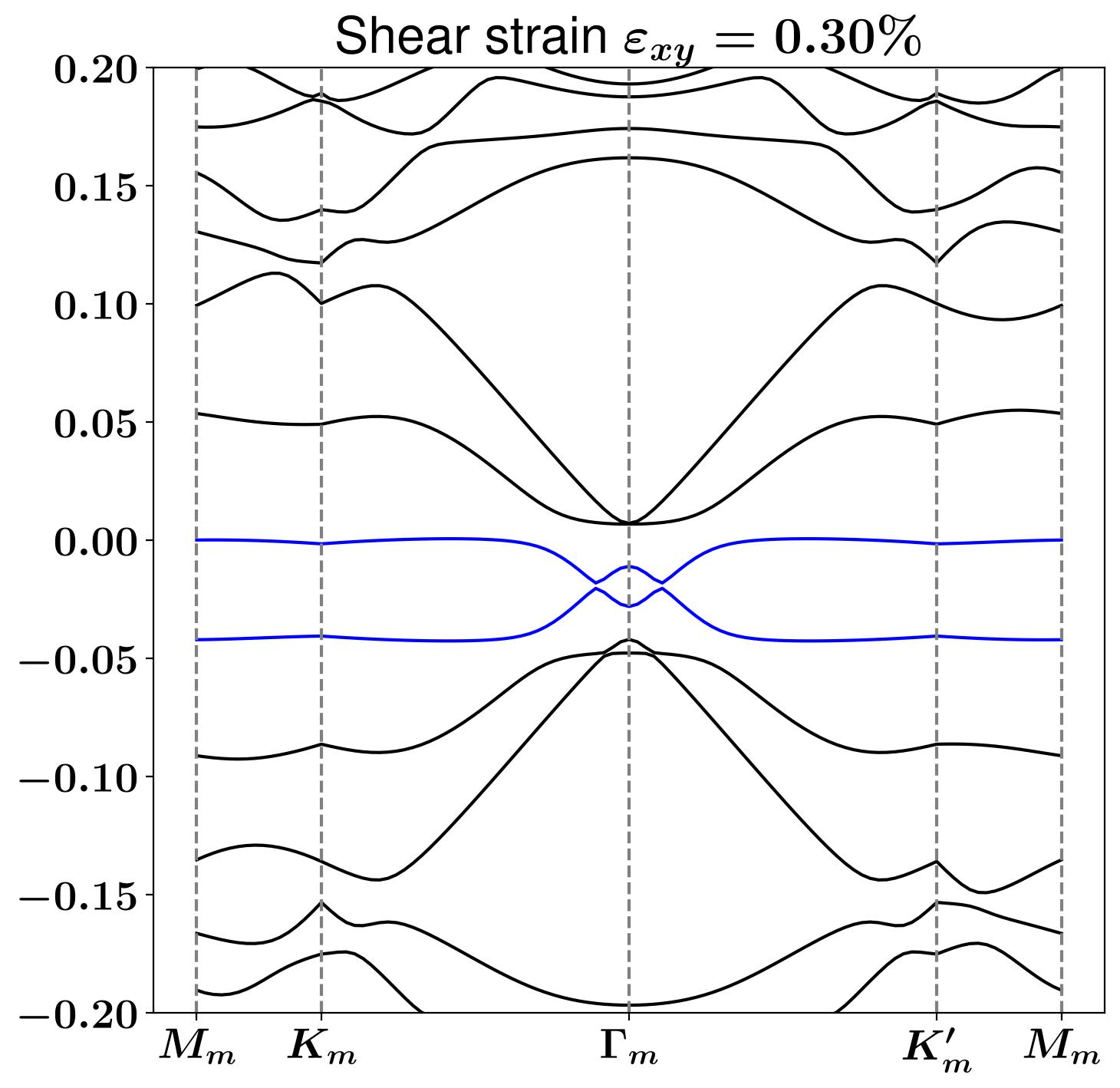}
\includegraphics[width=.3\linewidth]{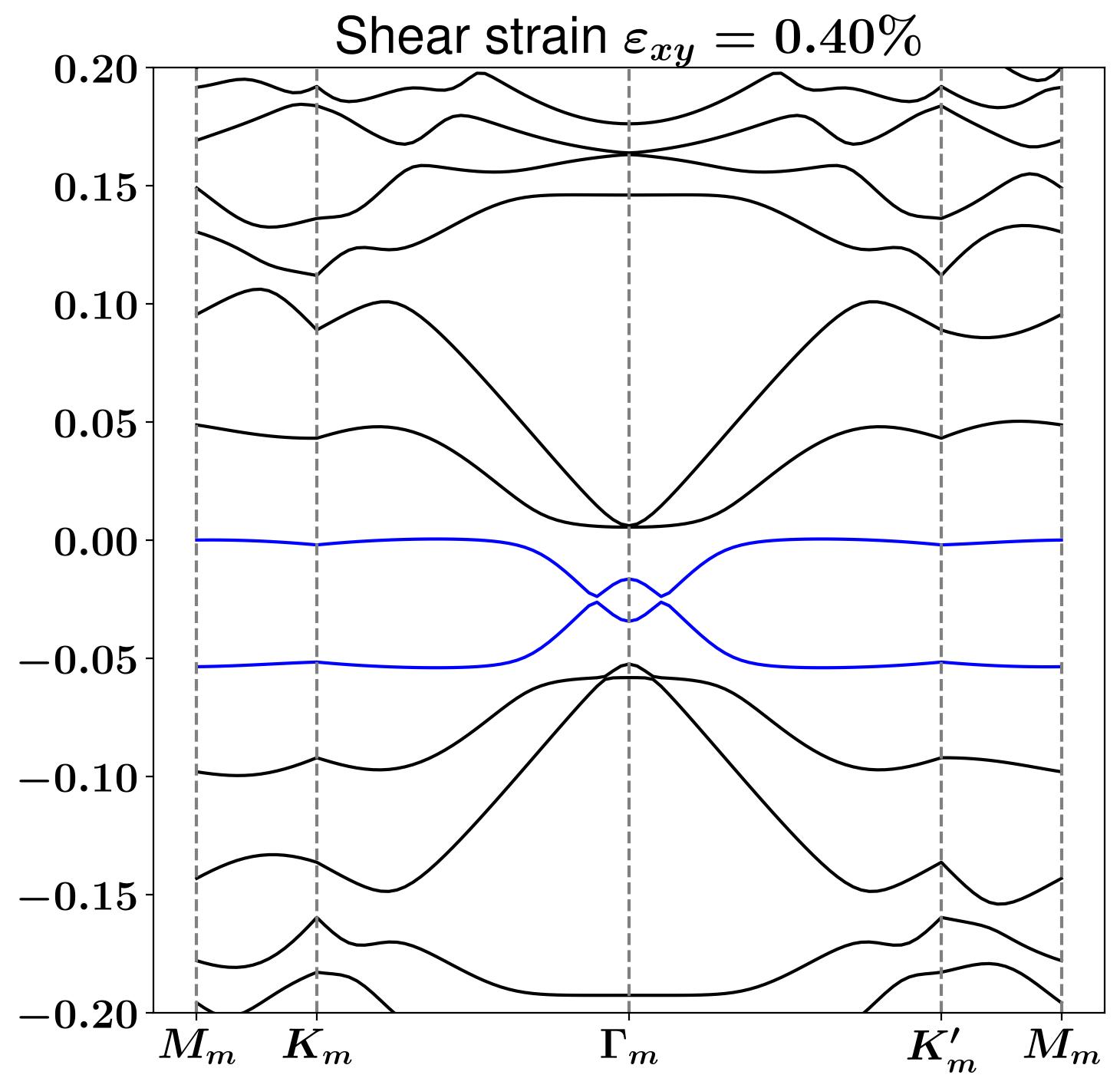}
\includegraphics[width=.3\linewidth]{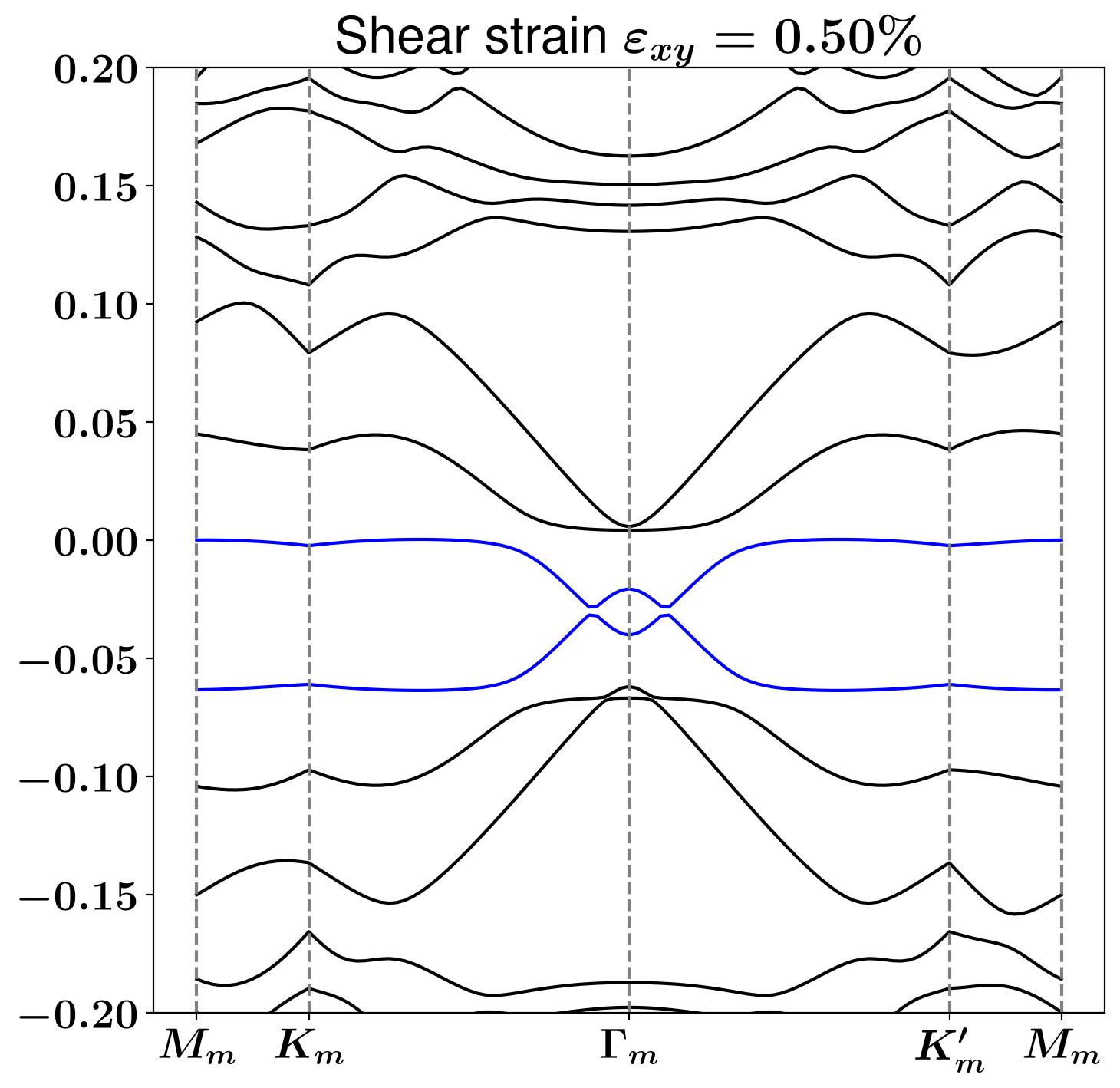}
\caption{Band structure of relaxed TBG with $\theta = 1.05^\circ$ and shear strain. The energy of the bands is in  eV. The flat bands are highlighted in blue.\label{fig:shear}}
\end{figure}

Lastly, we investigate the effect of strain on TBG. We fix $\theta = 1.05^\circ$, and vary $\eps_+$ (isotropic), $\eps_-$ (anisotropic), and $\eps_{xy}$ (shear) strain parameters individually. These parameters are chosen to be in the range of $[0.1 \%, 0.5 \%]$. \cref{fig:isotropic} shows that the isotropic strain has only a weak effect on the flat bands. In comparison, \cref{fig:anisotropic,fig:shear} show that the band structure is more sensitive to anisotropic and shear strain. Even with $0.1\%$ distortion, the flat bands are split to around 20 meV apart.  

We briefly discuss the relation between strain-induced symmetry breaking and band topology. The flat bands in the pure twist case cross at the Dirac points $\vec K_\m$, $\vec K_\m'$ (see \cref{fig:relax_str}). The existence of Dirac cones for Schr\"odinger operators with honeycomb structure was proven by Fefferman and Weinstein
\cite{feffermanHoneycombLatticePotentials2012}. The monolayer Dirac cones are preserved under inversion-symmetric perturbations including uniform strain. For the unstrained TBG Hamiltonian, Becker \textit{et al.} \cite{beckerDiracConesMagic2026} proved that the band crossings at $\vec K_\m$, $\vec K_\m'$ persists away from the Chiral limit.
Such crossings are topologically protected by $C_{2z}\mathcal T$ symmetry ($180^\circ$ rotation along the $z$-axis composed with time-reversal and sublattice-swap) \cite{ahnFailureNielsenNinomiya2019, songAllMagicAngles2019}. In our setting, the symmetry is defined as \cite{Quinn_Kong_Luskin_Watson_2025}
\begin{equation}\label{eq:C2T}
	 \left[C_{2z}\mathcal T\right] \mathfrak f\left(\vec x\right) := 
	 \begin{pmatrix}
	 0 & 1 & 0 & 0 \\ 1 & 0 & 0 & 0 \\ 0 & 0 & 0 & 1 \\ 0& 0& 1& 0 	
	 \end{pmatrix}
	 \overline{ \mathfrak f(- \vec x)}.
\end{equation}
A direct computation from the formulas of \cref{sec:physical} shows that $C_{2z}\mathcal T$ symmetry holds for every uniform layer-antisymmetric strain
$\Eps_1 = -\Eps_2$ of \cref{ex:strain} and for the relaxation displacements $\U_j$ of
\cref{eq:relax_optim}. 
The flat band crossings of \cref{fig:relax_str} cannot be gapped by any perturbation preserving $C_{2z}\mathcal T$, but they can move within $\Gamma_\m^*$. The additional $C_{3z}$ rotational symmetry pins the crossing to $\vec K_\m$, $\vec K_\m'$,
\begin{equation}\label{eq:C3}
	 \left[ C_{3z} \right] \mathfrak f\left(\vec x\right) := \diag\left(1, e^{2\pi i/3}, 1, e^{2\pi i/3} \right) \mathfrak f\left(\rot{-2\pi/3} \vec x\right), 
\end{equation}
which in momentum space satisfies $C_{3z} H(\vec k) C_{3z}^{-1} = H(\rot{2\pi/3}\vec k)$. The fixed
points of $\rot{2\pi/3}$ on $\Gamma_\m^*$ are $\vec\Gamma$, $\vec K_\m$ and $\vec K_\m'$. It can be verified that $C_{3z}$ symmetry is preserved for twist and isotropic strain, but broken for anisotropic or shear strain due to the inclusion of $\eps_-$ and $\eps_{xy}$ \cite{biDesigningFlatBands2019,daiEffectsHeterostrainLattice2021, Nakatsuji_Koshino_2022}. Consequently, the band crossings still happen at the \emph{strained} high-symmetry points in \cref{fig:twist,fig:isotropic} \cite{feffermanWavePacketsHoneycomb2014}. In comparison, the degeneracy vanishes at strained high-symmetry points in \cref{fig:anisotropic,fig:shear}. 

The shifting of band crossing in \cref{fig:anisotropic,fig:shear} is also observed in the work of Becker and Zworski \cite{beckerDiracPointsTwisted2024}, which broke $C_{3z}$ symmetry for chiral TBG using an in-plane magnetic field. The Dirac points travel along curves in the mBZ as the twist angle varies, and bifurcate into quadratic band crossings when they meet. It is natural to explore what is the trajectory of Dirac points in strained TBG Hamiltonian $H^{\mathrm{eff}}$ as we increase the strength of strain, and would the Dirac points also merge in the presence of large strain. This analysis is left for future work.

\section{Conclusion}\label{sec:conclusion}

In this work, we establish the validity of the continuum approximation for single-electron dynamics in magic angle TBG with small uniform strain and structural relaxation. The continuum Schr\"odinger operators are derived via a formal multiscale expansion, where the small asymptotic parameter is proportional to the lattice mismatch from strain, the ratio between interlayer stacking energy and graphene elasticity, and the ratio between interlayer and intralayer electronic tunneling energies. We prove that the tight-binding dynamics of wave packets whose momentum is localized near the monolayer Dirac points can be accurately approximated by the system of Schr\"odinger equations, whose parameters are independent of the small asymptotic parameter. Thus, we are able to rigorously justify the relaxed TBG model, and BM model as its special case where we assume $\U_j = 0$ and keep only the leading order.

This work is a natural extension to our previous derivation of continuum approximation of tight-binding models for rigid TBG \cite{Watson_Kong_MacDonald_Luskin_2023,Quinn_Kong_Luskin_Watson_2025}. We show that mechanical effects break the graphene honeycomb structure, and induce intralayer scalar (pseudo-electric) and vector (pseudo-magnetic) potentials. They also affect the interlayer tunneling through a modified interlayer hopping function. Compared to our previous work, we provide a simplified formal derivation of these continuum models in a real-space Lagrangian coordinate approach. The resulting models are comparable to the existing physics literature \cite{Bistritzer_MacDonald_2011,netoElectronicPropertiesGraphene2009,Vafek_Kang_2023}. We also presented numerical computation of band structures of strained and relaxed TBG, and explored symmetry breaking of these Hamiltonians. 
We plan to build on this work to develop a model including out-of-plane corrugation effects. We expect corrugation to make the band gap between the flat bands and the remote bands larger, in line with earlier calculations which include out-of-plane relaxation \cite{carrPressureDependenceMagic2018,lucignanoCrucialRoleAtomic2019,fangAngleDependentItInitio2019}, as well as experimental observations \cite{xiao2026InteractingEnergyBands}.
Because out-of-plane height variations depend explicitly on local disregistry \cite{zhuMicroscopicTheoryElectronphonon2026}, they can be easily adapted into our current framework.

Beyond TBG, this disregistry-based multiscale framework can also be adapted to compute and rigorously justify the electronic properties of broader classes of relaxed 2D moir\'e heterostructures such as twisted trilayer graphene (TLG) \cite{devakulMagicangleHelicalTrilayer2023, khalafMagicAngleHierarchy2019, zhuModelingMechanicalRelaxation2020,renReviewMoireofmoireSuperlattice2025,davydovTunableAtomicallyEnhanced2025,beardMomentumSpaceAlgorithm2026} and twisted transition metal dichalcogenides (TMD) \cite{wuHubbardModelPhysics2018,wuTopologicalInsulatorsTwisted2019,maoTransferLearningRelaxation2024,devakulMagicTwistedTransition2021}. Finally, continuum models of the type justified here are the standard single-particle input to interacting models of TBG, see e.g. \cite{FaulstichStubbsZhuEtAl2023, 
Kim2026InitioQuantumEmbedding,kong2025interactingtwistedbilayergraphene, kongRelaxationEffectsHartreeFock2026,2019KangVafek,XieMacDonald2020,BultinckKhalafLiuEtAl2020,LiuKhalafLeeEtAl2021,Parker2021,Kwan2021}.
Since strain and relaxation effects modify the flat-band wave functions on which Coulomb interactions are projected, a rigorously justified continuum model that systematically incorporates these effects is a natural starting point for such studies.

\appendix

\section{Detailed derivation of dimensionless models}\label{sec:appendix_nondim}
In this section, we  first present a detailed formal derivation of the non-dimensionalized multi-scale tight-binding model. We will also prove convergence of the multi-scale model to the original tight-binding model.

\subsection{Intralayer terms}
Recall the definition of the tight-binding Hamiltonian \cref{eq:h_11_def}
\begin{equation}
\begin{gathered}
	h_{11}^{\sigma\sigma'}({\vec R}_1, {\vec R}'_1) = h_{\mathrm{intra}}\left({\vec R}_1 + {\vec{\tau}}_1^\sigma  + \vec u_1 \left( \bar{\gamma}_2 \eps ({\vec R}_1+ {\vec{\tau}}_1^\sigma) \right) - {\vec R}'_1 - {\vec{\tau}}_1^{\sigma'} - \vec u_1 \left( \bar{\gamma}_2 \eps ({\vec R}_1'+ {\vec{\tau}}_1^{\sigma'}) \right)\right),\\
	h_{22}^{\sigma\sigma'}({\vec R}_2, {\vec R}'_2) = h_{\mathrm{intra}}\left({\vec R}_2 + {\vec{\tau}}_2^\sigma  + \vec u_2 \left( \bar{\gamma}_1 \eps ({\vec R}_2 + {\vec{\tau}}_2^\sigma) \right) - {\vec R}'_2 - {\vec{\tau}}_2^{\sigma'} - \vec u_2 \left( \bar{\gamma}_1 \eps ({\vec R}_2'+ {\vec{\tau}}_2^{\sigma'}) \right)\right).
\end{gathered}
\end{equation}
For convenience, we denote $\vec R_j + \vec \tau_j^{\sigma} = A_j \vec n_{\sigma}$, where $\vec n_{\sigma} \in \mathbb Z^2 + A^{-1}\vec\tau^\sigma$. We want to expand $h_\mathrm{intra}$ around the original lattice difference $A (\vec n_\sigma - \vec n'_{\sigma'})$. We note that 
\begin{equation}
	A_1 \left(\vec n_\sigma - \vec n_{\sigma'}' \right) = A \left(\vec n_\sigma - \vec n_{\sigma'}' \right) + \frac{1}{2} \Eps A  \left(\vec n_\sigma - \vec n_{\sigma'}' \right) .
\end{equation}
For a fixed pair of sites $\vec n_{\sigma}$ and $\vec n'_{\sigma'}$, we define $\vec \Delta := \vec n_{\sigma} - \vec n_{\sigma'}'$, and $\vec C := \frac{1}{2} (\vec n_{\sigma} + \vec n_{\sigma'}')$. These are the difference and center of \cref{eq:diff_center}, which we write $\vec \Delta$ rather than $\vec D$ throughout this appendix to avoid confusion with the Jacobian $\mathbf D$. The deviation from unstrained and unrelaxed position $A \vec \Delta$ is
\begin{equation}
\begin{split}
		\vec P & : = \frac{1}{2}\Eps A \vec \Delta  + \vec u_1( \bar{\gamma}_2 \eps A_1 \vec n_{\sigma}) - \vec u_1( \bar{\gamma}_2 \eps A_1 \vec n_{\sigma'}') \\
		& = \frac{1}{2}\Eps A \vec \Delta +  \mathbf D \vec u_1( \bar{\gamma}_2 \eps A_1 \vec C) \bar{\gamma}_2 \eps A_1  \vec \Delta  +  \mathcal O(\eps^3 \|\bar{\gamma}_2  A_1 \vec \Delta\|^3),
\end{split}
\end{equation}
where we recall for a vector-valued function $\vec f = (f_1, f_2)$,  $[\mathbf D \vec f(\vec x)]_{ij} = \partial_j  f_i(\vec x)$ is the Jacobian.
 We then can expand for any fixed $\vec \Delta$
\begin{equation}
	\begin{aligned}
	&	h_{11}^{\sigma\sigma'}(A_1\vec n_\sigma, A_1 \vec n_{\sigma'}') \\
	&   = h_{\mathrm{intra}}\left(A \vec \Delta \right)  + \nabla h_{\mathrm{intra}}\left(A \vec \Delta \right)^\top \vec P + \frac{1}{2}  \vec P^\top  \nabla^2 h_{\mathrm{intra}}\left(A \vec \Delta\right)  \vec P +  \mathcal O(  \| \vec P \|^3 ) \\
	&  = h_{\mathrm{intra}}\left( A \vec \Delta \right)  + \eps \nabla h_{\mathrm{intra}}\left(A \vec \Delta \right)^\top \left[ \frac{1}{2} \bar\Eps \strain_1^{-1} + \mathbf D \vec u_1( \bar{\gamma}_2 \eps A_1 \vec C)\bar{\gamma}_2 \right]  A_1 \vec \Delta  + \mathcal O(\eps^2).
	\end{aligned}
\end{equation}
Similarly, the layer 2 component can be expanded by noticing the deviation from original position is
\begin{equation}
	 - \frac{1}{2}\Eps A \vec \Delta +  \mathbf D \vec u_2( \bar{\gamma}_1 \eps A_2 \vec C) \bar{\gamma}_1 \eps A_2  \vec \Delta  +  \mathcal O(\eps^3 \|\bar{\gamma}_1  A_2 \vec \Delta\|^3),
\end{equation}
so that
\begin{equation}
	\begin{aligned}
	&	h_{22}^{\sigma\sigma'}(A_2 \vec n_\sigma, A_2 \vec n_{\sigma'}') \\
	&   = h_{\mathrm{intra}}\left( A \vec \Delta \right)  + \eps \nabla h_{\mathrm{intra}}\left(A \vec \Delta \right)^\top \left[ -\frac{1}{2} \bar\Eps \strain_2^{-1} + \mathbf D \vec u_2( \bar{\gamma}_1 \eps A_2 \vec C)\bar{\gamma}_1 \right]  A_2 \vec \Delta  + \mathcal O(\eps^2).
	\end{aligned}
\end{equation}

\subsection{Interlayer terms}
We can manipulate the interlayer terms \cref{eq:h_inter_def} exactly through the periodicity of disregistry space. Recall that
\begin{equation}
		h_{12}^{\sigma\sigma'}(\vec R_1, \vec R_2) := h_{\mathrm{inter}}\left(\vec R_{1,\sigma} - \vec R_{2,\sigma'}' + \vec u_1(\bar{\gamma}_2 \eps \vec R_{1,\sigma}) - \vec u_2(\bar{\gamma}_1 \eps \vec R_{2,\sigma'}') \right)
\end{equation}
 Using $\gamma_2 = \strain_2 \strain_1^{-1} - I  $, and $\vec u_1(\cdot + \vec R_2) = \vec u_1(\cdot)$, we have that 
 \begin{equation}
	\vec u_1(\gamma_2 \vec R_{1,\sigma}  ) = \vec u_1\left(\strain_2\strain_1^{-1} \vec R_{1,\sigma} - \vec R_{1,\sigma} \right) = \vec u_1\left(- (\vec R_{1,\sigma} - \vec R_{2,\sigma'}') + \vec\tau_2^{\sigma} - \vec \tau_2^{\sigma'} \right).
	\end{equation}
 Similarly, using $\gamma_{1} = I - \strain_1 \strain_2^{-1}$, and $\vec u_2(\cdot + \vec R_1) = \vec u_2(\cdot)$,
\begin{equation}
\begin{split}
		\vec u_2(\gamma_1 \vec R_{2,\sigma'}') &= \vec u_2\left(\vec R_{2,\sigma'}' - \strain_1\strain_2^{-1}\vec R_{2,\sigma'}' \right) 
		 = \vec u_2 \left(\vec R_{2,\sigma'}' - \vec R_{1,\sigma} + \vec\tau_1^{\sigma} - \vec\tau_1^{\sigma'}  \right).
\end{split}
\end{equation}
We can further define 
\begin{equation}
	h_{12, \vec u}^{\sigma\sigma'} (\vec x) :=  h_{\mathrm{inter}}\left(\vec x + \vec u_1\left(- \vec x + \vec\tau_2^{\sigma\sigma'}\right) - \vec u_2\left(-\vec x + \vec\tau_1^{\sigma\sigma'} \right )\right),
\end{equation}
so that we can explicitly separate the slow scale by redefining
\begin{equation}
		h_{12}^{\sigma\sigma'}(\vec R_1, \vec R_2) = h_{12, \vec u}^{\sigma\sigma'} (\vec R_{1,\sigma} - \vec R_{2,\sigma'}).
\end{equation}
Writing $h_{21, \vec u}^{\sigma\sigma'} (\vec x) :=  h_{\mathrm{inter}}\left(\vec x + \vec u_2\left(\vec x - \vec\tau_1^{\sigma\sigma'}\right) - \vec u_1\left(\vec x - \vec\tau_2^{\sigma\sigma'} \right )\right)$ for the same rewriting of the hopping from layer 1 to layer 2, and using that $h_{\mathrm{inter}}$ is real and even, we can verify that
\begin{equation}
	h_{12, \vec u}^{\sigma\sigma'} (\vec x) = \overline{h_{21, \vec u}^{\sigma'\sigma} (-\vec x)}.
\end{equation}
We do not further expand $h_{\mathrm{inter}}$ for accuracy of the expansion because in general the smallness of  $\vec u_1\left(-\vec x + \vec\tau_2^{\sigma\sigma'}\right) - \vec u_2\left(-\vec x + \vec\tau_1^{\sigma\sigma'} \right )$ is not guaranteed for any $\vec x$.

\subsection{Proof of \cref{prop:non_dim}	}

The self-adjointness of both Hamiltonians can be derived directly using that $h_\mathrm{intra}$ and $h_\mathrm{inter}$ are real and even. From the derivation in the previous subsection, the manipulation of interlayer terms are exact, and we only need to bound the intralayer differences defined by
\begin{equation}\label{eq:h_diff}
	\begin{split}
	& \mathcal K_{jj}(\vec R_{j,\sigma}, \vec R_{j,\sigma'}') \\
	& :=h_{\mathrm{intra}}\left(\vec R_{j,\sigma}  + \vec u_j \left( {\gamma}_{P_j}  \vec R_{j,\sigma} \right) - \vec R_{j,\sigma'}' - \vec u_j \left( {\gamma}_{P_j} \vec R_{j,\sigma'}' \right)\right)  - h_{\mathrm{intra}}\left(\strain_j^{-1}(\vec R_{j,\sigma} - \vec R_{j,\sigma'}' )\right) \\
	& \quad - \eps \nabla h_{\mathrm{intra}} \left(\strain_j^{-1}(\vec R_{j,\sigma} - \vec R_{j,\sigma'}' )\right)^\top \vec \omega_{jj} \left(\vec R_{j,\sigma} - \vec R_{j,\sigma'}', \frac{\vec R_{j,\sigma} + \vec R_{j,\sigma'}'}{2}\right ),
		\end{split}
\end{equation}
where 
\begin{equation}
	\vec \omega_{jj}(\vec R, \vec X):= \left[ \frac{(-1)^{j-1}}{2} \bar\Eps \strain_j^{-1} + \mathbf D \vec u_j\left( {\gamma}_{P_j} \vec X\right)\bar{\gamma}_{P_j} \right]  \vec R .
\end{equation}

Fix a site $\vec R_{j,\sigma}$, for each $\vec R_{j,\sigma'}'$, denote 
\begin{equation}
	\vec P :=  \strain_j^{-1} \left(\vec R_{j,\sigma} - \vec R_{j,\sigma'} \right), \quad \vec Q := \left(\vec R_{j,\sigma} - \vec R_{j,\sigma'} \right) + \vec u_j\left(\gamma_{P_j} \vec R_{j,\sigma} \right) - \vec u_j\left(\gamma_{P_j} \vec R_{j,\sigma'}' \right),
\end{equation}
so that $\vec P$ is the difference between atom sites if the layers are unstrained, and $\vec Q$ is the difference  after strain and relaxation. $ \eps \vec \omega_{jj} := \eps \vec \omega_{jj} \left(\vec R_{j,\sigma} - \vec R_{j,\sigma'}', \frac{\vec R_{j,\sigma} + \vec R_{j,\sigma'}'}{2}\right )$ is therefore the linearization of the difference $\vec Q - \vec P$ with an explicit $\eps$ order, and $\|\vec \omega_{jj}(\vec R, \vec X)\| \leq C \|\vec R\|$.

For every $\vec P = \vec 0$, we also have $\vec Q = \vec 0 $, so that their difference vanishes. For every $\vec P \neq 0$, \cref{eq:h_diff} is bounded by 
\begin{equation} \label{eq:h_diff_expand}
	\begin{split}
		\left| \mathcal K_{jj}(\vec R_{j,\sigma}, \vec R_{j,\sigma'}')  \right| \leq & \left| h_{\mathrm{intra}}\left( \vec Q \right)  - h_{\mathrm{intra}}\left( \vec P \right) - \nabla h_{\mathrm{intra}}(\vec P)^\top (\vec Q - \vec P)\right| \\
		&  + \left|  \nabla h_{\mathrm{intra}}(\vec P)^\top (\vec Q - \vec P ) -  \eps \nabla h_{\mathrm{intra}}(\vec P)^\top \vec\omega_{jj}   \right| \\		:=  & D_1 + D_2 .
	\end{split}
\end{equation}
We first show that $\|\vec Q - \vec P \|$  has the same order as $\eps \left\| \vec R_{j,\sigma} - \vec R_{j,\sigma'} \right\|$ by
\begin{equation}
	\begin{split}
		 \|\vec Q - \vec P \|  &=  \left\|\frac{(-1)^{j-1}}{2}\Eps \strain_j^{-1} \left( \vec R_{j,\sigma} - \vec R_{j,\sigma'} \right) + \vec u_j \left(\gamma_{P_j} \vec R_{j,\sigma} \right) - \vec u_j\left(\gamma_{P_j}\vec R_{j,\sigma'} \right)\right\| \\
		 & \leq \frac{1}{2} \| \Eps \| \| \strain_j^{-1} \| \left\| \vec R_{j,\sigma} - \vec R_{j,\sigma'} \right\| + \| \mathbf D \vec u_j \|  \| \gamma_{P_j} \|  \left\| \vec R_{j,\sigma} - \vec R_{j,\sigma'} \right\| \\
		 & \leq C\eps \left\| \vec R_{j,\sigma} - \vec R_{j,\sigma'} \right\|,
	\end{split}
\end{equation}
where we used the Jacobian $\mathbf D \vec u_j$ is uniformly bounded following \cref{as:displacement}. 

We then show that the linearization is third-order accurate. Denote $\vec \Delta = \vec R_{j,\sigma} - \vec R_{j,\sigma'} $ and $\vec C = \frac{ \vec R_{j,\sigma} + \vec R_{j,\sigma'}}{2}$, we have 
\begin{equation}
	\begin{split}
		\left \|\vec Q - \vec P - \eps \vec\omega_{jj} \right\| &= \left\| \vec u_j \left(\gamma_{P_j} \vec R_{j,\sigma} \right) - \vec u_j\left(\gamma_{P_j}\vec R_{j,\sigma'} \right) -  \mathbf D \vec u_j\left( {\gamma}_{P_j} \vec C\right){\gamma}_{P_j}\vec \Delta \right\|
	\end{split}
\end{equation}
The Taylor expansion around the midpoint is
\begin{equation}
	\vec u_j\left(\gamma_{P_j} (\vec C \pm \frac{1}{2} \vec \Delta)\right) = \vec u_j\left( \gamma_{P_j}\vec C \right) \pm \frac{1}{2} \mathbf D \vec u_j \left( {\gamma}_{P_j} \vec C\right){\gamma}_{P_j}\vec \Delta + \frac{1}{8} \mathbf D^2 \vec u_j \left( {\gamma}_{P_j} \vec C\right)\left[{\gamma}_{P_j}\vec \Delta, {\gamma}_{P_j}\vec \Delta \right] + R_3^\pm({\gamma}_{P_j}\vec \Delta),
\end{equation}
with integral form of the remainder
\begin{equation}
	R_3^{\pm}({\gamma}_{P_j}\vec \Delta) := \sum_{|\vec\alpha| = 3} \frac{3}{\vec\alpha !} \left[\int_0^1 (1-t)^2  \partial^{\vec\alpha} \vec u_j\left( {\gamma}_{P_j} (\vec C \pm \frac{1}{2}t \vec \Delta)\right) \dee t\right] \left( \pm \frac{1}{2} \gamma_{P_j} \vec \Delta\right)^{\vec \alpha}.
\end{equation}
Following \cref{as:displacement} on the boundedness of $\partial^{\vec \alpha} \vec u_j$, we conclude that \begin{equation}
	\left\| \vec u_j \left(\gamma_{P_j} \vec R_{j,\sigma} \right) - \vec u_j\left(\gamma_{P_j}\vec R_{j,\sigma'} \right) -  \mathbf D \vec u_j\left( {\gamma}_{P_j} \vec C\right){\gamma}_{P_j}\vec \Delta \right\|= \left\| R_3^+({\gamma}_{P_j}\vec \Delta) - R_3^-({\gamma}_{P_j}\vec \Delta) \right\| \leq C \eps^3 \|\vec \Delta \|^3
\end{equation}

The first term of \cref{eq:h_diff_expand} can be bounded by the Taylor's remainder theorem
\begin{equation}
	D_1 \leq \left|\sum_{|\vec\alpha| = 2} \frac{2}{\vec\alpha!} \left[\int_0^1 (1-t) \partial^{\vec\alpha} h_{\mathrm{intra}}(\vec P + t(\vec Q - \vec P)) \dee t\right] (\vec Q - \vec P)^{\vec \alpha} \right| \leq C\eps^2 \|\vec \Delta\|^2 e^{-\beta_2' \|\vec \Delta\|},
\end{equation}
here $\beta_2' := \beta_2/2$ which satisfies $\beta_2'\|\vec \Delta\| \leq \min(\beta_2 \|\vec P\|, \beta_2 \|\vec Q\|)$ (the ratio between the norms of $\|\vec \Delta\|, \|\vec P\|, \|\vec Q \|$ is $1 + \mathcal O(\eps)$), and $\beta_2$ is the original decay of second derivatives of $h_{\mathrm{intra}}$ in \cref{as:decay}. 

The second term of \cref{eq:h_diff_expand} is bounded by
\begin{equation}
	D_2 \leq \| \nabla h_{\mathrm{intra}}(\vec P) \| \left \|\vec Q - \vec P - \eps \vec\omega_{jj} \right\|  \leq C \eps^3 \|\vec \Delta\|^3 e^{-\beta_1' \|\vec \Delta\|},
\end{equation}
with $\beta_1' :=\beta_1 / 2$.

Combining these estimate, we have that
\begin{equation}
\begin{split}
		\| \mathcal K_{jj} \|_{\ell^\infty \to \ell^\infty} = \sup_{\vec R_{j,\sigma}} \sum_{\vec R_{j,\sigma'}'} \left| \mathcal K_{jj}(\vec R_{j,\sigma}, \vec R_{j,\sigma'}')  \right| \leq C\eps^2,\\
		 \| \mathcal K_{jj} \|_{\ell^1 \to \ell^1} = \sup_{\vec R'_{j,\sigma'}} \sum_{\vec R_{j,\sigma}} \left| \mathcal K_{jj}(\vec R_{j,\sigma}, \vec R_{j,\sigma'}')  \right| \leq C\eps^2,
\end{split}
\end{equation}
so by Riesz-Thorin interpolation theorem
\begin{equation}
	\begin{split}
		 \left\| \mathcal K_{jj} \right\|_{\mathcal H \to \mathcal H} \leq \| \mathcal K_{jj} \|_{\ell^\infty \to \ell^\infty}^{\frac{1}{2}} \| \mathcal K_{jj} \|_{\ell^1 \to \ell^1} ^{\frac{1}{2}}  \leq C \eps^2   
	\end{split}
\end{equation}
which completes the proof.

\section{Proof of main theorems}\label{sec:appendix_proof}

We first state some important lemmas. Notice that our object of interest, the corrector $\zeta$, satisfies the following IVP 
	\begin{equation}\label{eq:corrector_IVP}
	i \partial_t \zeta = H \zeta + \rho, \quad \zeta(0) = 0,
\end{equation}
with $H$ defined as in \cref{eq:H_nondim_ms}. This is a forced Schr\"odinger equation, and the norm of the solution can be bounded by the following lemma.
\begin{lemma}\label{lem:residual}
Suppose $H$ is self-adjoint, and $\zeta$  satisfies the IVP \cref{eq:corrector_IVP}, and there exists $t_0 > 0$ such that $\rho \in \mathcal H$ for all $0 \leq t \leq t_0$, then 
\begin{equation}
	\| \zeta(t) \|_{\mathcal H} \leq \int_0^t \| \rho(s) \|_{\mathcal H} \dee s.
\end{equation}
\end{lemma}
\begin{proof}
	This is a general result for self-adjoint operators. See \cite[Lemma A.1]{Quinn_Kong_Luskin_Watson_2025}.
\end{proof}

It suffices to control the norm of the residual $\rho$, which satisfies
\begin{equation}
	\rho(t) = -(i\partial_t - H) \phi, \quad \phi_{j,\vec n_\sigma}(t) := \eps f_{j,\sigma}(\vec X, T) \bigg|_{\substack{\vec X = \eps \vec R_{j,\sigma} \\ T = \eps t}}  e^{i(\vec K_j \cdot  \vec R_{j,\sigma} - \mu_\mathrm{F} t)}
	\end{equation}
for $f$ following the dynamics described in \cref{thm:leading_order}.

The aim is to control the $\mathcal H$ norm of $\rho$ using Sobolev norms of the envelope $f(\cdot, T)$.  We first state the following lemma that bounds  Sobolev norms of $f(\cdot, T)$ by the initial data $f_0$.
\begin{lemma} \label{lem:sobolev_norms}For the first-order operator $\mathsf H^0$ defined in \cref{eq:H_0}, let $f^0$ solve
	\begin{equation}
	i\partial_T f^0(\vec X, T) = \mathsf H^0(\vec X) f^0(\vec X, T), \quad f^0(\vec X,0) = f_0(\vec X).
\end{equation}
For any $0 \leq N \leq 4$, there exists constant $C>0$ such that
\begin{equation}
	\left\| f^0(\cdot, T) \right\|_{H^N} \leq C \left\| f_0 \right\|_{H^N}
\end{equation}
uniformly in $T \geq 0$.
\end{lemma}
\begin{proof}
	See \cite[Lemma A.2]{Quinn_Kong_Luskin_Watson_2025}. The estimates come from the elliptic regularity of $\mathsf H^0$. For any $0 \leq N \leq 4$, there exists $\mu, C_1, C_2 > 0$ such that
	\begin{equation}\label{eq:elliptic_regularity}
		C_1 \| f \|_{H^N(\mathbb R^2)} \leq \left \|  \left( (\mathsf H^0)^2 + \mu \right)^{N/2} f\right\| \leq C_2 \| f \|_{H^N(\mathbb R^2)}.
	\end{equation}
	The restriction $N \leq 4$ reflects the regularity of the coefficients of $\mathsf H^0$. By \cref{as:displacement} the intralayer potentials $\mathsf S_{jj}$ have three bounded derivatives, which is what \cref{eq:elliptic_regularity} requires for $N = 4$.
\end{proof}

Our proof depends heavily on the following sampling lemma on $\eps$-scaled lattices.
\begin{lemma}\label{lem:sampling}
Let $\mathcal R := A \mathbb Z^2$ be a two-dimensional lattice. For any $\eps > 0$ and $f \in H^s(\mathbb R^2)$ with $s > 1$, we can bound the $\ell^2$ norm of $f$ restricted to $\mathcal R$ by
\begin{equation}
	\left(\sum_{\vec R \in \mathcal R} \left| \eps f(\eps \vec R) \right|^2 \right)^{1/2} \leq C \left( \left \|f\right \|_{L^2(\mathbb R^2)} + \eps^s \left \| f \right \|_{H^s(\mathbb R^2)} \right),
\end{equation}
where $C$ is a constant that only depends on $s$ and $\mathcal R$.
\end{lemma}
\begin{proof}
Let $g(\vec x) := \eps f(\eps \vec x)$, we first recall the the Bloch transform and Fourier transform of $g$:
\begin{equation}
	\tilde g(\vec q) := \sum_{\vec R \in \mathcal R} e^{-i \vec q \cdot \vec R} g(\vec R), \quad \hat g(\vec k) = \int_{\mathbb R^2} e^{-i\vec k \cdot \vec x} g(\vec x) \dee \vec x, \quad \vec q \in \Gamma^*, \, \vec k \in \mathbb R^2.
\end{equation}
From Poisson summation formula, these transforms can be related by
\begin{equation}
	\tilde g(\vec q) = \frac{1}{|\Gamma|} \sum_{\vec G \in \mathcal R^*} \hat g (\vec q + \vec G).
\end{equation}
In this proof we take $\Gamma^*$ to be the Wigner--Seitz cell of $\mathcal R^*$ (the first Brillouin zone), so that $\|\vec k\| \leq \|\vec k + \vec G\|$ for all $\vec k \in \Gamma^*$ and $\vec G \in \mathcal R^*$.
And from Parseval's identity,
\begin{equation}
\begin{split}
	\sum_{\vec R \in \mathcal R} \left| g (\vec R)\right|^2  &=  \frac{1}{|\Gamma^*|}\| \tilde g  \|_{L^2(\Gamma^*)}^2 = \frac{1}{(2\pi)^2|\Gamma|}\int_{\Gamma^*} \left| \sum_{\vec G \in \mathcal R^*} \hat g(\vec k + \vec G) \right|^2 \dee \vec k \\
	& \leq \frac{1}{2\pi^2|\Gamma|} \int_{\Gamma^*} \left | \hat g(\vec k) \right|^2 \dee \vec k + \frac{1}{2\pi^2|\Gamma|} \int_{\Gamma^*} \left| \sum_{\vec G \in \mathcal R^* \setminus \{ \vec 0 \}} \hat g(\vec k + \vec G) \right|^2 \dee \vec k.
\end{split}
\end{equation}
The zero mode gives 
\begin{equation}
	\int_{\Gamma^*} \left | \hat g(\vec k) \right|^2 \dee \vec k \leq (2\pi)^2 \left \| g\right\|_{L^2(\mathbb R^2)}^{2} = (2\pi)^2  \left\| f \right\|_{L^2(\mathbb R^2)}^{2},
\end{equation}
We also have $\hat g(\vec k) = \frac{1}{\eps} \hat f \left( \frac{\vec k}{\eps} \right)$. After a change of variables $\vec k' = \vec k / \eps, \vec G' := \vec G / \eps$, the non-zero modes can be bounded by Cauchy-Schwarz
\begin{equation}
	\left| \sum_{\vec G \in \mathcal R^* \setminus \{ \vec 0 \}} \frac{1}{\eps} \hat f \left( \frac{\vec k + \vec G}{\eps} \right) \right|^2  \leq \eps^{-2} \sum_{\vec G' \in \eps^{-1}\mathcal R^* \setminus \{ \vec 0 \}} \langle \vec k' + \vec G' \rangle^{-2s} \sum_{\vec G' \in \eps^{-1} \mathcal R^* \setminus \{ \vec 0 \}} \langle \vec k' + \vec G' \rangle^{2s}\left| \hat f \left( \vec k' + \vec G' \right) \right|^2.
\end{equation}
By the choice of $\Gamma^*$ as the Wigner--Seitz cell, $\|\vec k'\| \leq \|\vec k' + \vec G'\|$, so that for every $\vec k' \in \eps^{-1}\Gamma^*$, $\| \vec k' + \vec G' \| \geq \frac{1}{2} \| \vec G' \|,$
$\vec G' \in \eps^{-1}\mathcal R^*$. We therefore have the uniform bound
\begin{equation}
	\sup_{\vec k' \in \eps^{-1}\Gamma^*} \sum_{\vec G' \in \eps^{-1}\mathcal R^* \setminus \{ \vec 0 \}} \langle \vec k' + \vec G' \rangle^{-2s} \leq 2^{2s} \sum_{\vec G' \in \eps^{-1}\mathcal R^* \setminus \{0 \}}\| \vec G' \|^{-2s} = 2^{2s}\eps^{2s} \sum_{\vec G \in \mathcal R^* \setminus \{0 \}}\| \vec G \|^{-2s} \leq  C_{s,\mathcal R} \eps^{2s}.
\end{equation}
Here $s>1$ ensures the geometric sum converges.  
Substituting back and combining summation and integration, we have
\begin{equation}
	\int_{\Gamma^*} \left| \sum_{\vec G \in \mathcal R^* \setminus \{ \vec 0 \}} \hat g(\vec k + \vec G) \right|^2 \dee \vec k \leq C_{s,\mathcal R} \eps^{2s} \int_{\mathbb R^2} \langle \vec k' \rangle^{2s}\left| \hat f \left( \vec k'  \right) \right|^2 \dee \vec k' = C_{s,\mathcal R} \eps^{2s} \|f \|_{H^s(\mathbb R^2)}^2,
\end{equation}
and summing over the zero mode gives the desired result.
\end{proof}

\subsection{Proof of \cref{thm:leading_order}}\label{sec:proof_leading_order}
We have that
\begin{equation}
\begin{split}
		i\partial_t \phi_{j, \vec n_\sigma} & = \left(  \mu_\mathrm{F}  + \eps i\partial_T \right)  \eps f_{j,\sigma}(\vec X, T) \bigg|_{\substack{\vec X = \eps \vec R_{j,\sigma}\\ T = \eps t}}  e^{i(\vec K_j \cdot  \vec R_{j,\sigma} - \mu_\mathrm{F} t)} \\
		& = \eps  e^{i(\vec K_j \cdot  \vec R_{j,\sigma} - \mu_\mathrm{F} t)} \left[ \left(\mu_\mathrm{F} + \eps \mathsf H^0\right) f \right]_{j,\sigma}(\eps \vec R_{j,\sigma}, \eps t) ,
\end{split}
\end{equation}
where we recall for any $\chi = (\chi_\A, \chi_\B)^\top \in \mathbb C^2$, the eigenvalue condition of single layer graphene gives
\begin{equation}
	\mu_\mathrm{F}  e^{i(\vec K_j \cdot  \vec R_{j,\sigma} - \mu_\mathrm{F} t)} \chi_{\sigma} = \sum_{\vec R_j', \sigma'}h_{jj} \left(\vec R_{j,\sigma} - \vec R_{j,\sigma'}'\right)  e^{i(\vec K_j \cdot  \vec R_{j,\sigma'}' - \mu_\mathrm{F} t)}  \chi_{\sigma'} .
\end{equation}
From \cref{eq:H_nondim_ms}, (we will focus on layer 1 for now, layer 2 components can be derived similarly)
\begin{equation}
\begin{split}
		& \left( H_{\mathrm{TB,ms}} \phi \right)_{\vec R_{1},\sigma} \\
		& = \eps \sum_{\vec R_1'\in\mathcal R_1, \sigma'} h_{11} \left(\vec R_{1,\sigma} - \vec R_{1,\sigma'}'\right)  f_{1,\sigma'}(\eps \vec R_{1,\sigma'}', \eps t) e^{i(\vec K_1 \cdot  \vec R_{1,\sigma'}' - \mu_\mathrm{F} t)} \\
		& \qquad + \eps^2 \sum_{\vec R_1'\in\mathcal R_1 ,\sigma'} g^1_{11} \left(\vec R_{1,\sigma} - \vec R_{1,\sigma'}',  \frac{\eps}{2}(\vec R_{1,\sigma} + \vec R'_{1,\sigma'}) \right) f_{1,\sigma'}(\eps \vec R_{1,\sigma'}', \eps t) e^{i(\vec K_1 \cdot  \vec R_{1,\sigma'}' - \mu_\mathrm{F} t)}  \\
		& \qquad + \eps^2 \sum_{\vec R_2'\in\mathcal R_2 ,\sigma'}  h_{12}^{\sigma\sigma'} \left( \strain_1^{-1} \vec R_{1,\sigma} - \strain_2^{-1} \vec R_{2,\sigma'}', \frac{\eps}{2}(\vec R_{1,\sigma} + \vec R'_{2,\sigma'}) \right) f_{2,\sigma'}(\eps \vec R_{2,\sigma'}', \eps t) e^{i(\vec K_2 \cdot  \vec R_{2,\sigma'}' - \mu_\mathrm{F} t)}.
\end{split}
\end{equation} 
Following the multi-scale derivation, we can express the residual $\rho$ as
\begin{equation}
	\rho_{\vec R_{1,\sigma}}(t) = - [(i\partial_t - H_\mathrm{TB,ms}) \phi]_{\vec R_{1,\sigma}}(t) = - e^{-i\mu_\mathrm{F} t} \left(\varrho_{\vec R_{1,\sigma}}^{I}(t) +  \varrho_{\vec R_{1,\sigma}}^{II}(t) + \varrho_{\vec R_{1,\sigma}}^{III}(t)\right)
\end{equation}
with 
\begin{equation}\label{eq:rho_1}
\begin{split}
	\varrho_{\vec R_{1,\sigma}}^{I}(t) & :=  \eps \sum_{\vec R_1' ,\sigma'}h_{11} \left(\vec R_{1,\sigma} - \vec R_{1,\sigma'}' \right)e^{i \vec K_1 \cdot  \vec R_{1,\sigma'}'}.  \\
	& \qquad \times \left[ f_{1,\sigma'}(\eps \vec R_{1,\sigma} , \eps t)  -   \eps  \left(\vec R_{1,\sigma} - \vec R_{1,\sigma'}' \right)^\top \nabla f_{1,\sigma'}(\eps \vec R_{1,\sigma} , \eps t)- f_{1,\sigma'}(\eps \vec R_{1,\sigma'}', \eps t) \right],
\end{split}
\end{equation}
\begin{equation} \label{eq:rho_2}
\begin{split}
	 \varrho_{\vec R_{1,\sigma}}^{II}(t) & := \eps^2 \sum_{\vec R_1', \sigma'} e^{i\vec K_1 \cdot \vec R_{1,\sigma'}'} \bigg[ g^1_{11} \left(\vec R_{1,\sigma} - \vec R_{1,\sigma'}',  \eps \vec R_{1,\sigma}\right)  f_{1,\sigma'}(\eps \vec R_{1,\sigma}, \eps t)  \\
	&  \qquad - g^1_{11} \left(\vec R_{1,\sigma} - \vec R_{1,\sigma'}',  \frac{\eps}{2}(\vec R_{1,\sigma} + \vec R'_{1,\sigma'}) \right) f_{1,\sigma'}(\eps \vec R_{1,\sigma'}', \eps t) \bigg]
\end{split}
 \end{equation}
 \begin{equation}\label{eq:rho_3}
 \begin{split}
 	 \varrho_{\vec R_{1,\sigma}}^{III}(t) & :=\eps^2 \sum_{\vec R_2', \sigma'} e^{i \vec K_2 \cdot \vec R_{2,\sigma'}'}  \bigg[h_{12}^{\sigma\sigma'} \left( \strain_1^{-1} \vec R_{1,\sigma} - \strain_2^{-1} \vec R_{2,\sigma'}', \eps \vec R_{1,\sigma} \right) f_{2,\sigma'}(\eps \vec R_{1,\sigma}, \eps t)  \\
 	 & \qquad - h_{12}^{\sigma\sigma'} \left( \strain_1^{-1} \vec R_{1,\sigma} - \strain_2^{-1} \vec R_{2,\sigma'}', \frac{\eps}{2} (\vec R_{1,\sigma} + \vec R'_{2,\sigma'}) \right) f_{2,\sigma'}(\eps \vec R_{2,\sigma'}', \eps t)   \bigg].
 \end{split}
\end{equation}

\subsubsection{Residual estimate of Dirac operator}\label{sec:proof_dirac}
For simplicity of notation we bound the estimates without sublattice indices. This is valid since the sublattice shift introduces constant shifts, and Sobolev norms are invariant under this shift. Summing the four $(\sigma,\sigma')$ contributions by the triangle inequality only changes $C$, so we suppress sublattice indices. We then invoke \cref{as:envelope} to uniformly bound the norm of $f_{j,\sigma}$.
\begin{equation}
	\varrho^I_{\vec R_1}(t) =  \eps \sum_{\vec D \in \mathcal R_1 } h_{11} \left(\vec D \right)e^{i \vec K_1\cdot (\vec R_1 -\vec D)} \left[ f_{1}(\eps \vec R_1 , \eps t)  -   \eps  \vec D^\top \nabla f_{1}(\eps \vec R_1 , \eps t)- f_{1}(\eps (\vec R_1 - \vec D), \eps t) \right].
\end{equation}
From the integral form of the Taylor's remainder theorem
\begin{equation}
	\varrho^I_{\vec R_1}(t)  = \eps^3 \sum_{\vec D \in \mathcal R_1 }h_{11} \left(\vec D \right)e^{i \vec K_1\cdot (\vec R_1 -\vec D)} \left[ \int_0^1  (1-s) \vec D^\top \nabla^2 f_1(\eps (\vec R_1 - s\vec D)) \vec D \dee s\right]
\end{equation}
 Using Minkowski's inequality, we have
\begin{equation}
	\| \varrho^I(t) \|_{\ell^2}  \leq \eps^2 \sum_{\vec D} \left| h_{11}(\vec D) \right| \| \vec D \|^2 \int_0^1  (1-s) \left[  \sum_{\vec R_1} \left \| \eps \nabla^2 f_1(\eps (\vec R_1 - s\vec D), \eps t) \right \|^2 \right]^{1/2}  \dee s.
\end{equation}
Since $h_{11}$ decays exponentially, $\sum_{\vec D} \left| h_{11}(\vec D) \right| \| \vec D \|^2 = C_{h,2} < \infty$. We then use \cref{lem:sampling} to bound
\begin{equation}
	 \| \varrho^I(t) \|_{\ell^2}  \leq C \eps^2 \|f_1(\cdot, \eps t)\|_{H^{2}} + C \eps^{3+\delta} \|f_1(\cdot, \eps t)\|_{H^{3+\delta}}.
\end{equation}
Throughout the proof, we will assume $0 < \delta < \frac{1}{2}$.

\subsubsection{Residual estimate of intralayer potential}\label{sec:proof_intra}
For the intralayer potential terms, we can add and subtract 
\begin{equation}
\begin{split}
	 \varrho_{\vec R_{1}}^{II}(t) & = \eps^2 \sum_{\vec D \in \mathcal R_1} e^{i\vec K_1 \cdot (\vec R_1 - \vec D)} \left[ g^1_{11} \left(\vec D,  \eps \vec R_{1}\right) - g_{11}^1\left(\vec D, \eps(\vec R_1 - \frac{1}{2}\vec D) \right) \right]  f_{1}(\eps \vec R_{1}, \eps t)  \\
	&  \quad + \eps^2 \sum_{\vec D \in \mathcal R_1} e^{i\vec K_1 \cdot (\vec R_1 - \vec D)} g^1_{11} \left(\vec D,  \eps(\vec R_1 - \frac{1}{2}\vec D) \right) \left[f_{1}(\eps \vec R_{1}, \eps t) -  f_{1,\sigma'}(\eps (\vec R_{1} - \vec D), \eps t) \right].
\end{split}
 \end{equation}
We write the differences as
 \begin{equation}
 	g^1_{11} \left(\vec D,  \eps \vec R_{1}\right) - g_{11}^1\left(\vec D, \eps(\vec R_1 - \frac{1}{2}\vec D) \right) =  \frac{1}{2} \int_0^1 \nabla_{\vec X}^\top g_{11}^1 \left (\vec D, \eps \left(\vec R_1 - \frac{s}{2}\vec D\right) \right) \eps \vec D \dee s,
 \end{equation}
 \begin{equation}
 	f_{1}(\eps \vec R_{1}, \eps t) -  f_{1}(\eps (\vec R_{1} - \vec D), \eps t)  =  \int_0^1 \nabla_{\vec X}^\top f_1 \left ( \eps \left(\vec R_1 - s\vec D\right), \eps t \right) \eps \vec D \dee s.
 \end{equation}
 We then plug in the integral form of the remainder
 \begin{equation}
 	\begin{split}
 		 \left \| \varrho^{II}(t) \right\|_{\ell^2(\mathcal R_1)} & \leq  \frac{\eps^3}{2} \left[\sum_{\vec R_1 \in \mathcal R_1} \left | \sum_{\vec D \in \mathcal R_1 \setminus \{\vec 0\}}  \vec D^\top  \left[\int_0^1 \nabla_{\vec X} g_{11}^1 \left (\vec D, \eps \left(\vec R_1 - \frac{s}{2}\vec D\right) \right) \dee s \right] f_{1}(\eps \vec R_{1}, \eps t)\right|^2 \right]^{1/2}  \\
 		&  \quad+ \eps^3 \left[ \sum_{\vec R_1 \in \mathcal R_1} \left | \sum_{\vec D \in \mathcal R_1 \setminus \{\vec 0\}} \vec D^\top g^1_{11} \left(\vec D,  \eps(\vec R_1 - \frac{1}{2}\vec D) \right)  \int_0^1 \nabla_{\vec X} f_1 \left ( \eps \left(\vec R_1 - s\vec D\right), \eps t \right)  \dee s \right|^2 \right]^{1/2}.
 	\end{split}
 \end{equation}
\cref{as:displacement} gives that $\nabla_{\vec X} g_{11}^1(\vec D, \vec X)$ is uniformly bounded, and \cref{as:decay} gives that it decays exponentially with respect to $\vec D$. From \cref{lem:sampling}, the first terms is bounded 
 \begin{equation}
 	C\eps^2 
 	\left[ \sum_{\vec R_1 \in \mathcal R_1} \left|\eps f_1(\eps \vec R_1, \eps t) \right|^2\right]^{1/2} \leq C \left( \eps^2\left\| f_1(\cdot, \eps t) \right\|_{L^{2}(\mathbb R^2)} + \eps^{3+\delta} \left\| f_1(\cdot, \eps t) \right\|_{H^{1+\delta}(\mathbb R^2)} \right),
 \end{equation}
 Using Minkowski's inequality and invoking \cref{lem:sampling}, we can bound the second term by
 \begin{equation}
 \begin{split}
 		&\eps^2 \sum_{\vec D \in \mathcal R_1 \setminus \{\vec 0\}} \| \vec D \| \sup_{\vec X} |g^1_{11}(\vec D, \vec X)| \int_0^1 \left( \sum_{\vec R_1 \in \mathcal R_1} \left\| \eps\nabla_{\vec X} f_1\left( \eps(\vec R_1 - s \vec D), \eps t\right)\right\|^2\right)^{1/2} \dee s \\
 		&  		\leq  C   \left( \eps^2 \left\| f_1(\cdot, \eps t) \right\|_{H^{1}(\mathbb R^2)} + \eps^{3+\delta} \left\| f_1(\cdot, \eps t) \right\|_{H^{2+\delta}(\mathbb R^2)} \right),
 \end{split}
 \end{equation}
where $\vec D$ and $s$ dependence vanishes because Sobolev norms are conserved after translation, and $g_{11}^1(\vec D, \cdot)$ decays exponentially so $\sum_{\vec D \in \mathcal R_1 \setminus \{\vec 0\}} \| \vec D \| \sup_{\vec X} |g^1_{11}(\vec D, \vec X)| = C_{g,1} < \infty$. We can conclude that
\begin{equation}
	\left \| \varrho^{II}(t) \right \|_{\ell^2(\mathcal R_1)} \leq  C   \left( \eps^2 \left\| f_1(\cdot, \eps t) \right\|_{H^{1}(\mathbb R^2)} + \eps^{3+\delta} \left\| f_1(\cdot, \eps t) \right\|_{H^{2+\delta}(\mathbb R^2)} \right).
\end{equation}

\subsubsection{Residual estimate of interlayer potential}\label{sec:proof_inter}

We have that $I_h (\strain_1^{-1}\vec R_1 - \strain_2^{-1}\vec R_2) + \Eps \vec R_1 = \left(I + \frac{\Eps}{2}\right) (\vec R_1 - \vec R_2) = \strain_1(\vec R_1 - \vec R_2)$. We further simplify the expression by denoting $h = h_{12, \vec u} $ in this section, The updated interlayer residual  $\varrho^{III}$ becomes 
\begin{equation}\label{eq:rho_3_simplified}
\begin{split}
	 \varrho_{\vec R_1}^{III}(t) & = \eps^2 \sum_{\vec R_2 \in \mathcal R_2} e^{i {\vec K_2}\cdot  \vec R_2} \left[  h \left(\strain_1(\vec R_1 - \vec R_2) \right) f_2(\eps \vec R_1, \eps t) -  h \left(\vec R_1 - \vec R_2\right) f_2(\eps \vec R_2, \eps t) \right] \\
	 & = \eps^2 \sum_{\vec R_2 \in \mathcal R_2} e^{i {\vec K_2}\cdot \vec R_2} \left[ h \left(\strain_1(\vec R_1 - \vec R_2)\right) -  h \left(\vec R_1 - \vec R_2\right)  \right] f_2(\eps \vec R_1, \eps t) \\ 
	 & \qquad + \eps^2 \sum_{\vec R_2 \in \mathcal R_2} e^{i {\vec K_2}\cdot \vec R_2}   h \left(\vec R_1 - \vec R_2\right) \left[ f_2(\eps \vec R_1, \eps t) - f_2(\eps \vec R_2, \eps t) \right].
\end{split}
\end{equation}
Compared to intralayer terms, the challenge of bounding the interlayer residual comes from the fact that the wave packets are evaluated at different lattices $\vec R_1 $ and $\vec R_2$. So we cannot substitute the difference using a variable on one lattice, and use Bloch transform directly. We instead use Fourier transform over $\mathbb R^2$. The first term is 
\begin{equation}
 \eps^2 \sum_{\vec R_2 \in \mathcal R_2} e^{i \vec K_2 \cdot \vec R_2} h^\Delta \left(\vec R_1 - \vec R_2\right) f_2(\eps \vec R_1, \eps t), \quad h^\Delta(\vec x) :=  h\left(\strain_1 \vec x \right) - h(\vec x ),
\end{equation}
so that $h^\Delta$ has Fourier transform
\begin{equation}\label{eq:h_delta_ft}
	\hat h^\Delta(\vec \xi) = \left| \det \strain_1 \right|^{-1} \hat h\left(\strain_1^{-\top} \vec \xi\right) - \hat h(\vec \xi).
\end{equation}
From the decay of Fourier transform in \cref{as:h_hat_decay}, we have the exponential decay
\begin{equation}
\begin{split}
		\left| \hat h^\Delta(\vec \xi)  \right| &\leq \left | 1 - |\det \strain_1|^{-1} \right| \left| \hat h\left(\strain_1^{-\top} \vec \xi\right) \right| + \left| \hat h \left(\strain_1^{-\top} \vec \xi\right) - \hat h \left( \vec \xi\right) \right| \\
		& \leq C \eps e^{- \kappa_0 \| \strain_1^{-\top} \vec \xi \|} + C \eps \|\vec \xi \|e^{-\kappa_1 (1 - C\eps) \| \vec \xi \|}, \\
		& \leq C\eps e^{- \kappa' \| \vec \xi \|},
\end{split}
\end{equation}
where $\kappa' := \min(\kappa_0  / 2, \kappa_1 / 4)$. Here the gradient of $\hat h$ is evaluated on the segment between $\vec \xi$ and $\strain_1^{-\top}\vec\xi$, on which the norm is at least $(1 - C\eps)\|\vec \xi\|$, and we take $\eps$ small enough that $C\eps \leq 1/2$. Poisson summation then gives
\begin{equation}
	\sum_{\vec R_2 \in \mathcal R_2} e^{i \vec K_2 \cdot \vec R_2} h^\Delta \left(\vec R_1 - \vec R_2\right) = \frac{1}{|\Gamma_2|} \sum_{\vec G_2 \in \mathcal R_2^*} \hat h^\Delta \left(\vec K_2 - \vec G_2 \right)e^{i(\vec K_2 - \vec G_2)\cdot \vec R_1},
\end{equation} 
for each $\vec R_1$, we have the uniform bound
\begin{equation}
	\sup_{\vec x} \left|\sum_{\vec R_2 \in \mathcal R_2} e^{i \vec K_2 \cdot \vec R_2} h^\Delta \left(\vec x - \vec R_2\right) \right| \leq C \sum_{\vec G_2 \in \mathcal R_2^*} \left| \hat h^\Delta \left(\vec K_2 - \vec G_2 \right)\right| \leq C\eps,
\end{equation}
and the $\ell^2$ norm of the first term is 
\begin{equation}
\begin{split}
		& \left[\sum_{\vec R_1 \in \mathcal R_1} \left|\eps^2 \sum_{\vec R_2 \in \mathcal R_2} e^{i \vec K_2 \cdot \vec R_2} h^\Delta \left(\vec R_1 - \vec R_2\right) f_2(\eps \vec R_1, \eps t)\right|^2\right]^{1/2} \\
		& \leq C \eps^2 \left[ \sum_{\vec R_1 \in \mathcal R_1} \left| \eps f_2(\eps \vec R_1, \eps t) \right|^2 \right]^{1/2}  \leq C \left( \eps^2  \left\| f_2(\cdot, \eps t) \right\|_{L^2(\mathbb R^2)} + \eps^{3+\delta}  \left\| f_2(\cdot, \eps t) \right\|_{H^{1+\delta}(\mathbb R^2)} \right).
\end{split}
\end{equation}

We then bound the second term. We first record that for every $\vec x \in \mathbb R^2$, Poisson summation over $\mathcal R_2$ gives
\begin{equation}\label{eq:rho_3_poisson_R2}
	\sum_{\vec R_2 \in \mathcal R_2} e^{i \vec K_2 \cdot \vec R_2} h(\vec x - \vec R_2) \left[ f_2(\eps \vec x, \eps t) - f_2(\eps \vec R_2, \eps t) \right] = \frac{1}{|\Gamma_2|} \sum_{\vec G_2 \in \mathcal R_2^*} e^{i (\vec K_2 - \vec G_2) \cdot \vec x} \Phi_{\vec G_2}(\eps \vec x, \eps t),
\end{equation}
where $\Phi_{\vec G}$ is the Fourier transform defined by
\begin{equation}
	\Phi_{\vec G_2}(\vec X, T):= \int_{\mathbb R^2} e^{-i (\vec K_2 - \vec G_2) \cdot \vec y} h(\vec y) \left[ f_2(\vec X, T) - f_2(\vec X - \eps \vec y, T) \right] \dee \vec y.
\end{equation}

Therefore the norm of the second term of $ \varrho^{III}$ can be bounded by
\begin{equation}\label{eq:rho_3_minkowski}
\begin{split}
	& \left[ \sum_{\vec R_1 \in \mathcal R_1} \left| \eps^2 \sum_{\vec R_2 \in \mathcal R_2} e^{i \vec K_2 \cdot \vec R_2} h(\vec R_1 - \vec R_2) \left[ f_2(\eps \vec R_1, \eps t) - f_2(\eps \vec R_2, \eps t) \right] \right|^2 \right]^{1/2} \\
	&  \leq \frac{\eps^2}{|\Gamma_2|} \sum_{\vec G_2 \in \mathcal R_2^*} \left[ \sum_{\vec R_1 \in \mathcal R_1} \left| \Phi_{\vec G_2}(\eps \vec R_1, \eps t) \right|^2 \right]^{1/2} \\
	&  \leq \frac{C \eps}{|\Gamma_2|} \sum_{\vec G_2 \in \mathcal R_2^*} \left( \left\|  \Phi_{\vec G_2}(\cdot, \eps t) \right\|_{L^2(\mathbb R^2)} + \eps^{1+\delta} \left\|  \Phi_{\vec G_2} (\cdot, \eps t) \right\|_{H^{1+\delta}(\mathbb R^2)} \right),
\end{split}
\end{equation}
where we applied Minkowski's inequality over $\vec G_2$ and then \cref{lem:sampling} on $\mathcal R_1$. It remains to bound the Sobolev norms $\| \Phi_{\vec G_2} \|_{H^s}$. The Fourier transform of $\Phi_{\vec G_2}$ in the slow variable is
\begin{equation}\label{eq:Phi_fourier}
	\widehat {\Phi_{\vec G_2}}(\vec k, T) = \left[ \hat h(\vec K_2 - \vec G_2) - \hat h (\vec K_2 - \vec G_2 + \eps \vec k) \right] \hat f_2 (\vec k, T).
\end{equation}

Fix $\vec G_2$, we can separate $\mathbb R^2$ into the regions
\begin{equation}\label{eq:region}
	S_0 : = \left\{ \vec k \in \mathbb R^2 : \eps \| \vec k \| \leq \frac{1}{2} \| \vec K_2 - \vec G_2 \| \right\}, \quad S_1 = S_0^\complement.
\end{equation} 

The rationale for such separation is as follows. From triangular inequality, we have 
\begin{equation}
	\| \vec K_2 - \vec G_2 + t \eps \vec k \| \geq \frac{1}{2} \| \vec K_2 - \vec G_2  \|, \quad  \forall t \in [0,1], \, \vec k \in S_0.
\end{equation} so Taylor's theorem together with \cref{as:h_hat_decay} gives
\begin{equation}
	\left| \hat h(\vec K_2 - \vec G_2) - \hat h(\vec K_2 - \vec G_2 + \eps \vec k) \right| \leq \eps \| \vec k \| \max_{0\leq t \leq 1} \left\| \nabla \hat h (\vec K_2 - \vec G_2 + t \eps \vec k) \right\| \leq C_1 \eps \|\vec k\| e^{-\kappa_1 \| \vec K_2 - \vec G_2 \| /2}.
\end{equation}

On the complement $S_1$, we instead use $1 < \left( 2\eps \| \vec k\| / \| \vec p \| \right)^{2+\delta}$ and the uniform bound $|\hat h| \leq C_0$ from \cref{as:h_hat_decay},
\begin{equation}
	\left| \hat h(\vec K_2 - \vec G_2) - \hat h(\vec K_2 - \vec G_2 + \eps \vec k) \right| \leq  C_0 2^{3+\delta} \frac{ \eps^{2+\delta} \|\vec k\|^{2+\delta}}{\| \vec K_2 - \vec G_2 \|^{2+\delta}}, \quad \vec k \in S_1.
\end{equation}

 Combining the two regions in \cref{eq:region}, we obtain for every $s \geq 0$
\begin{equation}\label{eq:Phi_bound}
	\left\| \Phi_{\vec G_2}(\cdot, T) \right\|_{H^s} \leq C \eps\, e^{-\kappa_1 \|\vec K_2 - \vec G_2 \|/2} \left\| f_2(\cdot,T) \right\|_{H^{s+1}} + C \eps^{2+\delta} \|\vec K_2 - \vec G_2\|^{-2-\delta} \left\| f_2(\cdot,T) \right\|_{H^{s + 2 + \delta}}.
\end{equation}
Since $\vec K_2 \notin \mathcal R_2^*$, both exponential and geometric sum converges
\begin{equation}
	\sum_{\vec G_2 \in \mathcal R_2^*} e^{-\kappa_1 \| \vec K_2 - \vec G_2\|/2} < \infty, \qquad \sum_{\vec G_2 \in \mathcal R_2^*} \left\| \vec K_2 - \vec G_2 \right\|^{-2-\delta} < \infty,
\end{equation}
Substituting \cref{eq:Phi_bound} with $s = 0$ and $s = 1 + \delta$ into \cref{eq:rho_3_minkowski} bounds the second term by
\begin{equation}
	C \left( \eps^2 \left\| f_2(\cdot,\eps t) \right\|_{H^1} + \eps^{3+\delta} \left\| f_2(\cdot, \eps t)\right\|_{H^{2+\delta}} + \eps^{4 + 2\delta}\left\| f_2(\cdot, \eps t) \right\|_{H^{3+2\delta}} \right).
\end{equation}
Together with the estimate on the first term, and absorbing the higher-order contributions for $\eps \leq 1$, we conclude
\begin{equation}\label{eq:rho_3_final}
	\left\| \varrho^{III}(t) \right\|_{\ell^2} \leq C \left( \eps^2 \left\| f_2(\cdot, \eps t) \right\|_{H^1} + \eps^{3+\delta} \left\| f_2 (\cdot, \eps t) \right\|_{H^{3 + 2\delta}} \right).
\end{equation}

\subsubsection{Conclusion}
With the bound on $\left\| \varrho^{I}(t) \right\|_{\ell^2}^2$, $\left\| \varrho^{II}(t) \right\|_{\ell^2}^2$, and $\left\| \varrho^{III}(t) \right\|_{\ell^2}^2$, we use \cref{lem:sobolev_norms} to bound all the Sobolev norms of the time-evolved solution with the Sobolev norms of the initial data, which is determined from \cref{as:envelope}. Throughout the proof, we only need bounded $H^{3+\delta'}$ Sobolev norm for the initial data $f_0$.
 Summing the four (layer, sublattice) contributions, the overall residual is uniformly bounded by
\begin{equation}
	\| \rho(t) \|_{\mathcal H} \leq C \eps^2 + \mathcal O(\eps^{3+\delta}).
\end{equation}
From \cref{lem:residual},  we conclude
\begin{equation}
	\| \zeta(t) \|_{\mathcal H} \leq C \eps^2 t + \mathcal O(\eps^{3+\delta}t),
\end{equation}
which proves \cref{thm:leading_order}.

\section{Derivation of hamiltonian in physical units}\label{sec:appendix_phys_deri}
In this section, we present a detailed transformation of the dimensionless Hamiltonian into physical units. We separate our discussion into monolayer dispersion, intralayer potential and interlayer potential.

\subsection{Monolayer Dispersion}
Recall that the monolayer dispersion can be related to the Bloch transform of monolayer graphene in physical units, given by
\begin{equation}
	\t {\mathfrak h}_{\mathrm{intra}}^{\sigma\sigma'}(\vec k) := \sum_{\vec R \in \mathcal R} \mathfrak h_{\mathrm{intra}}(\vec R + \vec \tau^{\sigma\sigma'})e^{-i\vec k \cdot (\vec R + \vec \tau^{\sigma\sigma'})}.
\end{equation}

Since we introduced the change of variables $\vec X \mapsto \vec x = a \eps^{-1} \vec X$, the dimensionless gradient $\nabla_{\vec X}$ is then replaced by $ a\eps^{-1} \nabla_{\vec x} $. Each order of derivative will cancel out one order of $\eps$. Following definition \cref{eq:H_jj}
\begin{equation}
\begin{split}
	&\left[\mathfrak H^{(1)}_{jj}\right]^{\sigma\sigma'}\mathfrak f_j^{\sigma'}(\vec x) := \eps E_{\mathrm{intra}} \left[\mathsf H^{(1)}_{jj}\right]^{\sigma\sigma'} \mathfrak f_j^{\sigma'}(\vec x) \\
	& = \eps E_{\mathrm{intra}} \sum_{\vec R_j} e^{-i\vec K_j\cdot\left(\vec R_{j} +\vec\tau_j^{\sigma\sigma'} \right)} h_{jj} \left(\vec R_{j} +\vec\tau_j^{\sigma\sigma'} \right) \left(-i \left(\vec R_{j} +\vec\tau_j^{\sigma\sigma'} \right) \right)^\top a\eps^{-1} \left[-i \nabla_{\vec x} \mathfrak f_j^{\sigma'}(\vec x)\right] \\
	& = \sum_{\vec R \in \mathcal R}  \mathfrak h_{\mathrm{intra}}\left( \vec R + \vec \tau^{\sigma\sigma'} \right) e^{-i \vec K \cdot \left(\vec R + \vec \tau^{\sigma\sigma'}\right)} \left( -i \strain_j \left( \vec R + \vec \tau^{\sigma\sigma'} \right)\right)^\top \left[-i\nabla_{\vec x} \mathfrak f_j^{\sigma'}(\vec x)\right] \\
	& = \left[ \strain_j \nabla_{\vec k} \t {\mathfrak h} _{\mathrm{intra}}^{\sigma\sigma'}(\vec K) \right]^\top  \left[-i\nabla_{\vec x} \mathfrak f_j^{\sigma'}(\vec x)\right]
\end{split}
\end{equation}

\subsection{Intralayer potential}
The intralayer potential \cref{eq:S_local} becomes
\begin{equation}
	\left[\mathfrak S_{jj}(\vec x)\right]^{\sigma\sigma'} := \eps  E_{\mathrm{intra}} \left[ \mathsf S_{jj}(\eps a^{-1} \vec x)\right]^{\sigma\sigma'}.
\end{equation}
We will also separate the strain and relaxation contributions by letting $\mathfrak S_{jj}(\vec x) = \mathfrak S_{jj,\mathrm{strain}} + \mathfrak S_{jj,\mathrm{relax}}(\vec x)$. The strain correction can be written as
\begin{equation}
\begin{split}
		\mathfrak S_{jj,\mathrm{strain}}^{\sigma\sigma'} &= 
		\frac{(-1)^{j-1}}{2} \eps  E_{\mathrm{intra}}  \sum_{\vec R_j} e^{-i\vec K_j\cdot\left(\vec R_{j} +\vec\tau_j^{\sigma\sigma'} \right)} \nabla h_{\mathrm{intra}}\left(\strain_j^{-1} \left(\vec R_{j} +\vec\tau_j^{\sigma\sigma'} \right)\right)^\top   \bar\Eps \strain_j^{-1} \left(\vec R_{j} +\vec\tau_j^{\sigma\sigma'} \right) \\
		& =  \frac{(-1)^{j-1}}{2}\sum_{\vec R \in \mathcal R} e^{-i \vec K \cdot \left( \vec R + \vec \tau^{\sigma\sigma'} \right) } \nabla \mathfrak h_{\mathrm{intra}}\left( \vec R + \vec \tau^{\sigma\sigma'} \right)^\top \Eps \left( \vec R + \vec \tau^{\sigma\sigma'} \right) \\
		& = \frac{(-1)^{j-1}}{2} \Tr\left[ \Eps \mathcal M^{\sigma\sigma'} (\vec K) \right],
\end{split}
\end{equation}
where we recall
\begin{equation}
	\mathcal M^{\sigma\sigma'} (\vec k) := \sum_{\vec R \in \mathcal R} e^{-i \vec k \cdot \left( \vec R + \vec \tau^{\sigma\sigma'} \right) } \left( \vec R + \vec \tau^{\sigma\sigma'} \right) \nabla \mathfrak h_{\mathrm{intra}}\left( \vec R + \vec \tau^{\sigma\sigma'} \right)^\top.\end{equation}

The intralayer relaxation correction is
\begin{equation}
\begin{split}
	& \left[\mathfrak S_{jj,\mathrm{relax}}(\vec x)\right]^{\sigma\sigma'} \\
	& = \eps  E_{\mathrm{intra}}  \sum_{\vec R_j} e^{-i\vec K_j\cdot \left(\vec R_{j} +\vec\tau_j^{\sigma\sigma'} \right)} \nabla h_{\mathrm{intra}}\left(\strain_j^{-1} \left(\vec R_{j} + \vec\tau_j^{\sigma\sigma'} \right)\right)^\top   \mathbf D \vec U_j({\gamma}_{P_j} \vec x)\bar{\gamma}_{P_j}  \left(\vec R_{j} +\vec\tau_j^{\sigma\sigma'} \right)  \\
	& = \sum_{\vec R \in \mathcal R} e^{-i \vec K \cdot \left( \vec R + \vec \tau^{\sigma\sigma'} \right) } \nabla \mathfrak h_{\mathrm{intra}}\left( \vec R + \vec \tau^{\sigma\sigma'} \right)^\top  \mathbf D \vec U_j({\gamma}_{P_j} \vec x) {\gamma}_{P_j}  \strain_j \left( \vec R + \vec \tau^{\sigma\sigma'} \right) \\
	& = - \Tr \left[ \Eps \mathcal M^{\sigma\sigma'}(\vec K) { \mathbf D \vec U_j }(\gamma_{P_j} \vec x)  \right],
\end{split}
\end{equation}
 where $\mathcal M^{\sigma\sigma'}(\vec k)$ is the same as \cref{eq:def_Mk}, and we used $\gamma_{P_j} \strain_j = \strain_2 - \strain_1 = -\Eps$ for both $j = 1, 2$, which follows from the definitions of $\gamma_1$ and $\gamma_2$ in \cref{sec:relax}.
Using the periodicity of $\vec U_j$, we have the periodicity condition
\begin{equation}
	\mathfrak S_{jj,\mathrm{relax}}(\vec x + A_\m \vec n ) =  \mathfrak S_{jj,\mathrm{relax}}(\vec x), \quad \vec n \in \mathbb Z^2.
\end{equation}
This gives a Bloch transform representation
\begin{equation}
	\mathfrak S_{jj,\mathrm{relax}}(\vec x) = \sum_{\vec G_\m \in \mathcal R_\m^*} \t {\mathfrak S}_{jj,\mathrm{relax}} (\vec G_\m) e^{i\vec G_\m \cdot \vec x}, \quad 	 \tilde {\mathfrak S}_{jj,\mathrm{relax}} (\vec G_\m) := \frac{1}{|\Gamma_\m|} \int_{\Gamma_\m} e^{- i \vec G_\m \cdot \vec x} \mathfrak S_{jj,\mathrm{relax}}(\vec x) \dee \vec x.
\end{equation}
For each $\vec G_\m$, we can find its corresponding reciprocal lattice vector on layer $P_j$, $\vec G_{P_j} := B_{P_j}B_\m^{-1} \vec G_\m$. Introducing the change of variables $\vec y = \gamma_{P_j}\vec x$, which maps $\Gamma_\m$ onto $\Gamma_{P_j}$ by \cref{eq:gamma_period} (recall $P_1 = 2$ and $P_2 = 1$), and noting that $\vec G_\m \cdot \vec x = \vec G_{P_j} \cdot \vec y$, we can evaluate the coefficients
\begin{equation}
\begin{split}
 \left[\tilde {\mathfrak S}_{jj,\mathrm{relax}}(\vec G_\m)\right]^{\sigma\sigma'} & =  -\frac{1}{|\Gamma_{P_j}|} \int_{\Gamma_{P_j}} e^{- i \vec G_{P_j} \cdot \vec y} 
 \Tr \left[  \Eps \mathcal M^{\sigma\sigma'}(\vec K) {  \mathbf D \vec U_j }(\vec y) \right] \dee \vec y   \\
& = -\Tr \left[ \Eps \mathcal M^{\sigma\sigma'}(\vec K) \widehat{  \mathbf D \vec U_j }(\vec G_{P_j}) \right],
\end{split}
\end{equation}
where 
\begin{equation}
	\widehat{  \mathbf D \vec U_j }(\vec G_{P_j}) :=  \frac{1}{|\Gamma_{P_j}|}\int_{\Gamma_{P_j}} e^{- i \vec G_{P_j} \cdot \vec y} \mathbf D \vec U_j\left(\vec y \right) \dee \vec y 
\end{equation}
is the standard the definition of Fourier coefficients for a periodic function. It follows from the periodicity of $\vec U_j$ that $\tilde {\mathfrak S}_{jj} (\vec 0) = 0$. 

\subsection{Interlayer potential}
In physical units, the interlayer potential can be derived from its dimensionless counterpart \cref{eq:T_local}
\begin{equation}
\begin{split}
	\left[\mathfrak T(\vec x)\right]^{\sigma\sigma'}  :=&  E_{\mathrm{inter}} \mathsf T^{\sigma\sigma'}(\eps a^{-1} \vec x)  = \sum_{\vec n} \mathfrak h_{12}^{\sigma\sigma'} \left( I_{\mathrm{h}} \left(A \vec n + \vec\tau^{\sigma\sigma'}\right) + \Eps \vec x   \right) e^{-i \bar{\vec K} \cdot I_{\mathrm{h}} \left(A \vec n + \vec\tau^{\sigma\sigma'}\right)},
\end{split}
\end{equation}
where the relaxed interlayer hopping function in physical units is 
\begin{equation}
	\mathfrak h_{12}^{\sigma\sigma'}(\vec x) := \mathfrak h_{\mathrm{inter}} \left(\vec x + \vec U_1(- \vec x + (\vec \tau_2^\sigma - \vec\tau_2^{\sigma'}) ) - \vec U_2(- \vec x + (\vec \tau_1^\sigma - \vec \tau_1^{\sigma'})) \right).
\end{equation}

Then $\mathfrak T$ satisfies similar periodicities as \cref{eq:T_periodicity}
\begin{equation}
\begin{split}
	\mathfrak T (\vec x + A_\m \vec n) = \mathfrak T\left(\vec x\right) e^{-i \vec q_1 \cdot A_\m \vec n}.
\end{split}
\end{equation}
We can then express $\mathfrak T$ by its Bloch transform
\begin{equation}
	\mathfrak T (\vec x) = e^{-i \vec q_1 \cdot \vec x}\sum_{\vec G_\m \in \mathcal R_\m^*} \tilde{\mathfrak T}(\vec G_\m) e^{-i \vec G_\m \cdot \vec x}, \quad \tilde{\mathfrak T}(\vec G_\m) := \frac{1}{ |\Gamma_\m|} \int_{\Gamma_\m} e^{ i ( \vec G_\m + \vec q_1) \cdot \vec x} \mathfrak T(\vec x) \dee \vec x,
\end{equation}

Introducing a change of variables $\vec y = \Eps \vec x$.  We further define the matrix $A_{\mathrm h} := I_{\mathrm{h}} A$ as the harmonic mean of $A_1$ and $A_2$, the lattice $\mathcal R_\mathrm{h} = \{A_\mathrm{h} \vec n : \vec n \in \mathbb Z^2 \}$, and  unit cell $\Gamma_{\mathrm h} := \{A_{\mathrm h} \vec\alpha: \vec \alpha \in [0, 1)^2 \}$, and the sublattice shift $\vec \tau_\mathrm{h}^{\sigma\sigma'} := I_{\mathrm{h}} \vec\tau^{\sigma\sigma'}$. Since $\Eps A_\m \vec n = - A_{\mathrm h} \vec n$, after the change of variables, the domain of integration becomes $-\Gamma_{\mathrm{h}}$, which can be replaced by $\Gamma_{\mathrm{h}}$ because the integrand is periodic with respect to $\mathcal R_\mathrm{h}$. The Bloch coefficients can be evaluated by
\begin{equation}
\begin{split}
	 \left[\tilde{\mathfrak T}(\vec G_\m)\right]^{\sigma\sigma'} & = \frac{1}{ |\Gamma_\m|} \int_{\Gamma_\m} e^{i ( \vec G_\m + \vec q_1) \cdot \vec x} \sum_{\vec n} \mathfrak h_{12}^{\sigma\sigma'} \left( I_{\mathrm{h}} \left(A \vec n + \vec\tau^{\sigma\sigma'}\right) + \Eps \vec x   \right) e^{-i \bar{\vec K} \cdot I_{\mathrm{h}} \left(A \vec n + \vec\tau^{\sigma\sigma'}\right)}  \dee \vec x \\
	& = \frac{1}{ |\Gamma_{\mathrm h} |} \int_{\Gamma_{\mathrm h} } e^{i ( \vec G_\m + \vec q_1) \cdot \Eps^{-1} \vec y}  \sum_{\vec R_{\mathrm h} \in \mathcal R_\mathrm{h}} \mathfrak h_{12}^{\sigma\sigma'} \left(\vec y + \vec R_{\mathrm h} + \vec \tau_\mathrm{h}^{\sigma\sigma'} \right) e^{-i \bar{\vec K} \cdot  \left(\vec R_{\mathrm h} + \vec \tau_\mathrm{h}^{\sigma\sigma'} \right)} \dee \vec y
\end{split}
\end{equation}
For any moir\'e reciprocal lattice $\vec G_\m = B_\m \vec n$, we have that  
 $-\Eps^{-\top} B_\m \vec n = \frac{1}{2}(B_1 + B_2) \vec n =: \bar{\vec G}$, which is the arithmetic mean of the two strained reciprocal lattice vectors. We also have $A_\mathrm{h}^{\top}  \frac{1}{2}(B_1 + B_2) = 2\pi I$, so that $\bar{\vec G}$ is a reciprocal lattice of $\mathcal R_\mathrm{h}$. Similarly, $-\Eps^{-\top} \vec q_1  = \bar{\vec K} = \frac{1}{2}(\vec K_1 + \vec K_2)$. We may combine the summation and integration to get
 \begin{equation}
 	\left[\tilde{\mathfrak T}(\vec G_\m)\right]^{\sigma\sigma'} = \frac{1}{ |\Gamma_{\mathrm h} |} \int_{\mathbb R^2 } e^{-i (\bar{\vec K} + \bar{\vec G}) \cdot \vec z}  \mathfrak h_{12}^{\sigma\sigma'} \left(\vec z \right) e^{i \bar{\vec G} \cdot  \vec \tau_\mathrm{h}^{\sigma\sigma'} } \dee \vec z  = \frac{1}{|\Gamma_{\mathrm h}|}  e^{i \bar{\vec G} \cdot  \vec \tau_\mathrm{h}^{\sigma\sigma'} } \widehat {\mathfrak h_{12}^{\sigma\sigma'}}\left( \bar{\vec K} + \bar{\vec G} \right)
 \end{equation}

\subsection{Derivation of $\mathcal M$}\label{sec:appendix_M}
The definition of $\mathcal M^{\sigma\sigma'}$ applies to generic hopping functions in a periodic medium.
In particular for graphene lattice and radial symmetry of the hopping functions to simplify the expression.
\begin{proposition}\label{prop:M}
	Assuming the intralayer hopping function $\mathfrak h_{\mathrm{intra}}$ is radial, that is $\mathfrak h_{\mathrm{intra}}(\vec X) = h_\mathrm{rad}(|\vec X|)$, the matrices $\mathcal M^{\sigma\sigma'}(\vec K)$ defined in \cref{eq:def_Mk} can be evaluated as
	 \begin{equation}
	\mathcal M^{\A\A}(\vec K) = \mathcal M^{\B\B}(\vec K) = \beta_0 I_{2\times 2},
\end{equation}
and
\begin{equation}
	\mathcal M^{\A\B}(\vec K) = \beta_1
	\begin{pmatrix}
		1 & i \\ i & -1
	\end{pmatrix}, \quad
	\mathcal M^{\B\A}(\vec K) = \beta_1
	\begin{pmatrix}
		1 & -i \\ -i & -1
	\end{pmatrix},
\end{equation}
for some constants $\beta_0,\beta_1$ depending on $h'_\mathrm{rad}$.
\end{proposition}

\begin{proof}
The gradient of the hopping function is 
\begin{equation}
	\nabla  \mathfrak h_{\mathrm{intra}}(\vec X) = \frac{\vec X}{\|\vec X\|} h'_\mathrm{rad}(\| \vec X \|).
\end{equation}

We first look at the diagonal terms $\mathcal M^{\A\A}$ and $\mathcal M^{\B\B}$. From definition
\begin{equation}
\mathcal M^{\A\A}_{jk} (\vec K) = \mathcal M^{\B\B}_{jk} (\vec K) = \sum_{\vec R \in \mathcal R} e^{-i\vec K \cdot \vec R}   h'_{\mathrm{rad}}\left( \| \vec R \| \right) \frac{1}{\| \vec R \|}\vec R_j \vec R_k,
\end{equation}
where subscript $j,k \in \{x, y\}$ represent the $x$ or $y$ coordinates of the vector. The graphene lattice $\mathcal R$ is closed under $2\pi/3$ rotation. We fix a lattice site $\vec R^* = A\vec n^* = A(n_1, n_2)^\top$, and consider the sum over $\vec R^*$, $\rot{2\pi/3} \vec R^*$ and $\rot{4\pi/3} \vec R^*$. The overall coefficient $h'_{\mathrm{rad}}\left( | \vec R | \right) / | \vec R |$ is the same at these three sites. Plugging in the definition of Dirac point $\vec K$ and generating matrix $A$, the phases are respectively
\begin{equation}
	\frac{2\pi}{3} n_1 - \frac{2\pi}{3} n_2, \quad -\frac{4\pi}{3} n_1 - \frac{2\pi}{3} n_2, \quad \frac{2\pi}{3} n_1 + \frac{4\pi}{3} n_2,
\end{equation}
which are the same since $n_1,n_2 \in \mathbb Z$. The rest is
\begin{equation}
	\sum_{j=0}^2 \left[\rot{2j\pi/3} \vec R \right]_x^2 = \vec R_x^2 + \left( -\frac{1}{2} \vec R_x + \frac{\sqrt{3}}{2} \vec R_y \right)^2 +  \left( -\frac{1}{2} \vec R_x -\frac{\sqrt{3}}{2} \vec R_y \right)^2 =\frac{3}{2}\left(\vec R_x^2 + \vec R_y^2 \right).
\end{equation}
\begin{equation}
	\sum_{j=0}^2 \left[\rot{2j\pi/3} \vec R \right]_y^2 = \vec R_y^2 + \left( -\frac{\sqrt 3}{2} \vec R_x - \frac{1}{2} \vec R_y \right)^2 +  \left(\frac{\sqrt 3}{2} \vec R_x -\frac{1}{2} \vec R_y \right)^2 =\frac{3}{2}\left(\vec R_x^2 + \vec R_y^2 \right).
\end{equation}
Therefore $\mathcal M^{\A\A}_{xx}(\vec K) = \mathcal M^{\A\A}_{yy}(\vec K)$.

The graphene lattice is also closed under reflection over $x$-axis given by $m :(\vec R_x,\vec R_y)^\top \mapsto (\vec R_x, -\vec R_y)^\top$. We have for any $\vec R^*$,  $\vec K \cdot \vec R^* = \vec K \cdot m(\vec R^*) $ and $\| \vec R ^* \|  = \| m(\vec R^*) \|$. It follows that $\vec R^*_x \vec R^*_y + m(\vec R^*)_x m(\vec R^*)_y = 0$, so $\mathcal M^{\A\A}_{xy}(\vec K) = \mathcal M^{\A\A}_{yx}(\vec K) = 0$. We conclude that
\begin{equation}
	\mathcal M^{\A\A} (\vec K) = \mathcal M^{\B\B} (\vec K) = \beta_0 I_{2\times 2}.
\end{equation}

We then consider the off-diagonal terms $\mathcal M^{\A\B}$ and $\mathcal M^{\B\A}$. Define $\vec \tau^{\B\A} := \vec \tau^\B - \vec \tau^\A = A(\frac 1 3, \frac 1 3)^\top$, we have
\begin{equation}
	\mathcal M^{\B\A}_{jk} (\vec K) = \sum_{\vec R \in \mathcal R} e^{-i\vec K \cdot (\vec R + \vec \tau^{\B\A})}   h'_{\mathrm{rad}}\left( \| \vec R + \vec \tau^{\B\A} \| \right) \frac{1}{\| \vec R + \vec \tau^{\B\A} \|}(\vec R + \vec\tau^{\B\A})_j (\vec R + \vec\tau^{\B\A})_k.
\end{equation}
Observe that the shifted lattice $\mathcal R + \vec \tau^{\B\A}$ is still closed under $2\pi/3$ rotation. Similar to above, we fix any $\vec Q^*  = \vec R^* + \vec \tau^{\B\A} = A(n_1 + \frac 1 3 , n_2 + \frac 1 3)^\top$. Summation over $\vec Q^*$, $\rot{2\pi/3} \vec Q^*$ and $\rot{4\pi/3} \vec Q^*$ gives the phase
\begin{equation}
	\frac{2\pi}{3} n_1 - \frac{2\pi}{3} n_2, \quad -\frac{4\pi}{3} n_1 - \frac{2\pi}{3} n_2 -\frac{2\pi}{3}, \quad \frac{2\pi}{3} n_1 + \frac{4\pi}{3} n_2 +\frac{2\pi}{3},
\end{equation}
where the shift introduces a phase difference of $0, -\frac{2\pi}{3}$ and $-\frac{4\pi}{3}$. The summation is therefore
\begin{equation}
\begin{split}
		\sum_{j=0}^2 e^{i 2j\pi/3}\left[\rot{2j\pi/3} \vec Q \right]_x^2 & = \vec Q_x^2 + e^{-i 2\pi/3}\left( -\frac{1}{2} \vec Q_x + \frac{\sqrt{3}}{2} \vec Q_y \right)^2 +  e^{-i 4\pi/3}\left( -\frac{1}{2} \vec Q_x -\frac{\sqrt{3}}{2} \vec Q_y \right)^2 \\
		& =\frac{3}{4}\left(\vec Q_x^2 - \vec Q_y^2 + 2 i \vec Q_x\vec Q_y \right).
\end{split}
\end{equation}
\begin{equation}
\begin{split}
		\sum_{j=0}^2 e^{i 2j\pi/3} \left[\rot{2j\pi/3} \vec Q \right]_y^2 & = \vec Q_y^2 + e^{-i 2\pi/3}\left( -\frac{\sqrt 3}{2} \vec Q_x - \frac{1}{2} \vec Q_y \right)^2 +  e^{-i 4\pi/3}\left( \frac{\sqrt 3}{2} \vec Q_x -\frac{1}{2} \vec Q_y \right)^2 \\
		& =-\frac{3}{4}\left(\vec Q_x^2 - \vec Q_y^2  + 2 i \vec Q_x\vec Q_y \right).
\end{split}
\end{equation}
\begin{equation}
\begin{split}
		&\sum_{j=0}^2 e^{i 2j\pi/3} \left[\rot{2j\pi/3} \vec Q \right]_x \left[\rot{2j\pi/3} \vec Q \right]_y \\ 
		&  = \vec Q_x \vec Q_y + e^{-i 2\pi/3} \left( -\frac{1}{2} \vec Q_x + \frac{\sqrt{3}}{2} \vec Q_y \right) \left( -\frac{\sqrt 3}{2} \vec Q_x - \frac{1}{2} \vec Q_y \right) +  e^{-i 4\pi/3}\left( -\frac{1}{2} \vec Q_x -\frac{\sqrt{3}}{2} \vec Q_y \right) \left( \frac{\sqrt 3}{2} \vec Q_x -\frac{1}{2} \vec Q_y \right) \\
		&   =-\frac{3}{4}i\left(\vec Q_x^2 - \vec Q_y^2  + 2 i \vec Q_x\vec Q_y \right).
\end{split}
\end{equation}
We conclude that
\begin{equation}
	\mathcal M^{\B\A} (\vec K) = \beta_1
	\begin{pmatrix}
 	1 & -i \\ -i & -1
 \end{pmatrix},
\end{equation}
and $\mathcal M^{\A\B} (\vec K)$ can be derived following a similar computation.
\end{proof}

\printbibliography
\end{document}


\maketitle

\section{Introduction}\label{sec:intro}

In the main text, we derive a continuum model for the single-particle electronic dynamics of twisted bilayer graphene (TBG) in the presence of uniform strain and mechanical relaxation. In this supplement, we consider the limit of strong relaxation of this continuum model, and formally derive the interlayer moir\'e potential of the ``chiral'' model of TBG \cite{Tarnopolsky_Kruchkov_Vishwanath_2019}.

The continuum limits are governed by three dimensionless parameters: the ratio $\eps := a/a_\m$ between the lattice length and the moir\'e length, the ratio $\delta_{\mathrm{mech}}:=  C_\Phi / (\lambda + \mu)$ between the interlayer stacking fault energy $C_\Phi$ of graphene and the elastic parameters $\lambda, \mu$ of graphene, and the ratio $\delta_{\mathrm{elec}}:=  \mathfrak h_{\mathrm{inter}} / \mathfrak h_{\mathrm{intra}}$ between interlayer and intralayer electronic hopping energy. These parameters are taken simultaneously to zero, and the limiting continuum models depend on the ratios
\begin{equation}\label{eq:eta_def}
    \eta_{\mathrm{elec}} := \eps/\delta_{\mathrm{elec}}, \quad \eta_{\mathrm{mech}} := \eps^2/\delta_{\mathrm{mech}}.
\end{equation}
The main text is concerned with the regime $\eta_{\mathrm{elec}} \sim 1$, $\eta_{\mathrm{mech}} \sim 1$, in which the convergence of the continuum model for TBG at the magic angle is proved. If instead we take $\eta_{\mathrm{mech}} \downarrow 0$, the strong relaxation or Allen-Cahn limit (see the relaxed configurations at small twist angles shown in the introduction of the main text), we are able to formally derive a simplified ``chiral" approximation to the interlayer moir\'e potential where the interlayer AA and BB hopping magnitudes vanish. The continuum approximation has yet to be justified in this parameter regime, and long-range scattering to higher harmonics  is not negligible in this regime \cite{relaxedblg23}. The $\eta_{\mathrm{mech}} \downarrow 0$ regime has been analyzed for the configuration space approach in \cite{relaxedblg23}.

The chiral limit of the BM model \cite{Tarnopolsky_Kruchkov_Vishwanath_2019}, in which the AA/BB interlayer hopping vanishes, has exactly flat bands at a sequence of magic angles. The existence of the first magic angle was proved by two of the authors in \cite{watsonExistenceFirstMagic2021}. Spectral characterization of these magic angles was given by Becker \textit{et al.} in \cite{beckerMathematicsMagicAngles2022, beckerSpectralCharacterizationMagic2021}, see also the survey article by Zworski \cite{zworskiMathematicalResultsChiral2024} and references within. The transition from flat band to quadratic band crossing at the magic angles for the full BM Hamiltonian was studied in \cite{beckerDiracConesMagic2026}. The chiral model is also significant because after adding electron–electron interactions, the ground states of the resulting many-body model can be solved exactly \cite{beckerExactGroundState2025,stubbsHartreeFockGroundState2024,stubbsManyBodyGroundState2025}.

\section{Formal derivation of the chiral model in the strong relaxation limit}

\subsection{Review of relaxation}
Recall that the energy functional in disregistry space can be written as
\begin{equation}\label{eq:relax_optim_disregistry}
	\tilde{\mathcal E} [\vec U_1, \vec U_2] := \sum_{j=1}^2 \tilde{\mathcal E}_{j}(\vec U_j) +  \tilde{\mathcal E}_\mathrm{inter}(\vec U_1,  \vec U_2),
\end{equation}
where the intralayer elastic energy of layer 1 is
\begin{equation}\label{eq:intralayer_disregistry}
\begin{gathered}
	 \tilde{\mathcal E}_1 (\vec U_1) = \fint_{\Gamma_{2}}  \frac{\lambda}{2}\Tr(\mathbf D \vec U_1(\vec y) \gamma_2 )^2 + \mu \vec\eps_{\gamma_2}(\vec U_1) : \vec\eps_{\gamma_2}(\vec U_1) \dee \vec y, \\
	 \vec \eps_{M}(\vec U) := \frac{1}{2}\left((\mathbf D \vec U) M + M^\top (\mathbf D  \vec U)^\top \right),
\end{gathered}
\end{equation}
and the energy $\tilde{\mathcal E}_2 (\vec U_2)$ of layer 2 is obtained by exchanging the layer indices. The interlayer misfit energy is
\begin{equation}\begin{aligned}\label{eq:interlayer_disregistry}
 \tilde {\mathcal E}_\mathrm{inter}(\vec U_1, \vec U_2)  = & \frac{1}{2} \fint_{\Gamma_2}  \Phi_1(\vec y - \vec U_1(\vec y) + \vec U_2(\gamma_1\gamma_2^{-1}\vec y)) \dee \vec y   \\
  &  \quad + \frac{1}{2} \fint_{\Gamma_1}  \Phi_2(\vec z + \vec U_2(\vec z) - \vec U_1(\gamma_2\gamma_1^{-1}\vec z)) \dee \vec z.
\end{aligned}\end{equation}
Since the norm of $\gamma_j$ is on the same order as $\eps$, the elastic energy is on the scale of $\eps^2 (\lambda + \mu)$, while the typical interlayer energy scale is $C_\Phi$. We can therefore introduce dimensionless functionals $W_j$ and $V$
\begin{equation}
		\tilde{\mathcal E}_j (\vec U_j) = \eps^2(\lambda + \mu) W_j(\mathbf D \vec U_j), \quad \tilde {\mathcal E}_\mathrm{inter}(\vec U_1, \vec U_2)  = C_\Phi V(\vec U_1, \vec U_2),
\end{equation}
and the optimal displacement minimizes the dimensionless problem
\begin{equation}\label{eq:relax_optim_nd}
	\tilde{\mathcal E}_{\mathrm{nondim}} [\vec U_1, \vec U_2] := \eta_{\mathrm{mech}} \sum_{j=1}^2 W_j(\mathbf D \vec U_j) + V(\vec U_1, \vec U_2), \quad \eta_{\mathrm{mech}} := \frac{\eps^2(\lambda + \mu)}{C_\Phi}.
\end{equation}

We now consider the case where the intralayer energy scale is much smaller than the interlayer energy scale, or $\eta_{\mathrm{mech}} \ll 1$. The relaxation effect is strong, leading to the formation of sharp domain walls at the boundaries of each moir\'e cell whose variation is rapid compared to the moir\'e period \cite{cazeauxRelaxationDomainWall2023}.

\subsection{Review of continuum models}
We also recall the effective Hamiltonian for single electron dynamics with strain and relaxation is
\begin{equation}\label{eq:H_eff_phys_1}
	H^{\mathrm{eff}}(\vec x)  =
	\begin{pmatrix}
		\mathfrak H^{(1)}_{11}  + \mathfrak S_{11} (\vec x) & \mathfrak T(\vec x) \\
		\mathfrak T(\vec x) ^\dagger & \mathfrak H^{(1)}_{22} +\mathfrak S_{22}(\vec x)
	\end{pmatrix}.
\end{equation}
The monolayer dispersion is a first-order Dirac operator with strain corrections.
The intralayer potential separates into a constant contribution from the uniform strain and a moir\'e periodic contribution from relaxation that depends on the derivatives of the displacement $\mathbf D\vec U_j$.

The interlayer potential $\mathfrak T$ is quasi-periodic with respect to the moir\'e lattice, $\mathfrak T(\vec x + \vec R_\m) = \mathfrak T(\vec x) e^{-i \vec q_1 \cdot \vec R_\m}$ for $\vec R_\m \in \mathcal R_\m$, and can be expressed by its Fourier series
\begin{equation}\label{eq:T_def_bloch}
	\mathfrak T (\vec x) = e^{-i\vec q_1 \cdot \vec x}\sum_{\vec G_\m \in \mathcal R_\m^*} \tilde{\mathfrak T}(\vec G_\m) e^{-i \vec G_\m \cdot \vec x}, \quad \left[\tilde{\mathfrak T}(\vec G_\m)\right]^{\sigma\sigma'} := \frac{1}{|\Gamma_{\mathrm h}|}  e^{i \bar{\vec G} \cdot  \vec \tau_\mathrm{h}^{\sigma\sigma'} } \widehat {\mathfrak h_{12}^{\sigma\sigma'}}\left( \bar{\vec K} + \bar{\vec G} \right).
\end{equation}
The relaxed interlayer hopping function is
\begin{equation}\label{eq:h_12_relaxed}
	\mathfrak h_{12}^{\sigma\sigma'}(\vec x) := \mathfrak h_{\mathrm{inter}} \left( \vec x + \vec U_1(-\vec x + (\vec \tau_2^\sigma - \vec\tau_2^{\sigma'}) ) - \vec U_2(- \vec x + (\vec \tau_1^\sigma - \vec \tau_1^{\sigma'})) \right).
\end{equation}

With pure twist and $\vec U_j = 0$, we recover the original BM Hamiltonian  \cite{Bistritzer_MacDonald_2011} from \cref{eq:H_eff_phys_1}
\begin{equation} \label{eq:H_BM}
   \Hbm (\vec r) =
    \begin{pmatrix} \alpha \vec{\sigma}_{-\theta/2} \cdot (-i \nabla_{\vec r} )  &   T(\vec r) \\   T^\dagger(\vec r) & \alpha \vec{\sigma}_{\theta/2}\cdot (-i \nabla_{\vec r})
    \end{pmatrix},
    \end{equation}
where
\begin{equation}
	\vec\sigma_{\pm\theta/2}\cdot(k_1, k_2)^\top = \begin{pmatrix}
 0 & (1\pm i\theta/2)(k_1 - ik_2) \\
 (1\mp i\theta/2)(k_1 + ik_2) & 0
 \end{pmatrix}
\end{equation}
and the intralayer potential vanishes. The interlayer potential $T$ is obtained by restricting $\mathfrak T$ to the three closest moir\'e reciprocal lattice vectors ($\vec G_{\m,0} = \vec 0$, $\vec G_{\m, 1} = B_\m \cdot (-1, 0)^\top$, $\vec G_{\m, 2} = B_\m \cdot (0,1)^\top$),
\begin{equation}
\label{eq:T_matrix}
	T(\vec r) = \sum_{j=0}^2 T_j e^{-i (\vec q_1 + \vec G_{\m,j}) \cdot \vec r},
	\quad T_j =
	\begin{pmatrix}
		w_0 & w_1 e^{-i 2\pi j/3} \\ w_1 e^{i 2\pi j/3} & w_0
	\end{pmatrix}.
\end{equation}
The parameters $w_0$ and $w_1$ represent AA and AB hopping strengths, which are equal without relaxation effects,
\begin{equation}\label{eq:w_BM}
 w_0 = w_1 =  \frac{1}{|\Gamma_\mathrm{h}|}  \left| \int_{\mathbb R^2} e^{-i \bar{\vec K} \cdot \vec x} \mathfrak h_{\mathrm{inter}} \left(\vec x \right) \dee \vec x \right|.
\end{equation}

\subsection{Formal derivation of the chiral model}\label{sec:chiral}

From the BM Hamiltonian \cref{eq:H_BM}, we can approximate the relaxation effects by introducing a phenomenological dimensionless parameter $\kappa := w_0 / w_1$, which represents the ratio between AA and AB hopping strength. Based on the observation that after relaxation, the regions with AA and BB stacking would shrink because such configuration is energetically unfavorable, we may model relaxation effects by setting  $\kappa < 1$. This parameterization can be justified using our effective model \cref{eq:H_eff_phys_1}, where the hopping strength for AA and AB stacking after relaxation can be expressed as (following \cref{eq:T_def_bloch}) 
\begin{equation}\label{eq:w_0}
	w_0^* :=  \frac{1}{|\Gamma_\mathrm{h}|}   \left| \int_{\mathbb R^2} e^{-i \bar{\vec K} \cdot \vec x} \mathfrak h_{\mathrm{inter}} \left(\vec x + \vec U_1(-\vec x ) - \vec U_2(- \vec x ) \right) \dee \vec x \right|,
\end{equation}
\begin{equation}\label{eq:w_1}
	w_1^* := \frac{1}{|\Gamma_\mathrm{h}|}   \left| \int_{\mathbb R^2} e^{-i \bar{\vec K} \cdot \vec x} \mathfrak h_{\mathrm{inter}} \left(\vec x + \vec U_1( - \vec x + (\vec \tau_2^\A - \vec\tau_2^{\B}) ) - \vec U_2(- \vec x + (\vec \tau_1^\A - \vec \tau_1^{\B})) \right) \dee \vec x \right|,
\end{equation}
and we have  that $w_0^* / w_1^* \approx 0.7$ for realistic relaxation profiles $\vec U_j$ \cite{kong2025interactingtwistedbilayergraphene}.

In fact, we will make a formal derivation which shows in the over-relaxed limit, the AA stacking energy $w_0^* = 0$. Here we take the intralayer elastic energy to be small compared to interlayer stacking energy, or $\eta_{\mathrm{mech}} = \eps^2(\lambda + \mu) / C_\Phi \downarrow 0 $ in \cref{eq:relax_optim_nd}. Supposing the graphene elastic and stacking parameters $\lambda, \mu, C_\Phi$, as well as the electronic hoppings $\mathfrak h_{\mathrm{intra}}$, $\mathfrak h_{\mathrm{inter}}$ are kept constant, this over-relaxed limit corresponds to setting the ratio $\eps \downarrow 0$, or in the case of pure twist, setting the twist angle $\theta \downarrow 0$. The limit where $\kappa = w_0^* / w_1^* =0$ is called the chiral limit, in which the Hamiltonian \cref{eq:H_BM} has exact flat bands \cite{Tarnopolsky_Kruchkov_Vishwanath_2019}.

We first recall that in the limit $\eta_{\mathrm{mech}} \downarrow 0$, the mechanical energy functional \cref{eq:relax_optim_nd} is dominated by the interlayer stacking energy 
\begin{equation}\begin{aligned}
 \tilde {\mathcal E}_\mathrm{nondim}[\vec U_1, \vec U_2]   = & \frac{1}{2} \fint_{\Gamma_2}  \Phi_1(\vec y - \vec U_1(\vec y) + \vec U_2(\gamma_1\gamma_2^{-1}\vec y)) \dee \vec y   \\
  &  \quad + \frac{1}{2} \fint_{\Gamma_1}  \Phi_2(\vec z + \vec U_2(\vec z) - \vec U_1(\gamma_2\gamma_1^{-1}\vec z)) \dee \vec z.
\end{aligned}\end{equation}
We will now focus on the relaxed profile on layer 1 only, as results for layer 2 can be derived similarly. The interlayer GSFE energy $\Phi_1$ is a double well potential minimized at AB/BA configuration. Here we define $(\vec \tau_2^\B - \vec \tau_2^\A)$ to be the AB configuration, and $ 2(\vec \tau_2^\B - \vec \tau_2^\A) =(\vec \tau_2^\A - \vec \tau_2^\B) \mod \mathcal R_2 $ to be the BA configuration. In order to minimize the stacking energy, the optimal $\vec U_j$ moves every configuration to the   AB or BA configuration depending on which of the two is closer. For each $\vec X \in \Gamma_2$, we can approximate the relaxed configuration by
\begin{equation}\label{eq:over_relax_U}
\begin{split}
		&  \vec X - \vec U_1(\vec X) + \vec U_2(\gamma_1\gamma_2^{-1} \vec X)  \approx
		\begin{cases}
		 \vec \tau_2^\B - \vec \tau_2^\A,  \quad \mathrm{if } \left \|\vec X -  (\vec \tau_2^\B - \vec \tau_2^\A) \right\| < \left\|\vec X - 2 (\vec \tau_2^\B - \vec \tau_2^\A)\right\|, \\
		 2(\vec \tau_2^\B - \vec \tau_2^\A), \quad \mathrm{otherwise.} 
		\end{cases}
\end{split}
\end{equation} 
Since $\gamma_1  \gamma_2^{-1} = \rot{-\theta} \approx  I + \mathcal O(\theta)$ and $\vec U_1,\vec U_2$ are odd,  the argument of $\mathfrak h_{\text{inter}}$ for AA hopping strength \cref{eq:w_0} is approximated by
\begin{equation}\label{eq:relax_aa}
			\vec X + \vec U_1(- \vec X) - \vec U_2(-\vec X)  \approx
		\begin{cases}
		 \vec \tau_2^\B - \vec \tau_2^\A,  \quad \mathrm{if } \left \|\vec X -  (\vec \tau_2^\B - \vec \tau_2^\A) \right\| < \left\|\vec X - 2 (\vec \tau_2^\B - \vec \tau_2^\A)\right\|,  \\
		 2(\vec \tau_2^\B - \vec \tau_2^\A), \quad \mathrm{otherwise.}
		\end{cases}
\end{equation}
For AB hopping strength, we approximate $\vec\tau_1^\sigma \approx \vec\tau_2^\sigma$ up to $\mathcal O(\theta)$ and \cref{eq:w_1} can be approximated by shifting $\vec X \mapsto \vec X + (\vec \tau_2^\B - \vec \tau_2^\A)$ in \cref{eq:relax_aa}. So for each $\vec X \in \Gamma_2 - (\vec \tau_2^\B - \vec \tau_2^\A)$,
\begin{equation}\label{eq:relax_ab}
	 \vec X + \vec U_1( -\vec X + (\vec \tau_2^\A - \vec \tau_2^\B)) - \vec U_2(-\vec X + (\vec \tau_2^\A - \vec \tau_2^\B))  \approx 
	\begin{cases}
		0,  \quad \mathrm{if } \left\|\vec X \right\| < \left\|\vec X - (\vec \tau_2^\B - \vec \tau_2^\A)\right\|,  \\
		 \vec \tau_2^\B - \vec \tau_2^\A, \quad \mathrm{otherwise.} 
		\end{cases}
\end{equation}

To periodically extend $\vec X$ from one unit cell ($\Gamma_2$ or $ \Gamma_2 - (\vec \tau_2^\B - \vec \tau_2^\A)$) to the whole plane in \cref{eq:w_0,eq:w_1}, we may use the periodicity of $\vec U_1, \vec U_2$. Observe that if  $\vec X = \vec x \bmod \mathcal R_2,$ then 
\begin{equation}
	\vec U_1(\vec X) - \vec U_2(\gamma_1\gamma_2^{-1} \vec X) = \vec U_1(\vec x) - \vec U_2(\gamma_1\gamma_2^{-1} \vec x).
\end{equation}
Hence, with $\gamma_1\gamma_2^{-1} \approx I$, the left-hand sides of \cref{eq:relax_aa,eq:relax_ab} at $\vec X + \vec R_2$ are those at $\vec X$ translated by $\vec R_2 \in \mathcal R_2$.

\begin{figure}[h!]
\includegraphics[width=.4\linewidth]{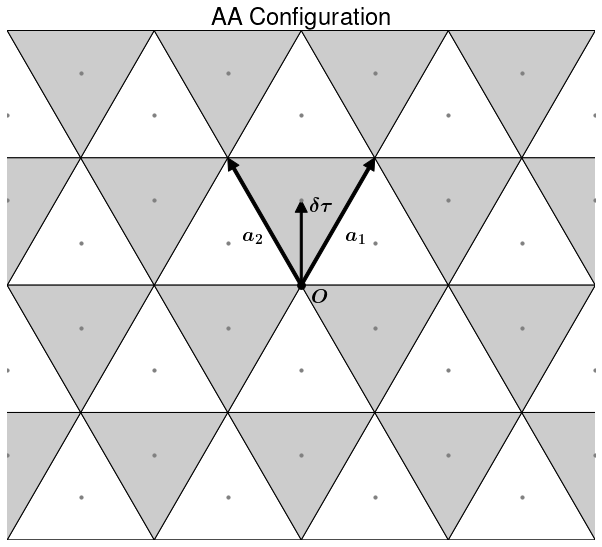}
\includegraphics[width=.4\linewidth]{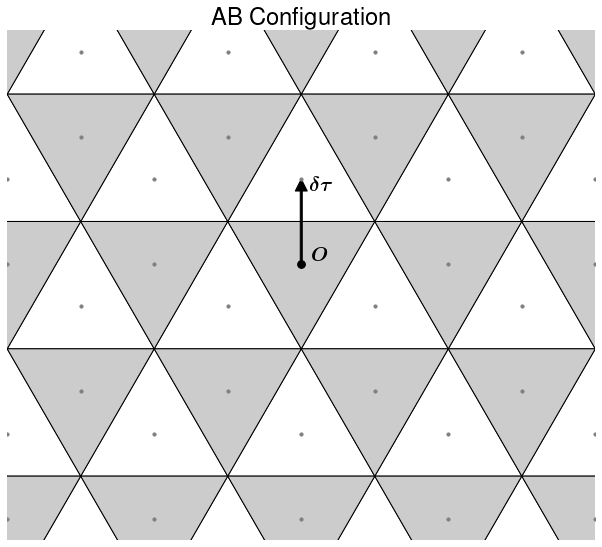}	
\caption{Equilateral triangles generated by the graphene lattice constants $\vec a_1$ and $\vec a_2$. $\delta \vec\tau := \vec \tau^\B - \vec \tau^\A$ is the shift between sublattices. The limit of strong relaxation moves every point in the configuration space to the center of the triangles. \label{fig:triangles}}
\end{figure}

We can make further approximations by changing the layers back to the original untwisted lattice, and evaluating the Fourier transform at the original Dirac point $\vec K$ instead of $\bar{\vec K} = \frac{1}{2} (\vec K_1 + \vec K_2)$ (an overall $\mathcal O(\theta)$ correction).  The integral can be approximated by an integral over step functions on equilateral triangles generated from the honeycomb lattice (see \cref{fig:triangles}). In each $\vec x$ inside a triangle, $\vec x + \vec U_1(-\vec x) - \vec U_2(-\vec x)$ moves each point inside the triangle to approximately the center of the triangles in the AA configuration, while there is an overall $\delta\vec\tau := \vec \tau^\B - \vec \tau^\A$ shift for the AB configuration. In this way, $\mathfrak h_{\mathrm{inter}} \left(\vec x + \vec U_1(-\vec x ) - \vec U_2(- \vec x ) \right)$ and $\mathfrak h_{\mathrm{inter}} \left(\vec x + \vec U_1(-\vec x + (\vec \tau_2^\A - \vec\tau_2^{\B}) ) - \vec U_2(- \vec x + (\vec \tau_1^\A - \vec \tau_1^{\B})) \right)$ can be effectively described by step functions on the equilateral triangles, where the values in each triangle are equal to evaluating $\mathfrak h_{\mathrm{inter}}$ at their centers.

We can then approximate $w_0^*$ and $w_1^*$ in this over-relaxed limit as follows. Let $\triangle$, $\bigtriangledown$ represent equilateral triangles centered at the origin, and $S_{\triangle / \bigtriangledown}$ the Fourier transforms of characteristic functions of the triangles
\begin{equation}
	S_\triangle := \int_\triangle e^{-i\vec K \cdot \vec x} \dee \vec x, \quad S_\bigtriangledown := \int_\bigtriangledown e^{-i\vec K \cdot \vec x} \dee \vec x.
\end{equation}
Then the hopping strength, defined from Fourier transform of step functions, can be approximated by
\begin{equation}\label{eq:w_0_approx}
		 w_0^* \approx  \frac{1}{|\Gamma|}  \left|S_\triangle \sum_{\vec v_1\in \mathcal R - \delta\vec\tau } \mathfrak h_{\mathrm{inter}}(\vec v_1) e^{-i\vec K \cdot \vec v_1} + S_\bigtriangledown \sum_{\vec v_2 \in \mathcal R + \delta\vec\tau } \mathfrak h_{\mathrm{inter}}(\vec v_2) e^{-i\vec K \cdot \vec v_2} \right|,
\end{equation}
\begin{equation}\label{eq:w_1_approx}
		  w_1^* \approx  \frac{1}{|\Gamma|}  \left| S_\triangle \sum_{\vec v_1 \in \mathcal R +  \delta\vec\tau } \mathfrak h_{\mathrm{inter}}(\vec v_1) e^{-i\vec K \cdot \vec v_1} + S_\bigtriangledown \sum_{\vec v_2 \in \mathcal R} \mathfrak h_{\mathrm{inter}}(\vec v_2) e^{-i\vec K \cdot \vec v_2}\right|.
\end{equation}
Recall that all Fourier transforms are evaluated at the Dirac point $\vec K = \left(\frac{4\pi}{3a},0\right)^\top$. When we sum over all translations with the same distance to origin, we have the following cancellation relations. 

\begin{proposition}\label{prop:chiral_cancellation}
For any reciprocal lattice $\vec G \in \mathcal R^*$, we have
	\begin{equation}
	\sum_{\vec v \in \mathcal R - \delta\vec\tau, \; \|\vec v\| = d } e^{-i(\vec K + \vec G) \cdot \vec v} = \sum_{\vec v \in \mathcal R + \delta\vec\tau, \; \|\vec v\| = d } e^{-i(\vec K + \vec G) \cdot \vec v} =  
	0,
\end{equation}
while in comparison,
\begin{equation}
		\sum_{\vec v \in \mathcal R , \; \|\vec v\| = d } e^{-i(\vec K + \vec G) \cdot \vec v} \neq 0\end{equation} 
\end{proposition}
\begin{proof}
Observe that $\mathcal R \pm \delta\vec\tau$ is closed under $2\pi/3$ rotation, so we want to show that for any lattice point $\vec v = n_1 \vec a_1 + n_2 \vec a_2 + \delta\vec\tau$, the phase factor from summing over its $2\pi/3$ and $4\pi/3$ rotated point vanishes. Following the definition of $\mathcal R$, we have that
\begin{equation}
\begin{gathered}
	\rot{\frac{2\pi}{3}} \vec a_1 = -\vec a_1 + \vec a_2, \quad \rot{\frac{2\pi}{3}} \vec a_2 = - \vec a_1, \quad \rot{\frac{2\pi}{3}} \delta\vec\tau = \delta\vec\tau - \vec a_1, \\
	 \rot{\frac{4\pi}{3}} \vec a_1 = - \vec a_2, \quad \rot{\frac{4\pi}{3}} \vec a_2 = \vec a_1 - \vec a_2, \quad \rot{\frac{4\pi}{3}} \delta\vec\tau = \delta\vec\tau - \vec a_2.
\end{gathered}
\end{equation}
Then	\begin{equation}
		\rot{\frac{2\pi}{3}} \vec v = (-n_1-n_2-1)\vec a_1 + n_1 \vec a_2 + \delta\vec \tau, \quad \rot{\frac{4\pi}{3}} \vec v = n_2 \vec a_1 + (-n_1-n_2-1)\vec a_2 + \delta\vec \tau,
	\end{equation}
	further use the fact that $\vec K \cdot \vec a_1 = \frac{2\pi}{3}$, $\vec K \cdot \vec a_2 = -\frac{2\pi}{3}$, and $\vec K \cdot \delta\vec\tau = 0$, we have that
	\begin{equation}
	e^{- i \vec K \cdot \vec v} + e^{- i \vec K \cdot \rot{\frac{2\pi}{3}} \vec v} + e^{- i \vec K \cdot \rot{\frac{4\pi}{3}}  \vec v} = e^{-i\frac{2\pi}{3}(n_1-n_2)} \left(1 + e^{-i\frac{2\pi}{3}}+ e^{i\frac{2\pi}{3}} \right) = 0.
	\end{equation}
For reciprocal vectors, $e^{i\vec G\cdot \vec a_1} =  e^{i\vec G\cdot \vec a_2} = 1$, so introducing $\vec G$ will only multiply the previous result by the constant phase shift $e^{-i\vec G \cdot \delta\vec\tau}$, which still leaves the result as 0.
We further note that $\mathcal R \pm \delta\vec\tau$ does not contain a fixed point for $\rot{2\pi/3}$  since $\pm \delta\vec\tau \notin \mathcal R$. Therefore every orbit of $\rot{2\pi/3}$ has three distinct points that contributes to the summation above. 

For $\vec w = n_1 \vec a_1 + n_2 \vec a_2$, we have instead
\begin{equation}
	e^{- i \vec K \cdot \vec w} + e^{- i \vec K \cdot \rot{\frac{2\pi}{3}} \vec w} + e^{- i \vec K \cdot \rot{\frac{4\pi}{3}}  \vec w} = 3 e^{-i\frac{2\pi}{3}(n_1-n_2)}  \neq  0.
\end{equation}
\end{proof}

Combined with the fact that $\mathfrak h_{\mathrm{inter}}$ is radial, we can conclude all the sums in \cref{eq:w_0_approx} cancel out, and $w_0^* \approx 0$. 
In \cref{eq:w_1_approx}, the second sum does not cancel, so after relaxation it remains that $w_1^* > 0$. \cref{prop:chiral_cancellation} also shows that longer range AA hopping strength in moir\'e interlayer potential, defined as $\widehat{\mathfrak h}^{\A\A}_{12}(\vec K + \vec G)$ for any $\vec G \in \mathcal R^*$, also vanishes. 

While we have shown that in the over-relaxed limit, the leading-order interlayer moir\'e potential from our effective model agrees with the chiral model, the chiral model has two further simplifications.
 The intralayer relaxation terms $\mathfrak S$, which depend on $\mathbf D \vec U_j$, are neglected in the chiral model. In the over-relaxed limit, domain walls with large variations emerge at the boundaries of each moir\'e cell. The effect of domain walls on the intralayer component of the Hamiltonian remains an open question. Furthermore, the interlayer potential $\mathfrak T$ is limited to the three smallest Fourier coefficients. In the over-relaxed limit, as the interlayer hopping term $\mathfrak h_{\mathrm{inter}} \left(\vec x + \vec U_1(-\vec x ) - \vec U_2(- \vec x ) \right)$ approaches step functions, longer range hoppings are needed to approximate the interlayer potential \cite{relaxedblg23}.
 In this regime the atomic structure changes abruptly near to domain walls so that the multiple-scales analysis approach of the main text is no longer applicable, so we cannot directly prove an error bound on the wave packet dynamics in this limit for the chiral model.
 Nevertheless, the theoretical simplicity of the chiral model makes it a useful starting point for analysis and computation for many-body problems \cite{Tarnopolsky_Kruchkov_Vishwanath_2019,BultinckKhalafLiuEtAl2020,FaulstichStubbsZhuEtAl2023}.

\printbibliography